\documentclass[11pt,a4paper]{article}
\usepackage{amssymb,graphicx,color,physics,hyperref} %
\usepackage[table]{xcolor}
\usepackage{cleveref,float}
\usepackage{multirow}
\usepackage{dsfont}
\usepackage{enumitem}
\usepackage[caption=false]{subfig}
\let\oldcite\cite
\renewcommand{\cite}[1]{\mbox{\oldcite{#1}}}

\newenvironment{passage}{\par}{\par}
\newcounter{result}[section]
\renewcommand{\theresult}{\thesection.\arabic{result}}
\newcommand{\result}[2]{\refstepcounter{result}\smallskip\noindent\textbf{#1~\theresult#2.}}

\crefname{figure}{fig.}{figs.}
\Crefname{figure}{Fig.}{Figs.}
\crefname{table}{table}{tables}
\crefname{equation}{eq.}{eqs.}

\newcommand{\leanfull}{\textsuperscript{\normalfont\sffamily L}}
\newcommand{\leanpart}{\textsuperscript{\normalfont\sffamily (L)}}

\usepackage[T1]{fontenc}
\usepackage{lmodern}
\usepackage[a4paper,margin=2.2cm]{geometry}%
\usepackage{microtype}

\usepackage[font=small,labelfont=bf]{caption}
\definecolor{preprintlink}{rgb}{0.00,0.36,0.32}%
\hypersetup{colorlinks=true,allcolors=preprintlink,bookmarksnumbered=true}

\renewenvironment{abstract}{%
  \par\vspace{2em}\small
  \begin{center}\bfseries\abstractname\end{center}%
  \list{}{\leftmargin=2.5em \rightmargin=\leftmargin \topsep=0pt \parsep=0pt
          \listparindent=1.5em \itemindent=0pt}%
  \item\relax\ignorespaces}%
 {\endlist\vspace{1.5em}}

\begin{document}

\hypersetup{pdftitle={Many-body symmetry protected bulk-boundary correspondences
for Bosonic dynamical matrices}}\begingroup\centering\LARGE\bfseries Many-body symmetry protected bulk-boundary correspondences
for Bosonic dynamical matrices\par\endgroup\vspace{1.4em}

\begingroup\centering\large Alan Gardin$^{1,*}$\,\href{https://orcid.org/0000-0002-9825-9963}{\includegraphics[height=1.6ex]{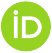}}, Emilio Cobanera$^{2,3,*}$\,\href{https://orcid.org/0000-0002-0050-700X}{\includegraphics[height=1.6ex]{orcid}} and Giuseppe Carlo Tettamanzi$^{1}$\,\href{https://orcid.org/0000-0002-3209-0632}{\includegraphics[height=1.6ex]{orcid}}\par\endgroup\vspace{1em}

\begingroup\centering\small $^1$Quantum and Nano Technology Group (QuaNTeG), School of Chemical Engineering, Adelaide University, North Terrace Campus, Adelaide, 5000, South Australia, Australia\par\endgroup\vspace{0.3em}

\begingroup\centering\small $^2$Department of Physics and Center for Safe and Secure AI Robotics (CESSAIR), SUNY Polytechnic Institute, Utica, NY 13502, USA\par\endgroup\vspace{0.3em}

\begingroup\centering\small $^3$Department of Physics and Astronomy, Dartmouth College, 6127 Wilder Laboratory, Hanover, New Hampshire 03755, USA\par\endgroup\vspace{0.3em}

\begingroup\centering\small $^*$Author to whom any correspondence should be addressed.\par\endgroup\vspace{0.3em}

\vspace{0.4em}\begingroup\centering\small E-mail: \texttt{alan.gardin@adelaide.edu.au,
cobanee@sunypoly.edu}\par\endgroup

\begin{abstract}
The tenfold way of Fermionic insulators and superconductors owes much of its experimental reach to many-body symmetries: an experiment can respect or break the physical, many-body symmetries that protect a boundary mode. We carry out the equivalent program of grounding Bosonic
topology on many-body symmetries without assuming dynamic or thermodynamic stability
of the quadratic Bosonic Hamiltonians. Three many-body symmetry operations chosen on physical grounds, time reversal, particle number and on-site squeezing, define seven symmetry 
classes, and no many-body symmetry of Bosons induces a chiral constraint on the Bosonic
dynamical matrix. The further topological classification of these symmetry classes is known. We
investigate what their boundaries carry. For Bosons, unlike for Fermions, there is an incomplete
overlap between the classification problem and bulk-boundary correspondences. A boundary sees only the invariants that involve its normal direction. Hence, four of the seven Bosonic
classes have infinitely many bulk phases and, up to three dimensions, no protected 
boundary zero modes. Conversely, an index theorem only counts zero modes. In each many-body
symmetry class, the symmetries single out a block of the dynamical matrix and the index theorem it calls for. Where the dynamical matrix is normal, the bulk-boundary correspondences are those of the tenfold way. A Pfaffian signals a Boson zero mode in one dimension and Chern numbers count chiral boundary bands in two. Where the dynamical matrix is not normal, the structure of its zero invariant subspace is read from the matrix itself. In the squeezing class, winding numbers count commuting conserved boundary quadratures of one canonical type ('x-like' or 'p-like'), which form flat bands in two and three dimensions. Protection is controlled by the singular-value gap that we call the protecting gap to distinguish it from the band gap. A finite system may keep a boundary mode only for a time linear in its size. Beyond three dimensions, strong invariants force boundary zero modes and, in four dimensions, even in the Bosonic class without symmetry constraints. The Bosonic Kitaev chain and SSH model and two-dimensional models illustrate the results.
\par\medskip\noindent\textbf{Keywords:} Bosons, many-body symmetries, symmetry classifications, topological classifications, bulk-boundary correspondences%
\end{abstract}

\tableofcontents

\section{Introduction}
\label{sec:introduction}
Topology -- the mathematical theory of 
the properties of a space that do not change under continuous deformations --
was an important but specialized tool in physics until the late 1970s. Up to
that point, it was mostly used for investigating non-linear field theories
in particle physics~\cite{RevModPhys.52.661}
and order parameters in condensed matter physics~\cite{RevModPhys.51.591}. 
However, after the discovery of the integer quantum Hall effect (IQH) in
the 80s \cite{1986Klitzing}, topological physics 
became a central research theme and has remained one ever since~\cite{wilczek1989geometric}.  
Topological quantum physics in particular has now evolved into several branches, 
examining how topological facts can constrain different quantum objects such 
as ground state manifolds, higher-energy eigenstates, band structures, or full 
Hamiltonian operators. The various approaches reflect the different dominant 
features of various physical systems, such as the classical/quantum dichotomy, 
the relative importance of many-body effects (weak as opposed to strong interactions), 
or the dominant symmetries. 

\paragraph{The Fermionic template.}
A prototypical example of topological physics is the band theory of systems of
independent, ``free'' Fermions~\cite{2016Bansil}: topological insulators and
superconductors~\cite{2010Hasan,2011Qi}. Three facts about them belong together. First,
there exists a topological classification. 
The tenfold way~\cite{PhysRevB.55.1142, Kitaev_2009, Ryu_2010} sorts
gapped single-particle, or Bogoliubov-de Gennes, Hamiltonians by three symmetry or pseudo-symmetry constraints,
time-reversal, particle-hole and chiral. Its periodic table says, for each symmetry class and each
space dimension, which topological invariant characterizes the band structure. There
are three possibilities: a winding number, a
Chern number, or a Pfaffian. Second, there are bulk-boundary correspondences~\cite{2016Chiu}. In short, a
non-trivial invariant forces states localized at the boundary, and these states are robust
against deformations of the bulk, disorder and boundary perturbations that respect the
symmetries. The correspondences are derived from index theorems~\cite{bleecker2013index}. The
periodic table was completed in 2009 and 2010, and the correspondences were proved in general,
for all ten classes and all dimensions, between 2016 and
2020~\cite{2016Prodan, Kubota2017, BourneKellendonkRennie2017, Alldridge2020}. Third, the three
single-particle constraints descend from four many-body
symmetries~\cite{HeinznerHuckleberryZirnbauer2005,2016Kennedy, Alldridge2020, 2017Alase}. The symmetry operations are Fermion number, spin $j=1/2$
rotations, time reversal, and an antiunitary transformation that exchanges Fermionic creation
and annihilation operators. 
In practice, the third statement is what makes the first two generically
useful. A many-body symmetry can be diagnosed, imposed and broken in an experiment with little knowledge of the microscopic Hamiltonian. Both 
the quantum Hall standard of resistance~\cite{2005Klitzing} and the proposed Majorana qubit~\cite{Kitaev_2001} rest on
boundary states that are protected in this sense.

As a rule, the summary would stop here. However, because this paper is about Bosons, we need one additional 
remark: For Fermions, and only for Fermions, the first two
statements can be read as one. The reason is that the 
Bogoliubov-de Gennes Hamiltonian is Hermitian and its zero modes are
necessarily eigenstates. For the invariants of the periodic table, 
nothing is lost on the way from the bulk to the boundary~\cite{Alldridge2020}. The table of topological classes is therefore used, and correctly so, 
as a table of boundary phenomena. This is \underline{not} the case 
for Bosons.

\paragraph{The non-Hermitian topological classification.}
For Bosons, the first statement of the Fermionic template, 
the classification, is already available in the literature. 
The topology of Bosonic bands was first studied for stable systems. 
The positive-frequency
bands of a thermodynamically stable QBH carry symplectic Chern numbers~\cite{Shindou2013}. The
boundary modes that go with them at real frequencies have been established, 
even with disorder included~\cite{Peano2018}, and squeezing can drive transitions between such
bands~\cite{Peano2016_PhysRevX.6.041026}. Classifications restricted to
thermodynamically~\cite{Zhou_2020} or dynamically~\cite{Chaudhary2021} stable systems are
available. Without an assumption of stability, the decisive observation is that a QBH has the
dynamics of a non-Hermitian system even without dissipation~\cite{Flynn2020}. Its Bloch dynamical
matrix is then one of the matrices covered by the topological classification of non-Hermitian
systems~\cite{2018Gong, PhysRevX.9.041015}, reviewed in Refs.~\cite{Ashida02072020, 2023Okuma}.
Ref.~\cite{PhysRevX.9.041015} classifies non-Hermitian matrices by their intrinsic symmetries, and
for point gaps and for line gaps and in all dimensions. Moreover,
it treats free Bosons explicitly. A
QBH without further symmetries is in its class C with pseudo-Hermiticity, 
and a time-reversal invariant one in its class CI with pseudo-Hermiticity. Ref.~\cite{2018Lieu} made the same
identification for Bosonic Bogoliubov-de Gennes matrices. 
These topological classifications rest on a
mature mathematical framework~\cite{Karoubi:2008rqk}. Wherever a comparison is possible, the
classifying groups of our seven classes are entries of those tables, as they must be; the dictionary is in \cref{fu:tab:comparison}. 

The same literature has shown how the
boundary modes of a non-Hermitian matrix are to be understood. On a half-infinite lattice a
winding number that does not vanish gives exact boundary modes, and a finite system has
pseudomodes, which the matrix annihilates up to an error that is exponentially small in the
size~\cite{ReichelTrefethen1992, 2018Gong, OkumaKawabataShiozakiSato2020, ZhangYangFang2020}. For QBHs in particular, pseudospectral methods of this 
kind were developed in
Refs.~\cite{PRLFlynnCobaneraViola2021, PhysRevB.108.214312, PhysRevA.110.032207}. The
review~\cite{Ashida02072020} notes that this route to bulk-boundary correspondences, which is
compatible with any dimension and symmetry class, has remained largely unexplored.  

\paragraph{This paper.}
We carry out the Fermionic program for Bosons at the two places where it is missing and free of any stability assumptions. Free Bosons
are described by quadratic Bosonic Hamiltonians (QBHs), which are realized in photonic
lattices~\cite{2020Carusotto,2020Clark,2023Wang,2024Qian,2025Parto}, circuit
QED~\cite{2024Busnaina}, cavity optomechanics~\cite{2024Slim} and
magnonics~\cite{2020Malki,2023YuZouZengRaoXia,2023ZhuoKangManchonCheng}. Their single-particle
object is the dynamical matrix $G$, which generates the equations of motion and is not
Hermitian in general. We ground the symmetry classes of QBHs in many-body symmetries of
Bosons.\footnote{We do not consider additional structure like crystal symmetries in this paper.} The symmetry operations are
Bosonic time reversal, total particle number and on-site squeezing. Together, they define seven many-body symmetry classes. Our goal is not the classification itself. We are after the Bosonic bulk-boundary 
correspondences that these symmetries protect, at zero frequency
and without assuming dynamical or thermodynamic stability. Within our
framework, quantum amplifiers such as
the Bosonic Kitaev chain~\cite{2018McDonald} are covered on the same footing as stable systems.

\begin{figure*}
    \centering
    \includegraphics[width=\linewidth]{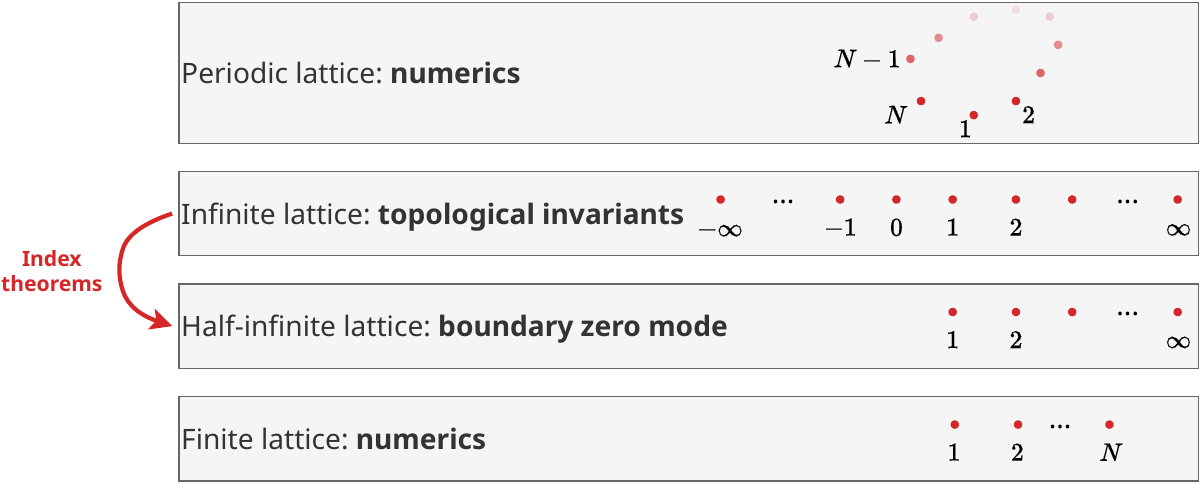}
    \caption{A bulk-boundary correspondence establishes a relationship between the bulk topological properties of a translation-invariant system and the exponentially decaying zero modes that the same system might develop in a half-infinite lattice, that is, a "half space". Hence, the predictions of a bulk-boundary correspondence are idealized versions of what a numerical simulation might show. On one hand, there are satisfactory methods for computing topological invariants from finite systems subjected to periodic boundary conditions. On the other hand, a finite system subjected to open boundary conditions necessarily has two terminations along the bounded direction. If the terminations are sufficiently far apart, then one can expect modes with energy very close to zero and localized on the components of the boundary (the left or right termination for example). 
    Where the dynamical matrix is normal, the frequency of a topologically mandated boundary mode scales to 
    zero exponentially fast with the number of sites $N$. Where it is not normal, as in the squeezing many-body symmetry class, the dynamical matrix annihilates the boundary mode up to an error that is exponentially small in $N$, but the finite system need not have a frequency close to zero (\cref{fu:subsec:guide-bkc}). Generically,
    other skin-effect modes, if any, are not expected to display any particular scaling with system size.}
    \label{fig:IndexThrms}
\end{figure*}

A topological classification answers the question "Which gapped,
translation-invariant systems of a class can be deformed into one another?".
It is a question about the bulk, and its answer is presented as a
classifying group that labels families of Hamiltonians. 
A bulk-boundary correspondence answers a question about the same system, but \emph{with a
boundary} (\cref{fig:IndexThrms}). The relevant questions are a) what the boundary must carry, b) under which boundary conditions, and c) what protects it. Topology constrains what the boundary carries, but does not in and of itself decide against which perturbations the boundary modes are protected. At zero frequency and in the physical dimensions, that crucial bit of information
is provided by the classifying
symmetries.  Moreover, for Bosons, the answers to these questions, the structure
of the bulk and the contents of the boundary, do not determine each other
as is the case for Fermions. Let us summarize the Bosonic situation here. 
In the stable sense used throughout this paper, that is, up to the addition 
of trivial bands, the classifying group of a class in $d$ dimensions is a sum of invariants, one for each set of
directions of the lattice. A boundary witnesses the invariants that involve 
the normal direction to it, and only those. Whenever these invariants
vanish, the boundary can be gapped (\cref{fu:subsec:complete}).
As a corollary, the invariant that involves no particular direction 
is manifested by no boundary. For
Fermions, that invariant is the number of filled bands, which, by tacit convention,
nobody takes into account for labeling a topological
phase. For Bosons, it is the number of negative eigenvalues of the Hermitian matrix
$H=G\tau_3$. This quantity decides thermodynamic stability as well, "zero"
being the only answer consistent with thermodynamic stability. For four out of the 
seven Bosonic many-body symmetry classes that we will investigate in this paper, 
it is the only topological invariant in one, two and three
dimensions. Strictly speaking, all of these classes realize 
infinitely many topological phases that cannot be deformed into one another,
and in none of them does a boundary carry a protected zero mode (\cref{sec:B-Bs}). This is a very strange situation coming from Fermions: for Bosons, the
classification is not trivial, and the boundary is, nonetheless, empty. %

The bulk topological invariants are of three kinds.
The invariants that involve all $d$ directions are the \emph{strong} invariants; the "periodic
tables" list strong invariants only. Every boundary will show signatures of a non-trivial
strong invariant, whatever its orientation. Moreover, for
Fermions, this correspondence is known to survive 
disorder~\cite{2016Prodan, Alldridge2020}. An invariant that
involves some of, but not all of, the directions is a \emph{weak} 
invariant. It is the strong invariant of a section of the Brillouin 
zone of some lower dimension, and it is witnessed only by the
boundaries whose normal is one of these directions. A weak invariant
is defined with the help of the
lattice translations and so, as a consequence, what survives of it under disorder is a delicate matter.
The invariant that involves no direction is the zero-dimensional one of the previous
paragraph, and boundaries are insensitive to it. All three kinds of
topological invariants occur in this paper. 

Conversely, an index theorem predicts less than the full content of a boundary. 
It either sets a lower bound on the number of zero modes, or calculates
the parity of that number. For free Fermions,
that is the whole story because zero modes are eigenstates. Hence, 
they are protected by the band gap and a finite system keeps them 
for a time that is exponentially long in its size. The dynamical 
matrix of a QBH is Hermitian, or anti-Hermitian, in four of the
seven many-body symmetry classes of this paper. For these four 
Bosonic classes, the Fermionic story is passed on. The other three 
are, in this sense, the uniquely Bosonic classes. 

For these three many-body symmetry classes,  
the Bosonic dynamical matrix is not normal and the count of zero 
eigenvectors leaves open what this paper is mostly about: 
the zero invariant subspace of $G$. Zero modes of $G$ are 
conserved quadratures, and their number does not say whether two
of them pair into a Boson of zero frequency or commute with each other. 
\footnote{In other words, it does not say
whether $G$ has Jordan blocks at zero.} As a consequence, the scale 
that protects the modes is not the distance of
the bands of $G$ from zero but the gap around zero in its singular values.
We call this distance the \emph{protecting gap}. It can be smaller than the
band gap, and the time
for which a finite system keeps its boundary zero modes may grow only 
linearly with its size. 
All of this physical information is read from the
dynamical matrix; it is the reason why two classes with entries in 
the same periodic table can have different physics at their boundaries.

\paragraph{Summary of new results.}
To summarize the narrative description of our work above, 
this paper reports research and attending results of three kinds. 
\smallskip

\noindent
\emph{Bosonic many-body symmetry classes.} Three 
Bosonic many-body symmetries, chosen
on physical grounds, define seven symmetry classes (\cref{sec:topological-classification}) in the spirit of Ref.~\cite{HeinznerHuckleberryZirnbauer2005}. 
In stark contrast to Fermions, no Bosonic many-body
symmetry induces a chiral constraint of the sublattice type.
The difference is a direct manifestation of the difference in quantum statistics,
that is, it is a many-body effect (Appendix~\ref{app:nombchiral}). An
on-site squeezing symmetry operation, an operation with no Fermionic 
analogue for being non-compact, is the reason why winding numbers remain significant for Bosons within the many-body framework. 
\smallskip

\noindent
\emph{Bulk-boundary correspondences.} In
each symmetry class, the many-body symmetry operations single out a block 
of $G$ and, with it, the index theorem that the
class calls for (\cref{sec:B-Bs}, \cref{fu:tab:path:index,fu:tab:path:bbc}). We state every correspondence and prove it by citation where the dynamical matrix is normal and in this paper where it is not normal. The characterization
of the interplay between this distinction and index theorems is one of 
the key questions for Bosons that we address in this paper. These are the
highlights. In the squeezing class, $G$ is generically not normal. Nonetheless, winding numbers count conserved boundary quadratures, which
form flat bands in two and three dimensions. With particle number conserved,
$G$ becomes normal and a Pfaffian
signals a Boson zero mode in one dimension and Chern numbers count chiral boundary bands in
two. With particle number broken and squeezing kept, normalcy of G is lost
again but (a descendant of) the Pfaffian invariant survives as long as no bulk mode has a purely imaginary frequency. It protects, at each end, an odd number of quadratures that grow or decay without oscillating. Interestingly,
this is the theory behind the phenomenology of the chain of Barnett~\cite{Barnett2013} (\cref{fu:subsec:guide-barnett}; Proposition~\ref{apx:Sparity}). Without imposing symmetry constraints,
that is, for the symplectic class\footnote{ Within the many-body framework, this
class is the counterpart of the Fermionic class D.}, 
nothing is protected at zero frequency in the physical dimensions. 
Beyond three dimensions, the symplectic class acquires a strong
invariant; see \cref{fu:subsec:alld}.
This is the range of Bosonic phenomena directly influenced by topology. 
\smallskip

\noindent 
\emph{What topology does not fix: protection and beyond.} The main items are a) the structure of the zero invariant subspace, and 
b) the protecting gap and the time over
which a finite system conserves a boundary mode. We determine the latter two 
characteristic quantities class by class 
(\cref{fu:subsec:zerospace} and Appendices~\ref{app:nombchiral}, \ref{app:index} and \ref{app:stability}). The Bosonic SSH
model~\cite{2024Qian}, the chain of Barnett~\cite{Barnett2013}, the Bosonic Kitaev chain~\cite{2018McDonald} and three two-dimensional models
illustrate the results, in numerical experiments that keep or break one protecting symmetry at
a time (\cref{sec:applications}). 

\paragraph{Outline of the paper.}
The paper is organized as follows. \Cref{sec:context-strategy} recalls other approaches to the
topology of free Bosons and motivates our strategy. \Cref{subsec:formalism-qbh} introduces
QBHs, their dynamical matrices and our methods. \Cref{sec:topological-classification}
introduces the classifying symmetries and the structure of the seven classes, which does not
depend on the space dimension, and their place in the classification of non-Hermitian matrices. \Cref{sec:B-Bs} contains the bulk-boundary correspondences, the strong invariants in every dimension, what topology leaves open about
the zero modes (\cref{fu:subsec:zerospace}) and,
in \cref{sec:range}, other presentations of the classifying symmetries, one of which is needed
for the Bosonic SSH model. \Cref{sec:applications} is a guide to using the results, with
examples in one and two dimensions, and \cref{sec:conclusion} concludes. The appendices contain
the proofs: Appendix~\ref{app:nombchiral}, that no many-body symmetry of Bosons induces a chiral
constraint of the sublattice type, and the normal forms of the dynamical matrix; Appendix~\ref{app:index}, the index
theorems and the correspondences class by class; Appendix~\ref{app:stability}, stability and
finite size; Appendix~\ref{app:complete}, when a boundary can be gapped; and
Appendix~\ref{app:beyond}, what holds beyond three dimensions.

\section{\label{sec:context-strategy}From topologically mandated to many-body symmetry protected: formulation of the problem, our  strategy, and its motivation}
Topologically-mandated boundary modes are by now well documented for both free Fermion
and free Boson systems. Straightforward numerical experimentation shows that they 
can be robust against many perturbations and fragile against many others. 
For free Fermions, one can predict the impact of any given weak perturbation
on a simple symmetry analysis: perturbations that preserve the classifying symmetries 
are irrelevant, and perturbations that break them may be relevant, see for
example Refs.~\cite{2017Alase, 2016Prodan}. 
Moreover, the symmetry conditions can be chosen to be basic many-body symmetries~\cite{ Kitaev_2009, PhysRevB.55.1142, 2016Kennedy, Alldridge2020}. 
Motivated by this fact, in this paper we ask whether topologically-mandated 
Bosonic boundary modes can be protected by basic Bosonic many-body symmetries. 
We find a framework that yields an answer in the affirmative for three of the seven classes that it defines\footnote{The other four have no topologically mandated boundary modes in one, two and three dimensions, \cref{sec:B-Bs}}, but at a cost. 
Some cherished Fermionic intuitions, like, for example, chiral symmetries and thermodynamic stability \cite{PhysRevB.102.125127}, have to be relinquished. 
Recent work also suggests that the tight link between quantum critical and topological phase transitions that is a hallmark of the tenfold way may be lost for Bosons \cite{ughrelidze2026decouplingbandtopologycriticality}. 

It is worth noting that there already exist a number of topological classifications for free Bosons based on
effective single-particle symmetry and pseudo-symmetry conditions. 
Three representative papers are \cite{Chaudhary2021, PhysRevX.9.041015, PhysRevB.102.125127},
and the review of Ref.~\cite{Ashida02072020} is also illuminating. 
While this list is far from being exhaustive, it is representative of existing strategies, to the best of our understanding. 
There are, in addition, a number of bulk-boundary correspondences for QBHs that are not embedded 
in some symmetry or topological classification. 
Refs.~\cite{Shindou2013, Peano2018} are two representative examples that share a focus on dynamical stability and two-dimensional systems,
the first motivated by magnetism and the second by optics. 
In this section, before tackling the mathematical details in \cref{sec:topological-classification},  we would like to explain our reasons for grounding the bulk-boundary correspondences of QBHs on many-body symmetries.

\subsection{The strengths of the many-body tenfold way }

Gapped quadratic Fermionic Hamiltonians (QFHs) are classified by symmetry and topology within the framework known as the tenfold way~\cite{Kitaev_2009,
Ryu_2010}. Its grounding in four many-body symmetry operations requires
spin $j=1/2$ Fermions~\cite{2016Kennedy, Alldridge2020, Zirnbauer2021}.
To be explicit, a \textit{many-body symmetry class} is the set of second-quantized Hamiltonians left invariant by a given subset of the four symmetry operations. The tenfold way then emerges
as a property of sixteen many-body symmetry classes. In some cases, an Altland-Zirnbauer class is realized by more than one 
many-body symmetry class. Table~\ref{tab:many_body_AZ} lists
the sixteen classes and the Altland-Zirnbauer class that each one realizes.
Nothing else can occur, because every symmetry class of quadratic Fermionic Hamiltonians, whatever the symmetry operations, reduces to blocks of the ten types~\cite{HeinznerHuckleberryZirnbauer2005}.

\begin{table*}[t]
    \centering
    \renewcommand{\arraystretch}{1.15}
    \begin{tabular}{|c|l|*{4}{>{\centering\arraybackslash}p{1.4cm}|}}
    \hline
    \textbf{Altland-Zirnbauer} & \textbf{Matrix space} & \multicolumn{4}{c|}{\textbf{Many-body symmetries}}\\
    \cline{3-6}
    \textbf{class} & & {\footnotesize particle number} & {\footnotesize spin rotations} & {\footnotesize time reversal} & {\footnotesize induced chiral}\\
     & & ${\cal N}_F$ & $j=1/2$ & ${\cal T}$ & $c\leftrightarrow c^\dagger$\\
    \hline
    \hline
    \multirow{2}{*}{\textbf{A}} & \multirow{2}{*}{complex Hermitian} & \checkmark & & & \\
    \cline{3-6}
     & & \checkmark & \checkmark & & \\
    \hline
    \multirow{4}{*}{\textbf{AIII}} & \multirow{4}{*}{complex} & \checkmark & & & \checkmark \\
    \cline{3-6}
     & & & & \checkmark & \checkmark \\
    \cline{3-6}
     & & \checkmark & \checkmark & & \checkmark \\
    \cline{3-6}
     & & & \checkmark & \checkmark & \checkmark \\
    \hline
    \hline
    \textbf{D} & real antisymmetric & & & & \\
    \hline
    \textbf{DIII} & complex antisymmetric & & & \checkmark & \\
    \hline
    \textbf{AII} & quaternionic Hermitian & \checkmark & & \checkmark & \\
    \hline
    \multirow{2}{*}{\textbf{CII}} & \multirow{2}{*}{quaternionic} & & \checkmark & & \checkmark \\
    \cline{3-6}
     & & \checkmark & & \checkmark & \checkmark \\
    \hline
    \textbf{C} & quaternionic anti-Hermitian & & \checkmark & & \\
    \hline
    \textbf{CI} & complex symmetric & & \checkmark & \checkmark & \\
    \hline
    \textbf{AI} & real symmetric & \checkmark & \checkmark & \checkmark & \\
    \hline
    \multirow{2}{*}{\textbf{BDI}} & \multirow{2}{*}{real} & & & & \checkmark \\
    \cline{3-6}
     & & \checkmark & \checkmark & \checkmark & \checkmark \\
    \hline
    \end{tabular}
    \caption{The sixteen many-body symmetry classes of quadratic Fermionic Hamiltonians~\cite{PhysRevB.55.1142, 2016Kennedy, Alldridge2020}
    and the ten Altland-Zirnbauer classes that host the tenfold way. Each row is one many-body symmetry class:
    a check mark means that the operation is a symmetry of every Hamiltonian in the class. The four operations are
    the total Fermion number ${\cal N}_F$, the spin $j=1/2$ rotations, the spin $j=1/2$ time reversal ${\cal T}$, with
    ${\cal T}^2=(-I_F)^{{\cal N}_F}$, and the antiunitary exchange $c\leftrightarrow c^\dagger$. Suitably combined, the four many-body symmetry
    operations induce the three abstract single-particle operations usually described
    as particle-hole, time reversal, chiral ``symmetries."
    Four Altland-Zirnbauer classes are realized by more than one many-body symmetry class.
    Here, $c\leftrightarrow c^\dagger$ indicates schematically the effect of a many-body
    anti-unitary symmetry operation that exchanges the Fermionic creation and annihilation
    operators. It is the many-body parent of the chiral pseudo-symmetry that characterizes
    the classes $AIII$ and $BDI$. The eight classes that conserve Fermion particle number are classes of insulators; that is, it is implicitly understood that the Fermi level lies on a band gap. The eight classes that do not conserve Fermion particle number capture the mean-field models of  superconductors. Every Fermionic Bogoliubov-de Gennes (BdG) Hamiltonian in a symmetry class can be put in normal form by way of a fixed (same for every BdG Hamiltonian in the symmetry class) similarity transformation~\cite{2023Alase}. The key consequence is that the BdG Hamiltonians in a
    class are parametrized by a single matrix in one of ten mathematically distinguished
    matrix spaces, as indicated on the second column of the table, whatever the space dimension.}
    \label{tab:many_body_AZ}
\end{table*}

The tenfold way is, at its most basic, two 
intertwined classifications: a many-body symmetry classification of general quadratic Fermionic Hamiltonians (QFHs), with
implications for bulk-disordered systems~\cite{PhysRevB.55.1142}, 
and an additional topological refinement of the symmetry classification 
for gapped, translation-invariant QFHs in various space dimensions.
The first of the two is the program of Ref.~\cite{HeinznerHuckleberryZirnbauer2005}: start from the symmetry operations, reduce the Hamiltonians that they leave invariant to blocks, and identify the matrix spaces of the blocks\footnote{This is the program that this paper follows for Bosons, for three symmetry operations. The normal forms of \cref{apx:tab} are the Bosonic counterpart of Table~\ref{tab:many_body_AZ}.}.
The refinement has two consequences. First, within a class, gapped
Hamiltonians with equal invariants can be deformed into each other without a quantum phase transition
(up to trivial bands, and for equal weak and zero-dimensional invariants). Second, a non-vanishing invariant mandates boundary modes that perturbations keeping the classifying symmetries and the gap cannot remove.
What a perturbation that breaks a classifying symmetry does to them cannot be known a priori: the
boundary modes are topologically mandated, but their protection is linked to the classifying symmetries.

\subsection{In search for a tight Bosonic analogue: context and strategy}

Next to basic quantum mechanics, the dichotomy between Fermions
and Bosons is the single most broadly dominant fact of nature every
physicist learns of. 
Complementary to the solid state physics community, mostly 
focused on the electronic degrees of freedom of condensed matter systems, there 
is a large community focused on systems of weakly-interacting, for the most part, Bosons. It includes quantum optics and descendants like cavity QED, optomechanics, 
cavity magnonics, and some systems of cold atoms. 
The foundation of their theories are the quadratic Bosonic Hamiltonians (QBHs), the many-body generalization of the 
simple harmonic oscillator, albeit quickly updated in one way or another to accommodate for dissipation, incoherent quantum processes, or non-linear corrections. 
Nonetheless, considering the overall picture, it seems important to ask this question: \textit{``What would be the theoretical framework for Bosons most tightly analogous to the Fermionic tenfold way?"}
This is not only a mathematical question. Indeed, one has to identify the relevant physical parameters that should frame a candidate answer. 
Not surprisingly, Bosons are different enough from Fermions that even agreeing on the best starting point is difficult \footnote{And not necessarily advisable; every good theory that does not contradict experimental input has a chance to help understand and analyze some experimental input. The extremely monolithic structure of the tenfold way is appealing but also peculiar}.
Hence, there are several competing proposals, all of them valid, interesting, with distinct technological implications, and more or less tested experimentally. 
This suggests that either the class of free Boson Hamiltonians is not structured enough to support an edifice as neat, comprehensive, and canonical as the Fermionic tenfold way, or that we have not yet uncovered the right foundation for it.

There are many confounders and defeaters not the least because, for better or for worse, we do have the tenfold way as \emph{the} example to somehow follow. We will explore the main ones next.
Let us fix the terminology. A \textit{defeater} is a structural difference between 
Fermions and Bosons that rules out a step of the Fermionic construction, so that the step has no Bosonic counterpart. They are manifestations of the fundamental dichotomy in the quantum
statistics of indistinguishable particles. A \textit{confounder} is 
a feature of Bosonic systems that does not rule out the analogy with Fermions but makes it easy to misjudge the physical implications of the analogy.

1) \textit{Quantum statistics (defeater).} 

For Fermions, the Pauli principle lets the ground state 
fill every band below the Fermi
level, so that a gap at the Fermi level is a many-body gap, and the topology of the filled bands
is a property of the ground state. Bosons have no Fermi sea: with particle number conserved, a QBH
has a ground state only if none of its single-particle energies is negative, and then no band lies below zero energy to carry an invariant.

2) \textit{The loss of Hermiticity (confounder).} For free Boson Hamiltonians that break the particle number symmetry and may support a true many-body gap, the equivalent of the Bogoliubov-de Gennes Hamiltonian of free Fermions is a non-Hermitian Bosonic dynamical matrix, see \cite{Flynn2020} for a detailed analysis. For this reason, some topological classifications of free Boson Hamiltonians are 
a direct application of the larger topological classification of non-Hermitian Hamiltonians; see for example \cite{PhysRevX.9.041015} and the recent comprehensive review \cite{Ashida02072020}.

3) \textit{Stability (confounder).} Quadratic Fermionic Hamiltonians are all dynamically and thermodynamically stable, and the quasiparticle vacuum is also the ground state. 
None of this is universally true of QBHs and it turns out to be a serious complication
and source of confusion. 
QBHs that are both dynamically and thermodynamically stable are necessarily topologically trivial
as far as their low-energy/low-temperature physics goes~\cite{PhysRevB.102.125127}. 
QBHs that are dynamically unstable~\cite{BARTON1986322, SUBRAMANYAN2021168470, Flynn2020} 
are important for the theory of quantum amplifiers and non-classical, squeezed
states of light~\cite{LEONHARDT199589}, but do not single out any one state of 
the many-Boson Fock space to play the privileged role of a ground state or at least 
a quasiparticle vacuum~\cite{Mariam2025, ughrelidze2026decouplingbandtopologycriticality}.
Finally, there is a gray area: dynamically stable QBHs that are not thermodynamically
stable. This subset does indeed display interesting topological physics~\cite{Peano2016_PhysRevX.6.041026, Chaudhary2021} but it cannot
be strictly singled out as a many-body symmetry class\footnote{Or by any known practical criterion
for that matter; only full diagonalization will suffice in general to diagnose dynamical stability
without concomitant thermodynamic stability}.

\begin{table}[]
    \centering
    \begin{tabular}{|l|c|c|}
        \hline 
        \ & \textbf{Bosons} & \textbf{Fermions}  \\
        \hline \hline 
        \textbf{Total particle number}   & ${\cal N}_B$ & ${\cal N}_F$ \\ 
        \hline
        \textbf{Spin rotations} & $j=0$ typical & $j=1/2$ typical \\
        \hline 
        \textbf{Time reversal}  & ${\cal T}^2=I_B$& ${\cal T}^2=(-I_F)^{{\cal N}_F}$\\        
        \hline 
        \textbf{Many-body induced chiral}  & \underline{does not exist} & exists thanks to Pauli exclusion\\
        \hline 
        \textbf{Squeezing transformations} &  exist, hyperbolic  & \underline{do not exist}, all\\ 
        \ & rotations of phase space & symmetry operations are compact\\
        \hline
    \end{tabular}
    \caption{This table summarizes the results of our qualitative comparison
    between Bosons and Fermions from the point of view of their basic many-body symmetries; it is
    useful to present it early but it foreshadows some of the later work in the paper. While
    in this comparative table we identify the total particle number operator for Bosons as ${\cal N}_B$,
    in the rest of the paper we denote this same operator simply as ${\cal N}$. 
}
    \label{tab:mbfbcomp}
\end{table}

4) \textit{Various import procedures (confounder).} 
An import procedure is a mapping of free Fermion systems to free Boson 
systems such that one can partially export ideas and tools from the 
Fermionic world into the world of free Boson systems. 
The simplest example is to rethink a Fermionic single-particle Hamiltonian
as a Bosonic single-particle Hamiltonian. Another noteworthy import 
strategy led to the discovery of the Bosonic Kitaev chain \cite{2018McDonald}. 
Further examples are
\cite{PhysRevB.102.125127} and \cite{PhysRevLett.122.143901, PhysRevA.103.033513}.
All these import strategies
lose in translation the many-body symmetry protection 
mechanism of the free Fermion systems because, with the single
exception of total particle number, the generic many-body symmetry 
operations of Fermions and Bosons do not correspond or correlate in any useful way, 
see Table~\ref{tab:mbfbcomp} for a comparative summary. 
Therefore, we avoid import-export strategies in this paper as a starting point. Instead, we  are looking for a framework that is both homologous, to the largest 
extent possible, to the many-body tenfold way \underline{and} native 
to Bosons.  
We will, however, manage to identify after-the-fact a few safe import procedures. 
Our import procedures are ``safe" in the sense that a Bosonic model imported from a Fermionic
model by way of the framework of this paper is explicitly many-body 
symmetry protected just like the original Fermionic model that is 
being imported.
The Bosonic SSH model is an example: its boundary zero modes are protected by particle number and by a local but not immediately apparent squeezing symmetry (\cref{sec:range,subsec:bosonicSSH}).

5) \textit{Too few interesting many-body symmetries (defeater).}
The idea of refocusing the tenfold way on spin \(j=1/2\) Fermions 
so that it can be fully grounded on many-body symmetry operations~\cite{HeinznerHuckleberryZirnbauer2005} 
does not qualitatively change the tenfold way but makes it easier to 
deploy for the analysis of experiments. Basic Bosonic many-body 
symmetries seem too simple to support anything like the tenfold way.
\footnote{This concerns the count of types, not the method, which carries over (\cref{sec:topological-classification}).}
Bosons carry integer spin. Time reversal therefore squares to one, and spin rotations act through real representations, so that neither supplies the quaternionic structure characteristic of the Fermionic classes AII, C, and CII. \footnote{Such a structure can still come from an internal symmetry of a particular platform: an $SU(2)$ that rotates a doublet of modes, two polarizations for example,  
gives the dynamical matrix the quaternionic structure~\cite{Rodman2014} that characterizes the type AII (Proposition~\ref{apx:other} in Appendix~\ref{app:nombchiral}). We do not count such symmetries among the classifying ones, because they are properties of a platform and not of Bosons as such} 
Less obvious, but somehow more dramatic,
Bosons do not support chiral pseudo-symmetries at the many-body 
level like Fermions do (see Appendix \ref{app:nombchiral}). 
A symmetry leaves the Hamiltonian invariant, while a chiral constraint says that some operation reverses it. For Fermions the exchange of creation and annihilation operators reverses every quadratic Hamiltonian, so that a reversal can always be restated as a symmetry; for Bosons there is no such exchange. What remains is this (Proposition~\ref{apx:chiral}): a reversal by an antiunitary operation is a squeezing symmetry in disguise, and a reversal by a unitary operation, the sublattice symmetry of the tenfold way, is not a symmetry. %
Physically, squeezing transformations are the most direct route to generating non-classical
states of light, the squeezed coherent states \cite{LEONHARDT199589}.
Perhaps not coincidentally, squeezing symmetry operations are also 
a key source of non-trivial Bosonic topological physics within our framework. 

The bottom line is that there may not exist a unique tight Bosonic analogue 
of the tenfold way. Something must give, 
and the different proposals in the literature reflect the choices of  
the authors. In this paper we explore the simplest implications of the following choices:
\begin{itemize}
    \item We consider all QBHs on equal footing and drop all stability constraints.
    \item We consider only symmetry and pseudo-symmetry conditions on the Bosonic
    dynamical matrix that descend
    from basic many-body symmetry operations in the textbook sense of Wigner~\cite{ballentine2014quantum}.  
    \item We prioritize bulk-boundary correspondences: what the boundary of a system of free Bosons carries, and what protects it.   
    \item We aim to identify the most basic non-trivial setup. More structure like, say,
    crystal symmetries, can be studied afterwards.
\end{itemize}
As we have mentioned, other choices are valid on different physical premises and/or 
priorities and have been investigated in the literature already. 

We can go ahead and offer some additional justification for our choices. 
The choice to admit only
constraints that descend from many-body symmetries is made for a physical reason. 
Such constraints can be diagnosed, imposed, and broken in an experiment without 
detailed knowledge of the microscopic Hamiltonian. 
This is an additional criterion on the protecting symmetries. It does not,
nor is meant to, yield a novel topological classification of bulk dynamical matrices. 

Having dropped all stability constraints, we ask of the dynamical matrix only that a suitable block (sub-matrix)
be a Fredholm operator on a half-space. The reason for this is structural. Much
of the literature on Bosonic band topology depends on whether the spectrum of $G$ is real, through
assumptions of thermodynamic or dynamical stability or through gaps on the real frequency
axis~\cite{Shindou2013, Peano2018, Zhou_2020, Chaudhary2021, PhysRevX.9.041015}. There is
no simple necessary and sufficient criterion for any of this. The only simple sufficient ones are the
Hermiticity of the relevant block, as for number-conserving QBHs, and the positivity of the
Hamiltonian matrix, that is, thermodynamic stability~\cite{Colpa1978}. Both are far from
necessary and, in general, the question can only be decided by diagonalizing $G$~\cite{Flynn2020}. Along the same lines of reasoning, a real spectrum is not a robust property. Where bands of opposite Krein signature meet,
arbitrarily small perturbations can move eigenvalues off the real
axis~\cite{GohbergIndefiniteLA, KapitulaKevrekidisSandstede2004, Barnett2013, Peano2016_PhysRevX.6.041026}.

The Fredholm property behaves in the opposite way on both counts. 
It is decided by the invertibility of the bulk symbol, a statement about singular values and not about eigenvalues, and
it survives every perturbation smaller than the protecting gap. The theory of Fredholm
operators and their indices is insensitive to whether the spectrum is real. A framework built on
many-body symmetries and the Fredholm property therefore needs no stability assumption and no
knowledge of the spectrum. The stability of singular values, as opposed to eigenvalues, under
perturbations is the elementary fact behind this~\cite{TrefethenEmbree2005, Ashida02072020}.

\section{\label{subsec:formalism-qbh}Background and methods}

\subsection{Quadratic Bosonic Hamiltonians (QBHs)}
\label{sec:background}

Here we introduce the mathematical background required to describe the many-body symmetries and establish the topological classifications. A good reference for this section is \cite{Flynn2020}.

\textit{The Bosonic dynamical matrix.}--- 
In this paper, the main objects of investigation are quadratic 
Bosonic Hamiltonians (QBHs). Let us introduce a finite set of Bosonic 
creation $a_j^\dagger$ and destruction $a_j$ operators. Taking
second quantization or field quantization as the point of reference,
the labels \(j=1,\dots,N\) are also labels of some basis of the 
Hilbert space of states of a single Boson. The creation and destruction
operators satisfy the canonical commutation relations
\begin{align*}
    [a_i,a_j^\dagger]=\delta_{ij}I_B, \quad
    [a_i^\dagger,a_j^\dagger]~=~[a_i,a_j]=~0.
\end{align*}
Here, $I_B$ is the identity operator of the many-Boson Fock space. 
A QBH is a Hermitian operator of the form 
\begin{equation}
\label{eq:tracefulQBH}
{\cal H}=\sum_{i,j}\left(K_{ij}a_i^\dagger a_j + \frac{1}{2}\Delta_{ij}a_i^\dagger a_j^\dagger +\frac{1}{2}\Delta_{ij}^*a_ja_i\right).
\end{equation}
The $N\times N$ Hermitian matrix $K$ is the single-particle Hamiltonian, and
the $N\times N$ matrix $\Delta$ is symmetric 
but otherwise arbitrary. The physical meaning of $\Delta$ is context-dependent.

Many interesting questions about ${\cal H}$ can be answered by investigating
a $2N\times 2N$ matrix built out of $K$ and $\Delta$. 
The starting point is to organize the Bosonic creation and destruction operators in a row array
as 
\begin{equation}
\label{eq:qbh:nambu-vector}
\Phi^\dagger=\begin{bmatrix}
a_1^\dagger &  \dots & a_N^\dagger & a_1& \dots  & a_N \end{bmatrix};
\end{equation}
$\Phi$ is the corresponding column array.
With these notations in place, the QBH can be compactly rewritten as
\begin{eqnarray}
    \nonumber
    {\cal H} = \frac{1}{2} \Phi^\dagger
   H\Phi-\frac{\tr K}{2}I_B,
    \quad H\equiv  \begin{bmatrix} K & \Delta \\ \Delta^* & K^*\end{bmatrix}= H^\dagger. 
\end{eqnarray}
In the same compact notation, the Heisenberg equation of motion for
the creation and destruction operators takes the form 
\begin{eqnarray}
\label{eq:Heisenberg} 
      \frac{d\Phi^\dagger}{dt} = \frac{i}{\hbar}[{\cal H}, \Phi^\dagger]=\frac{i}{\hbar}\Phi^\dagger G
\end{eqnarray}
in terms of the $2N\times 2N$ Bosonic dynamical matrix    
\begin{align}
    G=
    \begin{bmatrix} K & -\Delta\\ \Delta^* & -K^*\end{bmatrix}.
\end{align}
This non-Hermitian matrix is the key matrix we are after. A main outcome 
of our work will be diagnostic tools for detecting topologically protected boundary
zero modes of $G$. As we see from the Heisenberg equations of motion Eq.~\eqref{eq:Heisenberg}, these
topologically-mandated modes are stationary modes. 

We introduce the $2N\times 2N$ matrices
\begin{eqnarray}
    \tau_1\equiv \begin{bmatrix}0 & I_N \\  I_N & 0 \end{bmatrix},\quad
    \tau_2 \equiv \begin{bmatrix}0 & -iI_N \\  iI_N & 0 \end{bmatrix},\quad
    \tau_3 \equiv \begin{bmatrix} I_N & 0 \\ 0 & -I_N \end{bmatrix}
\end{eqnarray}
where $I_N$ is the $N\times N$ identity matrix (so that $I_1=1$). 
With this notation in place, one can rewrite the QBH directly in terms of its 
dynamical matrix as
$$
{\cal H} =\frac{1}{2} \Phi^\dagger G\tau_3\Phi -\frac{\tr(K)}{2}I_B \equiv \widehat{G}-\frac{\tr(K)}{2}I_B,
$$
that is, $G=H\tau_3$. The Hermitian matrix $H$ is used in this paper for one thing only: because $\tau_3$ is invertible, $G$ and $H$ have equally many zero modes, and the singular values of $G$ are the absolute values of the eigenvalues of $H$. In other words, the protecting gap can be determined more easily from $H$. 
The object of study however is $G$.
The shorthand notation $\widehat{G}\equiv \frac{1}{2} \Phi^\dagger G\tau_3\Phi$ will be very useful at times. One can check directly that the identities
\begin{eqnarray}
    \label{eq:Gstructure}
    \tau_1G^*\tau_1=-G,\quad \tau_3G^\dagger \tau_3=G
\end{eqnarray}
hold true and, conversely, a generic $2N\times 2N$ matrix that satisfies these two
identities can be traced back to some QBH. 
Another useful property is that the commutator of two QBHs $\widehat{G}_1$ and $\widehat{G}_2$ is 
another QBH. 
As a formula, $[\widehat{G}_1, \widehat{G}_2]=i\widehat{G}_3$ for
some QBH $\widehat{G}_3$. As things work out,  $G_3=-i[G_1,G_2]$.
In particular, two QBHs commute precisely when their associated
dynamical matrices commute.

\textit{Symmetry operations.}--- 
In quantum mechanics, a symmetry operation must be represented
by a unitary or anti-unitary transformation of the 
Hilbert space of physical states. For the systems investigated in this paper, the physical Hilbert 
space is the many-Boson Fock space. In this context, there is a 
special subset of symmetry operations, the ``Gaussian" symmetry operations, 
that map the Bosonic creation and annihilation operators to linear combinations 
of themselves that also satisfy the canonical commutation relations.
For the unitary case, every Gaussian symmetry operation ${\cal U}$ 
is obtained by exponentiation of some Hermitian quadratic Bosonic 
form ${\cal Q}$, that is, ${\cal U}=e^{i{\cal Q}}$. For the anti-unitary case, in order to describe explicitly the symmetry operation, 
one must add to the mix a  
time reversal or time reversal-like operation ${\cal T}$ such that  
\begin{eqnarray}
    \label{eq:timereversal}
    {\cal T}a_i{\cal T}=a_{i}, \quad 
{\cal T}a_i^\dagger {\cal T}=a_{i}^\dagger,\quad 
{\cal T}iI_B{\cal T}=-iI_B.
\end{eqnarray}
Then, one can describe an anti-linear Gaussian symmetry operation as 
${\cal V} =e^{i{\cal Q}'}{\cal T}$ for some other Hermitian quadratic 
form ${\cal Q}'$.

Now suppose that ${\cal U}{\cal H}{\cal U}^\dagger={\cal H}$.
What does this say about the Bosonic dynamical matrix $G$ of ${\cal H}$? To answer this 
question, we need to introduce the Bosonic dynamical matrix of the many-body 
symmetry generator
${\cal Q}$; let's call it $Q$ and set ${\cal Q}=\widehat{Q}$ without 
loss of generality. Then, one finds that $
e^{i{\cal Q}}{\cal H}e^{-i\cal{Q}}={\cal H}$ if and only if
$ e^{iQ}Ge^{-iQ}=G$. The same holds for the whole one-parameter group. 
The relation $e^{is{\cal Q}}{\cal H}e^{-is{\cal Q}}={\cal H}$ is true 
for all real $s$ if and only if $e^{isQ}Ge^{-isQ}=G$ for all real $s$ \footnote{A single operation would not do. For example, $e^{2\pi i{\cal N}}$ is a multiple of the identity.} or, equivalently,
\begin{align}
\label{eq:usymm}
    [Q, G]=0.
\end{align}  
By our discussion above, this is in turn completely equivalent to the many-body condition 
$[{\cal Q}, {\cal H}]=0,$ thus closing the circle of equivalent conditions.
In the anti-unitary case, 
if ${\cal V}{\cal H}{\cal V}^{-1}={\cal H}$ with ${\cal V} =e^{i{\cal Q}'}{\cal T}$,
then one finds that 
\begin{align}
\label{eq:ausymm}
    e^{iQ'}G^*e^{-iQ'}=G
\end{align}
with $Q'$ the Bosonic dynamical matrix of ${\cal Q}'$ and this is as good
as it gets; there is no further simplification.

\subsection{Computational methods}
\label{sec:methods}

This paper relies on analytical derivations, numerical experiments and, for part of its mathematics, on proofs that have been checked by a computer.

\textit{Numerical experiments.} The numerical work uses only standard linear algebra. For
finite systems we compute the eigenvalues and the singular values of the dynamical matrix. For
translation-invariant systems, we evaluate the bulk invariants on a grid of the Brillouin zone
~\cite{AvronSeilerSimon1983, FukuiHatsugaiSuzuki2005, VanderbiltBook2018}. In particular,
winding numbers are calculated from the phase of the symbol and Chern numbers from the projector 
formula and, in one case, from link variables. A
boundary mode is discerned from a bulk level by how its eigenvalue, and its weight at the
boundary, scale with the size of the system~\cite{Kitaev_2001}. 
The code that produces the figures and the numbers
quoted in the text is available at \url{https://github.com/emiliocobanera/MBSP-BBB} and archived at~\cite{zenodo}.
The README of the repository lists, for each figure and each number quoted, the script that produces it and the line of its output to look at.

\textit{Formal verification.} Part of the mathematics of the appendices has been verified with the proof assistant Lean~4~\cite{deMouraUllrich2021} and its mathematical library Mathlib~\cite{mathlib2020}. A statement and its proof are written in the formal language of the proof assistant, which checks every step, down to the axioms of its logic and the definitions of the library, and accepts the statement only if no step is missing. 
What such a proof check does not certify is that the formal statement 
says what the paper means. That remains a matter that scientists have 
to decide. For this reason, the Lean sources list, for each statement of this paper that has been verified, the theorems that formalize it. 
There are two more limitations. First, what we have verified with the proof assistant are statements about finite matrices and,
in a few places where the library Mathlib supports it, 
about operators on a Hilbert space. 
The step
that leads from operators on Fock space to these matrices is standard and 
a good example of a mathematical manipulation that is
not formalized because the library does not yet contain the theory 
it needs for this task.
Second, the index theorems of Appendix~\ref{app:index}, Proposition~\ref{fu:prop:gappable} and
Theorem~\ref{fu:thm:complete} rest on index theory and $K$-theory, which the library does not
yet contain. They are taken from the literature and so, from the 
point of view of the theorem proof assistant, enter the formal 
statements as hypotheses where they are needed. 
Statements marked \textsf{L} in their heading have been verified in this sense as statements about finite matrices or about operators on a Hilbert space; for statements marked \textsf{(L)}, parts of the statement or steps of its proof have been verified.
The Lean sources~\cite{zenodo} include a table
that lists, label by label, the statements of this paper that have been verified.

\section{\label{sec:topological-classification} The  many-body symmetry classes}

In this section we introduce the basic many-body symmetry operations that
we single out as Bosonic classifying symmetries and  characterize the 
algebraic structure of the associated many-body symmetry classes. 
This portion of the analysis is independent of the space dimension. 
To confirm that our many-body symmetry classes can indeed support interesting topological 
physics, we establish a number of their topological classifications and a bulk-boundary correspondence in various space dimensions in the next section. 
The two aspects, the classification and the correspondence, are not 
independent within our framework because they
both follow from index theorems. 

\subsection{The classifying symmetry operations}
\label{subsubsec:ContinuousSymmetries}

Let us introduce, together with some physical justification, the basic Bosonic many-body 
symmetries that we single out for classification purposes.

\smallskip 
\textit{Time reversal: ${\cal T}$}---
Due to the general interplay between rotations and time reversal~\cite{ballentine2014quantum}, 
the time reversal operation for Bosons must satisfy ${\cal T}^2=1_B$. 
For a suitable choice of single-particle state labels, we can stick with
the time reversal symmetry operation of Eq.~\eqref{eq:timereversal} as
representing the physical time reversal operation with respect to a suitably
chosen set of single-Boson states, the ones labeled as $j=1, \dots, N$. 
\smallskip

\textit{Particle number and squeezing symmetry operations: ${\cal N}$, ${\cal S}$.}---
Two of the three basic classifying symmetries
are generated by (combinations of) the following Hermitian quadratic Bosonic forms.
\begin{align}
    \label{eq:stN}
    &\bullet \quad \mbox{The total Boson number operator}\ \ {\cal N} = %
    \frac{1}{2}\sum_j (a_j^\dagger a_j + a_ja_j^\dagger)=\widehat{\beta_3},\\
    \label{eq:stS1}
    &\bullet \quad \mbox{ an on-site squeezing transformation}\ \ {\cal S}_1=%
    \frac{i}{2}\sum_j (a_j^{\dagger\, 2}- a_j^{2})=\widehat{\beta_1},\ \mbox{and} \\
    \label{eq:stS2}
    &\bullet \quad \mbox{another on-site squeezing transformation}\ \ {\cal S}_2%
    =\frac{1}{2}\sum_j  (a_j^{\dagger\, 2}+ a_j^{2})=\widehat{\beta_2}.
\end{align}
The associated Bosonic dynamical matrices are  
\begin{equation}
\label{eq:betas}
\beta_1=-i\tau_1,\quad \beta_2=\tau_1\tau_3=-i\tau_2,\quad \beta_3=\tau_3.
\end{equation}
One can check (with very
little effort if one recalls the discussion following Eq.~\eqref{eq:Gstructure}) that 
\begin{eqnarray}
    \label{eq:comms}
    [{\cal S}_1, {\cal S}_2]= - 2i {\cal N},\quad
    [{\cal N}, {\cal S}_1]=2i{\cal S}_2,\quad
    [{\cal N}, {\cal S}_2]=-2i{\cal S}_1.
\end{eqnarray}
The interplay with time reversal is
\begin{eqnarray}
    \label{eq:TvsNS}
    {\cal T} \widehat{\beta}_1{\cal T}=-\widehat{\beta}_1,\quad
    {\cal T} \widehat{\beta}_2{\cal T}=\widehat{\beta}_2,\quad
    {\cal T} \widehat{\beta}_3{\cal T}=\widehat{\beta}_3.
\end{eqnarray}

With hindsight, for classification purposes, the best way to handle the pair of squeezing transformations is to investigate classes of Hamiltonians that commute 
with some fixed combination
\begin{align}
    {\cal S}=\cos(\theta){\cal S}_1+\sin(\theta){\cal S}_2=e^{-i\theta{\cal N}/2}{\cal S}_1e^{i\theta {\cal N}/2}.
\end{align}
No information is lost (with respect to keeping both ${\cal S}_1$ and 
${\cal S}_2$ in the picture as separate constraints) because a class 
of Hamiltonians that commute with both squeezing transformations can be equivalently 
characterized as being a class that commutes with a single, conveniently
chosen ${\cal S}$ and ${\cal N}$. Notice however that, generically, ${\cal S}$
does not commute with ${\cal T}$.

As a running example, consider the Bosonic Kitaev chain~\cite{2018McDonald} (BKC)
$${\cal H}=\frac12\sum_j\big(it\,a_ja_{j+1}^\dagger+i\delta\,a_j^\dagger a_{j+1}^\dagger+{\rm h.c.}\big)$$
with $t$ and $\delta$ real. It commutes with ${\cal S}_1$ and, for
$\delta\neq0$, it commutes with neither ${\cal N}$ nor ${\cal T}$. We follow the BKC 
through the paper. It belongs to the squeezing class of the next subsection, and its 
winding number and boundary modes are worked out within this framework 
in \cref{fu:subsec:guide-bkc}.

\smallskip

\textit{Rotations.}---
In this paper, by a rotation symmetry operation we mean, quite literally, 
the quantum implementation of a spatial rotation. Bosons can support integer-spin 
$j=0, 1, 2, \dots$ rotation symmetry operations. On a lattice, a rotation can
act at most as an on-site spin rotation. The minimal physical setup is that of 
$j=0$ spin rotations and so we zoom in on this simplest case. 
Practically, this means that, for Bosons, internal rotations drop off the picture altogether.
\smallskip

\textit{Bosons do not support chiral constraints
of the Bosonic dynamical matrix at the many-body level.}---
For context, let us recall that the chiral classes of the tenfold way are 
AIII and BDI, see Table~\ref{tab:many_body_AZ}.
Within the many-body framework, the root of the single-particle chiral pseudo-symmetry 
is a many-body anti-unitary symmetry operation that exchanges Fermionic 
creation and annihilation operators, schematically, $c\leftrightarrow c^\dagger$. 
This many-body symmetry operation, combined with total Fermion number, induces
the single-particle chiral symmetry of class AIII, and, these two plus 
spin $j=1/2$ rotations and time reversal yield the class BDI. 
At the single-particle level, it all boils down to the chiral  constraint 
$cKc=-K$ for some $N\times N$ matrix $c=c^{-1}=c^\dagger=c^*$. The difference 
between AIII and BDI is in the structure of $K$, not in the properties of the 
chiral pseudo-symmetry $c$; see Ref.~\cite{2023Alase} for a detailed explanation.

It is our contention in this paper that there is no good way to export any of 
this Fermionic many-body structure to Bosons because the exchange 
$a\leftrightarrow a^\dagger$ that should 
take the place of the Fermionic exchange $c\leftrightarrow c^\dagger $ cannot be 
implemented by way of a unitary or anti-unitary transformation of the many-Boson 
Fock space. To see why, consider first for context 
a many-Fermion state $|n_1^F,\dots, n_N^F\rangle$ labeled by occupation numbers
$n^F_j=0$ or $n^F_j=1$ for $j=1,\dots,N$. One can extend the mapping
$$
|n_1^F,\dots, n_N^F\rangle\mapsto|1-n^F_1,\dots, 1-n^F_N\rangle\quad \mbox{(many-body particle-hole transformation)}
$$
of many-Fermion states linearly or anti-linearly (this is a secondary consideration \cite{Zirnbauer2021}) 
to the whole many-Fermion Fock space. The resulting unitary or anti-unitary 
transformation exchanges the Fermionic creation and annihilation operators.
By contrast, for Bosons, the occupation numbers $n^B_j$ are not bounded above.
Thus, the mapping that would play the same role for Bosons,
$$
|n_1^B,\dots, n_N^B\rangle\mapsto|\infty-n^B_1,\dots, \infty-n^B_N\rangle,
$$
is ill-defined: there is no way to implement
the exchange $a\leftrightarrow a^\dagger$  by
way of a unitary or anti-unitary transformation of the many-Boson Fock space.

There is admittedly more work to be done to go from here to a definitive decision to 
reject chiral pseudo-symmetries for Bosons within a many-body framework. The mathematical 
arguments are collected in Appendix~\ref{app:nombchiral}. We also investigate
which operations can reverse a quadratic Bosonic Hamiltonian at all (Proposition~\ref{apx:chiral}).
We summarize the intuitive, comparative picture that emerges from everything we have said so 
far in Table~\ref{tab:mbfbcomp}.

\subsection{Structure of the symmetry classes}
A symmetry class is a class of QBHs such that every member is left invariant by some fixed set of symmetry operations. Space dimensionality plays no role at this basic level of classification. It is sensible to include in this framework a class for which the set of non-trivial (that is, different
from $1_B$) symmetry operations is empty. Every QBH belongs to this class. The opposite situation is the class containing only the zero QBH with dynamical matrix $G=0$. As it turns out, for Bosons, the classifying symmetries are strong enough
to generate this most uninteresting class. In between these two extreme cases, the symmetry conditions induce some general structure on the dynamical matrices of the members of a symmetry class. Zooming in on our specific scenario, we will consider time reversal ${\cal T}$, total Boson number
${\cal N}$, a squeezing operation ${\cal S}$, and combinations thereof. 

These three are chosen in the same way as the four operations of the Fermionic framework (\cref{sec:context-strategy}): on physical grounds, as the on-site operations natural to the particles, and without a claim that they are exhaustive. For a single Bosonic mode the choice is nearly forced. Quadratic Hamiltonians of one mode generate three kinds of operation, particle number, squeezing, and the one generated by the free particle Hamiltonian $\frac{1}{2}p^2$, and the last adds no type (Proposition~\ref{apx:other}). Operations that act on several modes of a unit cell at once are properties of a platform; they can be added in the same way and may realize further types. The outcome also mirrors the Fermionic one. For Fermions, sixteen classes realize the ten types, with repetitions; here, seven classes realize four of them, A, AI, BDI and D, with AI occurring more than once (\cref{apx:tab,fu:tab:strong}). That all ten types appear for Fermions is a property of particles with charge and spin one half, and it is not a standard that Bosons
need uphold \textit{a priori}: the parallels are in the method, not in the count.

\begin{figure}[t]
    \centering
    \includegraphics[width=0.8\columnwidth]{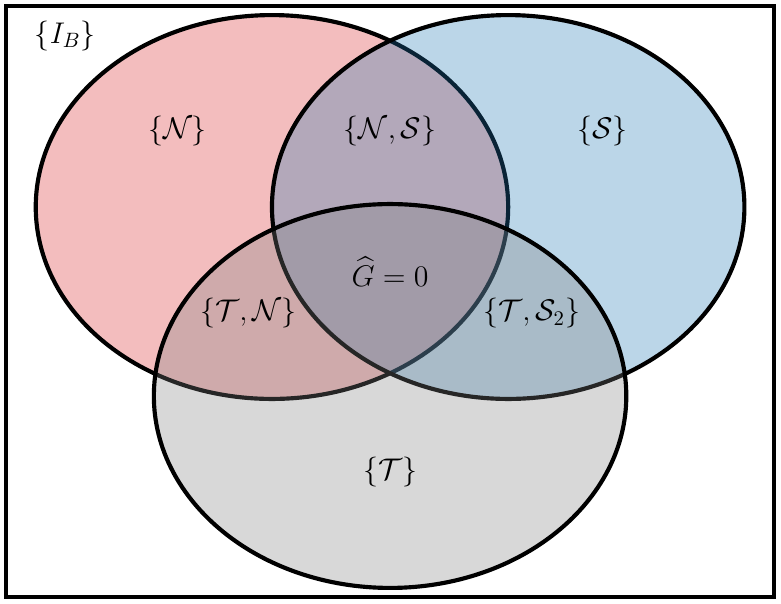}
    \caption{
    Overview of the different Bosonic many-body symmetry classes and their set relationships.
    The Bosonic many-body symmetry operations are time-reversal $\mathcal T$, squeezing $\mathcal{S}$, and total particle number $\mathcal{N}$. For Bosons, chiral pseudo-symmetries of the sublattice type are not supported at the many-body level; see Appendix~\ref{app:nombchiral}. Some of the many-body symmetry classes naturally admit Cartan labels (in bold font)
    with the same mathematical structural meaning as in Ref.~\cite{PhysRevB.55.1142}.}
    \label{fig:topo-classes}
\end{figure}

The main results of this section of the paper are summarized in the table of normal forms, 
\cref{apx:tab}, and those of the next section in \cref{fu:tab:path:index,fu:tab:path:bbc,fu:tab:strong}.
\Cref{fig:topo-classes} provides a more visual presentation of some of the same information. 
It is convenient to develop some notation for the symmetry classes.  
The notation \(\{\cdots\}\) means ``the set of all one-dimensional QBHs invariant
under every operation in the list \(\cdots\)." 
Hence, \(\{I_B\}\) denotes the set of all QBHs, as there are no non-trivial symmetry constraints.
In \cref{sec:applications} we investigate, as concrete examples, the Bosonic Kitaev chain, Barnett's 
chain, and a stack of Kitaev chains as representatives of the squeezing class $\{{\cal S}\}$
in dimensions $d=1,2$. As examples of models in the class $\{{\cal N},{\cal S}\}$, we investigate
the Bosonic SSH model and a two-dimensional model that we introduce. The Bosonic Chern insulator 
makes a very brief appearance as a member of the class $\{{\cal N}\}$ in $d=2$. 

\smallskip
 
\textit{Class $\{I_B\}$: the ``symplectic class."}---
This is the symmetry class of Bosonic dynamical matrices 
subject to no many-body symmetry constraints. This class
contains every other class, see Fig.~\ref{fig:topo-classes} and 
has no Fermionic counterpart. It realizes, as a class of physical models,
the real Lie algebra $\mathfrak{sp}(2N, \mathds{R})$ which cannot
possibly be realized in its totality by Fermions. 

We already discussed
the structure of the 
general member of this class, recall
Eq.~\eqref{eq:Gstructure},  but let us 
revisit it here with the excuse of introducing some useful
notation. 
We decompose the general Bosonic dynamical matrix as
\begin{align}
\label{eq:gen_bdm}
G=\begin{bmatrix} 
K& -\Delta\\
\Delta^* & -K^* \\
\end{bmatrix}=\begin{bmatrix} S_3 + i A & -S_2 - iS_1\\ S_2-iS_1 & -S_3 + iA \end{bmatrix}
= \beta_1 \otimes S_1 + \beta_2 \otimes S_2 + \beta_3 \otimes S_3 + i 1_2\otimes A
\end{align}
 in terms of the real matrices
\begin{eqnarray}
    S_1=\Im(\Delta),\quad S_2=\Re(\Delta), \quad S_3=\Re(K),\quad A=\Im(K)
\end{eqnarray}
that are the real and imaginary parts of $K$ and $\Delta$. 
The important point is that the matrices $S_i$, $i=1, 2, 3$ are necessarily
real symmetric and the matrix $A$ is necessarily real antisymmetric. 
The $\beta$ matrices in this equation are the $2\times 2$, that is, $N=1$ versions 
of the $2N\times 2N$ matrices of Eq.~\eqref{eq:betas}. 
\smallskip

\textit{Class $\{{\cal T}\}$.}--- 
The Bosonic dynamical matrix of a QBH in this symmetry class is of the 
form
$$
    G_{\cal T} = \beta_2\otimes S_2+\beta_3\otimes S_3,
$$
recall Eq.~\ref{eq:gen_bdm}.
Within the framework introduced in Appendix~\ref{app:nombchiral}
on chiral pseudo-symmetries, this is an example of a 
chiral Bosonic symmetry class that arises as 
a many-body symmetry class. As a formula, 
$$ \{G_{\cal T}, \tau_1\}=0, \quad \tau_1=\tau_1^*=\tau_1^T=\tau_1^{-1}$$
and, conversely, any Bosonic dynamical matrix that anticommutes with
$\tau_1$ is invariant under time reversal. 
 Let us transform the Bosonic dynamical matrix
$G_{\cal T}$ to the off-diagonal basis determined by
the chiral symmetry $\tau_1$. In this basis, the same 
for all members of the symmetry class, it takes the 
auxiliary form 
$$
X_{G_{\cal T}}= MG_{\cal T}M^{-1} = 
\begin{bmatrix}
0 & - S_2+S_3 \\
S_2+S_3 & 0
\end{bmatrix}.
$$ 
Here $M=\tau_1E$, where $E=(\tau_1+\tau_3)/\sqrt2$ is the change to the eigenvectors of $\tau_1$ used in Appendix~\ref{app:quadrature}; $M\tau_1M^{-1}=-\tau_3$, and the form above is that of \cref{apx:EGE} with its two blocks exchanged. Hence, the Bosonic dynamical matrices in this 
class are parametrized by two independent real symmetric
matrices.  
\smallskip

\textit{Class $\{ {\cal N}\}$: the Bosonic class A.}--- 
This is the class of QBHs that conserve total Boson number.
In this class, 
$$ G_{\cal N}=\begin{bmatrix} K & 0\\0 &-K^*\end{bmatrix}
$$
and so Bosonic dynamical matrices are parametrized by a Hermitian matrix. 
It is safe to label this class A in analogy with Fermions.
It is also relatively straightforward to export mathematical results from the tenfold 
way class A into this Bosonic class, including information about 
topological classifications and bulk-boundary correspondences in various
space dimensions.
\smallskip

\textit{Class $\{{\cal S}\}$: the ``squeezing class."}---
This is the class of Bosonic dynamical matrices that commute
with the Bosonic dynamical matrix $\beta=\cos(\theta)\beta_1+\sin(\theta)\beta_2$ 
of ${\cal S}$. Working out the details, one finds that 
\begin{align*}
G_{{\cal S}}=\beta \otimes S 
+i I_2\otimes A,\quad S\equiv \cos(\theta) S_1+\sin(\theta)S_2=S^T=S^*.
\end{align*}
There is a similarity transformation $M$ that diagonalizes $\beta$ and
block-diagonalizes $G_{{\cal S}}$. The auxiliary block-diagonal matrix is
\begin{eqnarray}
\label{eq:aux_b1}
X_{G_{\cal S}} &=& MG_{{\cal S}}M^{-1} = i \begin{bmatrix}N & 0\\
0 & -N^T\end{bmatrix},\quad N\equiv A-S.
\end{eqnarray}
Any real matrix can be obtained from some $G_{\cal S}$. 
Hence, this class is parametrized by the real matrices. 

The Fermionic class parametrized by the real matrices is BDI, see 
Table~\ref{tab:many_body_AZ}. However, the structure of the 
parametrization is different (see Ref.~\cite{2023Alase} for details)
and the differences are strong enough that one cannot borrow
results from the Fermionic class BDI for analyzing this Bosonic class ${\cal S}$.
The best way to describe the structure of this class is to
notice that it is isomorphic, as a real Lie algebra, to $\mathfrak{gl}(N,\mathds{R})$,
the Lie algebra of the general real linear group. Importantly, this group is not compact.

\textit{Class $\{{\cal T}, {\cal N}\}$: a dynamically stable class AI.}---
In this class,
$$
G_{{\cal T},\, {\cal N}}= \beta_3\otimes S_3=\tau_3\otimes S_3,
$$
and so the Bosonic dynamical matrices are parametrized by a 
real symmetric matrix. Importantly, the parametrization is such
that $G_{{\cal T},\, {\cal N}}$ is always diagonalizable and its
spectrum is purely real. It is safe to label this class AI in analogy with
Fermions and to borrow mathematical results from the tenfold way in any
space dimension~\cite{2016Chiu}.
The class AI is topologically trivial in one dimension.
\smallskip

\textit{Class $\{{\cal T}, {\cal S}_2\}$: a dynamically unstable class AI.}---
In order to define this many-body symmetry class, 
one must restrict the squeezing transformation to 
${\cal S}_2$ as it is the only one 
that commutes with  ${\cal T}$. The dynamical matrices in this class are 
\begin{eqnarray}
\label{eq:a2unstable}
 \quad G_{{\cal T}, {\cal S}_2}= \beta_2\otimes S_2=-i\tau_2\otimes S_2.   
\end{eqnarray}
Hence, they are again parametrized by the 
real symmetric matrices in such a way that $ \quad G_{{\cal T}, {\cal S}_2}$
is always diagonalizable. However, in this case, the spectrum is purely
imaginary ($\pm i$ times the eigenvalues of $S_2$). Hence, apart from the zero QBH, 
this is a class of dynamically unstable systems exclusively.
\smallskip

\textit{Class $\{{\cal N}, {\cal S}\}$: The Bosonic class D.}---
In this class, 
\begin{eqnarray}
    \label{eq:bosonicD}
    G_{{\cal N}, {\cal S}}= iI_2\otimes A.
\end{eqnarray}
At this point, for Bosons, the analysis branches out precisely
because of the difference between Fermions and Bosons in terms of many-body
symmetries. For Bosons, if the number of degrees of freedom 
per lattice site is odd, then this symmetry class is 
topologically trivial. However, if the number of 
Bosonic degrees of freedom per lattice site is even, then 
it is safe to label this class D and to borrow tools and
results from the tenfold way in any number of dimensions~\cite{2016Chiu}.
The physics however of the two realizations of the class D, the Fermionic realization
on one hand and the Bosonic realization on the other, is wonderfully 
different, most importantly, in terms of issues of robustness.
\smallskip

\textit{Class $\{{\cal T}, {\cal N}, {\cal S}\}$.}---
This symmetry class contains the zero QBH only, that is, $G=0$
is the only member. 

\textit{The classes in the non-Hermitian classification.}--- Ref.~\cite{PhysRevX.9.041015} classifies
non-Hermitian matrices by pseudo-symmetry constraints, and separately for point gaps and for 
line gaps. Section~VIII of that paper zooms in on free Bosons. The matrix $\sigma_zH_{\rm BdG}$ of 
that reference is our $G$, up to conventions, and the gap condition $\det G(\mathbf{k})\neq0$ of 
\cref{sec:B-Bs} is a point gap at zero. The many-body symmetry classes of this paper realize some of 
the entries of that classification, see \Cref{fu:tab:comparison}. The last column is the Altland-Zirnbauer 
type of the block that the many-body symmetries single out (Proposition~\ref{apx:reduction}), and the 
classifying space of a row lists the groups of strong invariants in the dimensions $d=0,1,2,\dots$.

\begin{table*}[t]
\centering
\small
\setlength{\tabcolsep}{4pt}
\renewcommand{\arraystretch}{1.25}
\resizebox{\linewidth}{!}{%
\begin{tabular}{|l|l|l|c|c|}
\hline
This paper& Class in Ref.~\cite{PhysRevX.9.041015} & Entry in Ref.~\cite{PhysRevX.9.041015} & Classifying  & Block \\
 & & & space & type\\
\hline\hline
$\{I_B\}$, gap at zero & class C with pseudo-Hermiticity $\eta_-$ & Table IX, point gap & ${\cal R}_0$ & AI\\
\hline
$\{{\cal T}\}$, gap at zero & class CI with pseudo-Hermiticity $\eta_{+-}$ & Table IX, point gap & ${\cal R}_0\times{\cal R}_0$ & AI $\oplus$ AI\\
\hline
$\{{\cal S}\}$, gap at zero & class AI, for the real block $N$ & Table IV, point gap& ${\cal R}_1$ & BDI\\
 & & (Table I of Ref.~\cite{2018Gong}) & & \\
\hline
$\{{\cal N}\}$& Hermitian block $K$ & tenfold way & ${\cal C}_0$ & A\\
\hline
$\{{\cal T},{\cal N}\}$, $\{{\cal T},{\cal S}_2\}$& real symmetric blocks $S_3$, $S_2$& tenfold way & ${\cal R}_0$ &  AI\\
\hline
$\{{\cal N},{\cal S}\}$ & real antisymmetric block $A$ & tenfold way &  ${\cal R}_2$ & D\\
\hline
\end{tabular}}
\caption{Dictionary between the Bosonic many-body symmetry classes of this paper and the symmetry
classes of non-Hermitian matrices of Ref.~\cite{PhysRevX.9.041015}. The classifying spaces are,
for $d=0,1,2,\dots$, 
${\cal R}_0=\mathds{Z},0,0,0,2\mathds{Z},0,\mathds{Z}_2,\mathds{Z}_2$, ${\cal R}_1=\mathds{Z}_2,\mathds{Z},0,0,0,2\mathds{Z},0,\mathds{Z}_2$, 
${\cal R}_2=\mathds{Z}_2,\mathds{Z}_2,\mathds{Z},0,0,0,2\mathds{Z},0$, and 
${\cal C}_0$: $\mathds{Z},0,\mathds{Z},0,\dots$. This assignment agrees with  
\cref{fu:tab:strong} in every row. The squeezing class does not appear in that reference
as a class of Bosonic systems. The entry quoted is the one for a real matrix, which is what the
squeezing symmetry reduces $G$ to.}
\label{fu:tab:comparison}
\end{table*}

\section{\label{sec:B-Bs} Bulk-boundary correspondences}
\label{fu:sec:summary}

Having thoroughly grounded Bosonic symmetry classes on many-body symmetries
in the previous section, we still find that, with two notable exceptions, the symplectic
and squeezing classes,
the Bosonic many-body symmetry classes can be handled by importing parts of 
the mathematical framework underlying the tenfold way.   
The main difficulty in these latter situations is keeping track 
of the physical differences, including physical protection mechanisms.  
An interesting example is the class $\{{\cal N}, {\cal S}\}$,
which can safely be labeled as a class D. This class is the very embodiment
of antisymmetric math, so much so that it is the Fermionic class \textit{par excellence},
obtained, for Fermions, with no need to invoke any additional many-body symmetry 
conditions whatsoever (see Table~\ref{tab:many_body_AZ}). For Bosons, the opposite is true:
it takes about as many basic Bosonic many-body symmetry conditions as one can impose to 
pin down this Altland-Zirnbauer class.  
This section gives the complete account of bulk-boundary correspondences 
for all seven Bosonic many-body classes. We explain, for each case, 
what a boundary must carry, and where proofs of the claims can be found.
Where the literature has the proof, we simply quote it. Our own proofs for the rest, 
which are collected in the appendices, are narrowed down to what is specific to
Bosons. In this spirit, we are especially interested in the symplectic class $\{I_B\}$ 
and the squeezing class $\{{\cal S}\}$, where the dynamical matrix itself is the
focus of the investigation.

This section is about the correspondences. A
bulk-boundary correspondence relates a topological 
invariant of the translation-invariant bulk to the
zero modes that the same system must have on a half-infinite lattice, which a finite system
shows at its boundaries as pseudo-modes, annihilated by $G$ up to an error that is exponentially small in the size. Where $G$ is normal, these are modes of exponentially small frequency (\cref{fig:IndexThrms}) just as for Fermions. The situation is
more interesting in the non-normal classes.
We show which many-body symmetry calls for which index theorem and
list the correspondences class
by class (\cref{fu:tab:path:index,fu:tab:path:bbc}). Next
we separate what is inherited from the tenfold way from what is
new and Bosonic. %
\Cref{fu:subsec:zerospace} collects what the index theorems
leave open about Bosonic zero boundary modes. Finally, 
\cref{sec:range} discusses other presentations of the
classifying symmetries. 

The topological classification that goes with the
correspondences of this section, in all dimensions, is \cref{fu:tab:strong}, and it agrees with the classification
of non-Hermitian systems (\cref{fu:tab:comparison}). The classifying groups are known. What this
section adds is the route from the many-body symmetries to the correspondences, and the
correspondences themselves where the dynamical matrix is not normal.

\subsection{Many-body symmetry protected bulk-boundary correspondences}

The results of this section and of the appendices can be organized as a path
\begin{center}
\textbf{many-body symmetry} $\ \longrightarrow\ $ \textbf{normal form of} $G$ $\ \longrightarrow\ $ \textbf{Fredholm operator}
$\ \longrightarrow\ $ \\ $\ \longrightarrow\ $ \textbf{index theorem} $\ \longrightarrow\ $ \textbf{bulk-boundary correspondence}
\end{center}
for every many-body symmetry class. The first steps are the base of this paper. As we showed, the many-body symmetries of a
class fix a block of $G$. The block in turn 
fixes the kind of half-space operator, and the kind of
operator and space dimension fixes the index theorem that the 
many-body symmetry class calls for. The index theorems themselves are
quoted from the literature. So is every correspondence that the literature already has for the block. Our proofs are kept for what 
is specific to Bosons. \Cref{fu:tab:path:index,fu:tab:path:bbc}
summarize the result and say, entry by entry, where it is proved.

\begin{table*}[t]
\centering
\footnotesize
\setlength{\tabcolsep}{3pt}
\renewcommand{\arraystretch}{1.3}
\begin{tabular}{|c|c|c|c|}
\hline
Class & Block fixed by & Half-space & Index \\
      & the symmetry   & operator   & theorem \\
\hline\hline
\multicolumn{4}{|l|}{\textit{$G$ is normal: on any lattice its spectrum is given by one Hermitian block}}\\
\hline
\rowcolor{gray!20}
$\{{\cal N},{\cal S}\}$ & $A$ real & real skew-adjoint; & II: $\mathds{Z}_2$ \\
\rowcolor{gray!20}
 & antisymmetric & loop for $d=2$ & III: $\mathds{Z}$ \\
\hline
$\{{\cal N}\}$ & $K$ Hermitian & self-adjoint; & III: $\mathds{Z}$ \\
 & & loop for $d=2$ & \\
\hline
$\{{\cal T},{\cal N}\}$, $\{{\cal T},{\cal S}_2\}$ & real symmetric & self-adjoint, real & none \\
 & & & (III gives 0) \\
\hline
\multicolumn{4}{|l|}{\textit{$G$ is not normal: an index, where there is one, counts the zero modes, and the rest is read from $G$}}\\
\hline
\rowcolor{gray!20}
$\{{\cal S}\}$ & $N$ real & Fredholm, & I: $\mathds{Z}$ \\
\rowcolor{gray!20}
 & & not self-adjoint & \\
\rowcolor{gray!20}
 & & index zero on the real axis & parity: $\mathds{Z}_2$ \\
\hline
$\{{\cal T}\}$ & two real & self-adjoint, real & none \\
 & symmetric & & (III gives 0) \\
\hline
$\{I_B\}$ & $H=G\tau_3$ Hermitian & self-adjoint, real & none \\
 & $G-\omega$, $\omega$ real & Fredholm & (I gives 0) \\
\hline
\end{tabular}
\caption{Which many-body symmetry calls for which index theorem? The index theorems
are I (Gohberg-Krein), II (mod-two index of real skew-adjoint Fredholm operators), and III
(spectral flow equals Chern number); they are quoted from the literature, with their references,
in \cref{app:index}. The classes are
grouped by whether the dynamical matrix is normal: it is Hermitian in the three classes that
conserve particle number and anti-Hermitian in $\{{\cal T},{\cal S}_2\}$.
The Hermitian matrix $H=G\tau_3$ is real in the sense that $\tau_1H^*\tau_1=H$.
Shaded: the classes with protected zero modes in one dimension. The next table,
\cref{fu:tab:path:bbc}, lists the bulk-boundary correspondence that follows, row by row.}
\label{fu:tab:path:index}
\end{table*}

\begin{table*}[t]
\centering
\footnotesize
\setlength{\tabcolsep}{3pt}
\renewcommand{\arraystretch}{1.3}
\resizebox{\linewidth}{!}{%
\begin{tabular}{|c|l|c|l|}
\hline
Class & Bulk-boundary correspondence & Admissible & Proved in\\
      &  & frequencies & \\
\hline\hline
\multicolumn{4}{|l|}{\textit{$G$ is normal: on any lattice its spectrum is given by one Hermitian block}}\\
\hline
\rowcolor{gray!20}
$\{{\cal N},{\cal S}\}$ & $d=1$: one Boson zero mode & zero only & Thm.~II; Prop.~\ref{fu:prop:NS1d}\\
\rowcolor{gray!20}
 & $d=2$: chiral boundary bands through zero & & Thm.~III; Prop.~\ref{fu:prop:NS2d}\\
\hline
$\{{\cal N}\}$ & $d=1$: none & real axis & Lemma~\ref{apx:noindex}\\
 & $d=2$: chiral boundary bands in every gap & & Thm.~III\\
\hline
$\{{\cal T},{\cal N}\}$ & none for $d\leq3$ & real axis; & Lemma~\ref{apx:noindex};\\
 $\{{\cal T},{\cal S}_2\}$ & & imaginary axis & Thm.~\ref{fu:thm:complete}\\
\hline
\multicolumn{4}{|l|}{\textit{$G$ is not normal: an index, where there is one, counts the zero modes, and the rest is read from $G$}}\\
\hline
\rowcolor{gray!20}
$\{{\cal S}\}$ & $d=1$: $|w|$ commuting conserved quadratures & imaginary & Thm.~I; Prop.~\ref{apx:S1d}\\
\rowcolor{gray!20}
 & $d\geq2$: flat bands, $|w_a|$ per boundary cell & axis & Thm.~I; Prop.~\ref{apx:Sflat}\\
\rowcolor{gray!20}
 & $d=1$, $N(k)$ without real eigenvalues: & & Prop.~\ref{apx:Sparity}\\
 \rowcolor{gray!20}
 &  an odd number of boundary squeezers & & \\
\hline
$\{{\cal T}\}$ & none for $d\leq3$ & zero only & Lemma~\ref{apx:noindex};\\
 & & & Thm.~\ref{fu:thm:complete}\\
\hline
$\{I_B\}$ & zero frequency: none for $d\leq3$ & zero only & Lemma~\ref{apx:noindex}; Thm.~\ref{fu:thm:complete}\\
 & real frequencies: no index without a block of $G$ & & Prop.~\ref{fu:prop:Gz}\\
\hline
\end{tabular}}
\caption{A list of the bulk-boundary correspondences that follow from the index theorem of
\cref{fu:tab:path:index}, row by row. The last column says where each entry is proved. The correspondence may follow 
from one of the index theorems I, II and III of \cref{fu:tab:path:index}
without further qualification,
or by a proposition, lemma or theorem of this paper, referred to by its number. The column
``Admissible frequencies'' lists the frequencies
that can be reached by adding a symmetry generator to the Hamiltonian without leaving the class.
Shaded: the classes with protected zero modes in one dimension.}
\label{fu:tab:path:bbc}
\end{table*}

The path is short for two reasons. First, the classifying symmetries act on $G$ itself
(\cref{sec:topological-classification}).
In particular, the uniquely Bosonic squeezing symmetry is not a chiral
constraint. Nonetheless, it splits $G$ into the blocks $iN$ and $-iN^T$ of \cref{eq:aux_b1}, one for the
quadratures $x_j\propto a_j+a_j^\dagger$ and one for the $p_j\propto i(a_j^\dagger-a_j)$. The
real matrix $N$ is not Hermitian in general, and the index of its half-space operator is a
winding number. This is how squeezing compensates for the absence of many-body chiral
pseudo-symmetries. Second, where no block of $G$ is at hand, that is,
for the symplectic class, the count of zero modes passes to
the Hermitian matrix $H=G\tau_3$ (\cref{subsec:formalism-qbh}) for any lattice and
boundary,
and the relevant gap condition is a spectral gap of
$H$ at zero. An index, if one applies, 
counts zero modes and says nothing on how they sit in the zero invariant subspace of $G$. That is read from $G$ and is
part of each correspondence. For example, in the class $\{{\cal N},{\cal S}\}$, the zero modes of any one boundary pair into
Bosons of zero frequency. By contrast, in the class $\{{\cal S}\}$,
the protected boundary zero modes at any one boundary 
necessarily commute with each other.

The classes fall into two groups, as in
\cref{fu:tab:path:index,fu:tab:path:bbc}. In four of them, $\{{\cal N}\}$, $\{{\cal N},{\cal S}\}$,
$\{{\cal T},{\cal N}\}$ and $\{{\cal T},{\cal S}_2\}$, 
the dynamical matrix is normal (remark (c) of \cref{app:quadrature}). It is
Hermitian when particle number is conserved, $G={\rm diag}(K,-K^*)$, and anti-Hermitian in
$\{{\cal T},{\cal S}_2\}$, where $G=\beta_2\otimes S_2$ in the notation of \cref{eq:gen_bdm}.
Its spectrum, for any lattice and boundary, is then given by one Hermitian block, and a
correspondence for the block, taken from the tenfold
way~\cite{2016Chiu, 2016Prodan, Alldridge2020}, is a correspondence for $G$ at every admissible
frequency. What remains to be said is Bosonic: what the boundary modes are as operators, and which Bosonic many-body symmetries protect them.
The protecting symmetries need not resemble those of
a  Fermionic class of the same Altland-Zirnbauer type. 
The class $\{{\cal N},{\cal S}\}$, of type D, is a case in point.
The Fermionic class D needs no symmetry, and the Bosonic one needs two (\cref{fu:subsec:guide-ladder}). 

In the three classes, $\{{\cal S}\}$,
$\{{\cal T}\}$ and $\{I_B\}$, the dynamical matrix is not normal in general. The class
$\{{\cal T}\}$ is the mildest of the three. Time reversal leaves two independent real symmetric blocks, and the 
zero modes of $G$ are those of the blocks. Since, in addition,
zero is the only special frequency, this class is handled by importing as well. The squeezing class and the symplectic class
are the two in which the dynamical matrix itself has to be studied. 
An index theorem, where one
applies, still supplies the count of zero modes, but nothing else. 
The canonical type of the boundary 
zero modes, whether they pair into Bosons or there is more
to the zero invariant subspace of $G$, is determined by $G$.
So is the time over which a boundary zero mode of
a finite system is conserved and, to the extent that
it affects our work, the behavior at non-zero frequencies. 
These questions are where this paper
spends time in providing proofs (Appendices~\ref{app:nombchiral}, \ref{app:index} and \ref{app:stability}).
Their answers are collected in \cref{fu:subsec:zerospace}.

The Fredholm property in the literal sense refers to the half-infinite chain, or to a half-space
at fixed boundary momentum. For finite systems, the kernel vectors
supplied by an index theorem become pseudomodes, that is, vectors that the dynamical matrix annihilates up to
an error that is exponentially small in the system size. The 
natural tool for investigating this phenomenon is the pseudospectrum
of $G$~\cite{PRLFlynnCobaneraViola2021, PhysRevB.108.214312, PhysRevA.110.032207}. We limit ourselves to the one
consequence we need (\cref{app:stability}). 
The path from bulk to boundary can be reversed in the 
following sense. In every dimension, whenever the
invariants that involve the direction normal to a boundary vanish, and for $d\leq3$ these are
the indices of Theorems~I--III, that boundary can be
gapped, after the addition of trivial bands if necessary, 
by a symmetry-preserving boundary term that is translation invariant along it and with a gap as large as the protecting gap of the bulk
(\cref{fu:subsec:complete}). Barnett's chain in its standard presentation, and the Bosonic Chern insulator once particle number is given up, are examples (\cref{fu:subsec:guide-barnett}, \cref{fu:subsec:guide-chern}).

\textit{What a boundary sees of the classification.} In the stable sense, the classifying
group of a class in $d$ dimensions is a sum of invariants, one for each set of directions of
the lattice (\cref{fu:eq:KR}; \cref{fu:tab:full} lists them for $d\leq3$). The converse just
stated says that a boundary sees the invariants whose set contains its normal direction, and
no others. The strong invariant, with all $d$ directions, is seen by every boundary. A weak
invariant is seen by some boundaries only. The flat bands of the squeezing class in
$d\geq2$ are of this kind, with one winding number for each direction. In the model of \cref{fu:subsec:guide-flat} an edge normal to $x$ carries a flat band and an edge normal to $y$ carries none. The zero-dimensional
invariant, with no direction, is seen by none. For the classes $\{I_B\}$, $\{{\cal T}\}$,
$\{{\cal T},{\cal N}\}$ and $\{{\cal T},{\cal S}_2\}$ it is the only invariant for $d\leq3$:
the number of negative eigenvalues of the real symmetric blocks or, for $\{I_B\}$, of
$H=G\tau_3$, where the value zero singles out the thermodynamically stable QBHs. These four
classes therefore have infinitely many phases that cannot be deformed into one another and,
in the physical dimensions, no protected boundary zero mode in any of them
(\cref{fu:tab:strong,fu:tab:full}).

\textit{The table of strong invariants.} Two gapped QBHs of a class can be deformed into each other
exactly when their blocks can (Proposition~\ref{apx:reduction}), and the blocks are gapped Hermitian
symbols of the Altland-Zirnbauer types A, AI, BDI and D, so that the strong invariants of
\cref{fu:tab:strong} are entries of the periodic table of the tenfold way~\cite{Kitaev_2009, Ryu_2010,
2016Chiu}. In $d=1$ and $d=2$ every non-trivial entry is the output of one of Theorems~I--III, and the
four classes with real symmetric blocks have no strong invariant below $d=4$.

\begin{table*}[t]
\centering
\small
\setlength{\tabcolsep}{4pt}
\renewcommand{\arraystretch}{1.2}
\makeatletter
\newcommand{\tabstrut}[1]{\noalign{\global\setbox\@arstrutbox\hbox{\vrule height #1\ht\strutbox depth #1\dp\strutbox width \z@}}}
\makeatother
\begin{tabular}{|c|c||c|c|c|c|c|c|c|c|}
\hline
Block type & Classes & $d=0$ & $d=1$ & $d=2$ & $d=3$ & $d=4$ & $d=5$ & $d=6$ & $d=7$\\
\hline\hline
AI & $\{{\cal T},{\cal N}\}$, $\{{\cal T},{\cal S}_2\}$ & $\mathds{Z}$ & 0 & 0 & 0 & $2\mathds{Z}$ & 0 & $\mathds{Z}_2$ & $\mathds{Z}_2$\\
 & $\{I_B\}$, through $H=G\tau_3$ & & & & & & & & \\
\hline
\rowcolor{gray!20}
BDI & $\{{\cal S}\}$ & $\mathds{Z}_2$ & $\mathds{Z}$ & 0 & 0 & 0 & $2\mathds{Z}$ & 0 & $\mathds{Z}_2$\\
\hline
\rowcolor{gray!20}
D & $\{{\cal N},{\cal S}\}$ & $\mathds{Z}_2$ & $\mathds{Z}_2$ & $\mathds{Z}$ & 0 & 0 & 0 & $2\mathds{Z}$ & 0\\
\hline
\tabstrut{0.8}
{\scriptsize\color{gray}DIII} & {\scriptsize\color{gray}--} & {\scriptsize\color{gray}0} & {\scriptsize\color{gray}$\mathds{Z}_2$} & {\scriptsize\color{gray}$\mathds{Z}_2$} & {\scriptsize\color{gray}$\mathds{Z}$} & {\scriptsize\color{gray}0} & {\scriptsize\color{gray}0} & {\scriptsize\color{gray}0} & {\scriptsize\color{gray}$2\mathds{Z}$}\\
\hline
{\scriptsize\color{gray}AII} & {\scriptsize\color{gray}--} & {\scriptsize\color{gray}$2\mathds{Z}$} & {\scriptsize\color{gray}0} & {\scriptsize\color{gray}$\mathds{Z}_2$} & {\scriptsize\color{gray}$\mathds{Z}_2$} & {\scriptsize\color{gray}$\mathds{Z}$} & {\scriptsize\color{gray}0} & {\scriptsize\color{gray}0} & {\scriptsize\color{gray}0}\\
\hline
{\scriptsize\color{gray}CII} & {\scriptsize\color{gray}--} & {\scriptsize\color{gray}0} & {\scriptsize\color{gray}$2\mathds{Z}$} & {\scriptsize\color{gray}0} & {\scriptsize\color{gray}$\mathds{Z}_2$} & {\scriptsize\color{gray}$\mathds{Z}_2$} & {\scriptsize\color{gray}$\mathds{Z}$} & {\scriptsize\color{gray}0} & {\scriptsize\color{gray}0}\\
\hline
{\scriptsize\color{gray}C} & {\scriptsize\color{gray}--} & {\scriptsize\color{gray}0} & {\scriptsize\color{gray}0} & {\scriptsize\color{gray}$2\mathds{Z}$} & {\scriptsize\color{gray}0} & {\scriptsize\color{gray}$\mathds{Z}_2$} & {\scriptsize\color{gray}$\mathds{Z}_2$} & {\scriptsize\color{gray}$\mathds{Z}$} & {\scriptsize\color{gray}0}\\
\hline
{\scriptsize\color{gray}CI} & {\scriptsize\color{gray}--} & {\scriptsize\color{gray}0} & {\scriptsize\color{gray}0} & {\scriptsize\color{gray}0} & {\scriptsize\color{gray}$2\mathds{Z}$} & {\scriptsize\color{gray}0} & {\scriptsize\color{gray}$\mathds{Z}_2$} & {\scriptsize\color{gray}$\mathds{Z}_2$} & {\scriptsize\color{gray}$\mathds{Z}$}\\
\hline
\hline
\tabstrut{1.2}
A & $\{{\cal N}\}$ & $\mathds{Z}$ & 0 & $\mathds{Z}$ & 0 & $\mathds{Z}$ & 0 & $\mathds{Z}$ & 0\\
\hline
\tabstrut{0.8}
{\scriptsize\color{gray}AIII} & {\scriptsize\color{gray}--} & {\scriptsize\color{gray}0} & {\scriptsize\color{gray}$\mathds{Z}$} & {\scriptsize\color{gray}0} & {\scriptsize\color{gray}$\mathds{Z}$} & {\scriptsize\color{gray}0} & {\scriptsize\color{gray}$\mathds{Z}$} & {\scriptsize\color{gray}0} & {\scriptsize\color{gray}$\mathds{Z}$}\\
\hline
\hline
\tabstrut{1.2}
AI $\oplus$ AI & $\{{\cal T}\}$ & $\mathds{Z}^2$ & 0 & 0 & 0 & $(2\mathds{Z})^2$ & 0 & $\mathds{Z}_2^2$ & $\mathds{Z}_2^2$\\
\hline
\end{tabular}
\caption{The Bosonic many-body symmetry classes in the periodic table of strong topological
invariants, under the gap condition $\det G(\mathbf{k})\neq0$ and for space dimensions
$d=0,\dots,7$. 
Each class sits in the row of the Altland-Zirnbauer type of the block that its
symmetries single out (Proposition~\ref{apx:reduction}); the symplectic class $\{I_B\}$, which
has no symmetry, sits in the row of the Hermitian matrix $H=G\tau_3$, whose real structure
$\tau_1H^*\tau_1=H$ every dynamical matrix has. Its placement holds at zero frequency only
(\cref{fu:subsec:symplectic}). Top: the eight real types in the order of the Bott clock.
Each row is the row above shifted by one dimension, and the pattern repeats with period eight.
Three types are realized, AI by two classes through their symmetries and by the symplectic
class through its structure. Middle: the two complex types, with period two;
the class $\{{\cal N}\}$ is of type A. Rows printed small and in gray are types that no class of
this paper realizes; they are there to show the pattern.
Bottom: the class $\{{\cal T}\}$ has
two independent real symmetric blocks and is not of a single type. Shaded: the classes with
protected zero modes in one dimension. The entries for $d=1$ and $d=2$ are the outputs of
Theorems~I--III in \cref{app:index}; the others follow from Proposition~\ref{apx:reduction}
and the periodic table of the tenfold way~\cite{Kitaev_2009, Ryu_2010, 2016Chiu}. The rows
agree with the point-gap entries of Ref.~\cite{PhysRevX.9.041015}
(\cref{fu:tab:comparison}).}
\label{fu:tab:strong}\label{table:borrowaway}
\end{table*}

\textit{Beyond three dimensions.} The path does not end with the physical dimensions, and the
picture changes beyond them. In $d=4$ the class $\{{\cal N}\}$ has a second Chern number and
the four classes with real symmetric blocks, the symplectic class among them, have an even
integer (\cref{fu:tab:strong}). A strong invariant that does not vanish forces boundary zero
modes that no symmetry-preserving boundary term removes, by a theorem of the tenfold
way~\cite{Alldridge2020}. The rule that nothing is protected at zero frequency without a
symmetry is thus a rule of the physical dimensions. \Cref{fu:subsec:alld} records what we have
established beyond three dimensions, with an example in four, and what is left open.

\subsection{What topology leaves open: the zero invariant subspace of the dynamical matrix}
\label{fu:subsec:zerospace}

An index theorem counts boundary zero modes, or bounds their number from below, or gives the 
parity of that number. For a Hermitian matrix nothing more needs to be said. For a dynamical matrix more is
needed, and it is read from $G$ itself. We collect here what the appendices prove. \Cref{fu:tab:zerospace} gives the outcome class by class.

\textit{Zero modes are conserved quadratures.} A vector $v$ with $Gv=0$ gives the conserved
operator $\Phi^\dagger v$. It is Hermitian, a quadrature, when $\tau_1v^*=v$, and the kernel of
$G$ has a basis of such vectors. Two quadratures commute to a number,
$[\Phi^\dagger v,\Phi^\dagger w]=v^\dagger\tau_3w$. Two conserved quadratures that do not
commute make up one Boson of zero frequency.

\textit{Pairs, or not.} Whether the conserved quadratures pair up in this way is not decided by
their number. In a finite system, they all do if and only if $G$ has no Jordan block at zero,
that is, if and only if the zero invariant subspace of $G$ is 
precisely its kernel (remark (a) of
\cref{app:quadrature}). Otherwise, some conserved quadrature has no conserved partner and a
partner grows linearly in time, as the position of a free particle does, while its momentum is conserved. A normal matrix has no Jordan blocks. Therefore, in the four many-body symmetry classes such that the 
dynamical matrix is generically normal, the zero modes 
pair into Bosonic creation and destruction operators
(the Bosonic SSH model, \cref{subsec:bosonicSSH}). In the squeezing
class, the commutator pairs the $x_j$ with the $p_j$ only, and the zero modes that the index
theorem protects at a boundary are all of one type. Hence,
they commute with each other and none of
them has a protected partner (Proposition~\ref{apx:S1d}). The Bosonic Kitaev chain has them in closed form, an $x$-type quadrature at one end and its $p$-type partner at the other (\cref{fu:subsec:guide-bkc}). 
In the classes $\{{\cal T}\}$ and $\{I_B\}$, both cases occur. %

\textit{The protecting gap.} The gap that protects the boundary modes is the gap around zero in
the singular values of the dynamical matrix, which we call the \emph{protecting gap}. For a
translation-invariant system it is the singular-value
gap $g=\min_{\mathbf{k}}\sigma_{\min}(G(\mathbf{k}))$, which is the spectral gap of the
Hermitian matrix $H=G\tau_3$ (\cref{app:stability}). A bulk perturbation in the class whose norm
is smaller than $g$ changes neither the invariants nor the protected modes. When $G$ is normal,
$g$ is the distance of its bands from zero. When it is not, $g$ can be much smaller than that
distance, because the eigenvalues of a matrix that is not normal can move much further than
the norm of a perturbation. These are standard facts of matrix analysis: the smallest singular
value of a matrix is the norm of the smallest perturbation that makes it singular, it never
exceeds the distance of the spectrum from zero, and the two coincide for normal
matrices~\cite{HornJohnson2012}. What happens in between is the subject of the theory of
pseudospectra (Chapter~2 of Ref.~\cite{TrefethenEmbree2005}). Among the models of this paper, Barnett's
chain shows the difference: its protecting gap is $0.70J$ while its bands stay $0.95J$ away
from zero (\cref{fu:subsec:guide-barnett}).

\textit{The lifetime.} A finite system has two boundaries and, in general, no exact zero mode.
The boundary mode of the half-space is annihilated by the finite dynamical matrix up to an
error $\epsilon_L$ that is exponentially small in the size $L$. How long the corresponding quadrature is conserved depends on the pairing. It is conserved to accuracy $\eta$ at least for the time
$T_\eta=\gamma^{-1}\ln(1+\eta\gamma/\epsilon_L)$, where $\gamma=\|\Delta\|$ is the norm of the
pairing matrix (Proposition~\ref{apx:time}). If particle number is conserved, $\gamma=0$ and
this time is exponentially long in $L$. With pairing the bound grows only linearly with $L$,
and for the Bosonic Kitaev chain the measured times follow it (\cref{fu:subsec:guide-bkc}).

\textit{Frequencies away from zero.} The symmetries also decide at which other frequencies the
construction can be repeated, which is the column ``Admissible frequencies'' of
\cref{fu:tab:path:bbc}. In the squeezing class these are imaginary: the boundary carries
quadratures that decay or grow at a prescribed rate (Proposition~\ref{apx:Srate}); the Bosonic Kitaev chain has one for every rate $|E|<|\delta|$ (\cref{fu:subsec:guide-bkc}). The index of
$G$ itself, without a symmetry, vanishes at every real frequency and can differ from zero only
off the real axis (Proposition~\ref{fu:prop:Gz}).

\textit{Skin effect, or not.} Several of the statements above concern boundary modes at complex
frequencies, and it must be said which of them are instances of the non-Hermitian skin effect.
We use the term as the literature defines
it~\cite{OkumaKawabataShiozakiSato2020, ZhangYangFang2020}, in its half-line form. There is a skin effect at the complex frequency $z$ when the half-space operator $\widetilde G-z$, or a
block of it that a symmetry singles out, has an index different from zero, that is, when the
bulk winds around $z$. The definition has three consequences that can be tested. First, the
boundary mode is forced, and not at one frequency but at every $z$ of an open region of the
complex plane. Second, the mode has no partner at its own boundary: the half-space operator
has a kernel at $z$ and its adjoint need not have one, so that the canonical partner of a
boundary quadrature is not at that boundary. In a finite chain it is at the other end, as in the
Bosonic Kitaev chain (\cref{fu:subsec:guide-bkc}). Third, the spectrum of a system with
boundaries differs from that of the periodic system by more than boundary modes, and its
eigenvectors are ill conditioned. Where the index vanishes none of this holds. A boundary mode
at $z$ is then an isolated eigenvalue of finite multiplicity of the half-space operator, its left
and right eigenvectors are localized at the same boundary, and, if the eigenvalue is simple,
the two quadratures that they define are a canonical pair at that boundary. One consequence is
general. If the bulk of a QBH is dynamically stable, its bulk spectrum lies on the real axis,
every $z$ off it can be joined to infinity without meeting the bulk spectrum, and all the
winding numbers vanish, for $G$ and for each of its blocks. Hence \emph{a boundary instability of a
QBH with a dynamically stable bulk is never a skin effect}.

\textit{A third correspondence of the squeezing class.} With this distinction, the real block
$N$ of the squeezing class supports three boundary statements in one dimension, one for each
kind of gap of its symbol. (i) If $\det N(k)\neq0$, the winding number $w$ counts conserved
boundary quadratures (Proposition~\ref{apx:S1d}). (ii) If $\det(N(k)-E)\neq0$ for a real $E$,
the winding number of $\det(N(k)-E)$ counts boundary quadratures of rate $E$
(Proposition~\ref{apx:Srate}). Both are indices of the block, and (ii) is a skin effect of the
block, which the squeezing symmetry resolves into the two canonical types. (iii) If $N(k)$ has
no real eigenvalue at all, these winding numbers vanish for every real $E$, and there is no skin
effect on the real axis. What remains is a parity. The half-space block $\widetilde N$ is real,
so that its eigenvalues off the real axis come in conjugate pairs, and the gap keeps its real
eigenvalues away from the bulk. Their number can therefore change only by two, and its parity
$\nu$ is invariant under every boundary term and every deformation that keep the squeezing
symmetry and the gap (Proposition~\ref{apx:Sparity}). When $\nu=1$ the boundary carries an odd
number of \emph{boundary squeezers}: pairs of quadratures localized at the same boundary, one
decaying and one growing at the same rate $\lambda$, which is the dynamics of a single mode
with the Hamiltonian $-\frac{\lambda}{2}(xp+px)$. The rate is not protected, and $\lambda=0$, a
Boson zero mode, is allowed. The parity is protected. In the terms of the classification of
non-Hermitian matrices~\cite{PhysRevX.9.041015}, (i) and (ii) are invariants of a point gap and
(iii) is the invariant of a line gap. A real matrix whose spectrum avoids the real axis can be
deformed, keeping the gap and its reality, into a real antisymmetric one (Theorem~2 of that reference). The parity is then the Pfaffian invariant of the type D, the one that protects
the Boson zero mode of the class $\{{\cal N},{\cal S}\}$. Breaking particle number while keeping
squeezing therefore does not destroy that invariant: it turns a protected Boson zero mode into a
protected boundary squeezer. Barnett's chain~\cite{Barnett2013} is the example
(\cref{fu:subsec:guide-barnett}).

\textit{Parents in the class $\{{\cal N},{\cal S}\}$.} The two kinds of non-trivial member of the
squeezing class are told apart by a question with a physical meaning: can particle number be
restored without closing the protecting gap? Restoring particle number means keeping $K$ and
switching off the pairing, which replaces the real block $N=A-S$ by its antisymmetric part
$A$. We call the result the \emph{parent} of the QBH; it is in the class
$\{{\cal N},{\cal S}\}$. In that class the winding number vanishes identically: the symbol of a
real antisymmetric matrix is anti-Hermitian at every $k$, so that its determinant stays on a
line through the origin and cannot wind around it. A QBH of the squeezing class with $w\neq0$
therefore has no gapped parent within reach: the pairing cannot be switched off without closing
the protecting gap on the way. Its boundary modes are created by the pairing. The Bosonic
Kitaev chain is of this kind, and its parent is gapless, the critical point between $w=1$ and
$w=-1$ (\cref{fu:subsec:guide-bkc}). A QBH with the line gap of (iii) and $\nu=1$ is of the
other kind: it can be deformed into a gapped member of $\{{\cal N},{\cal S}\}$ with the same
invariant, and its boundary squeezers descend from the Boson zero modes of that parent.
Barnett's chain is of this kind, and its parent is the Bosonic SSH model. The two cases exclude
each other, because the line gap forces $w=0$. The Fermionic analogues are familiar. The SSH
chain is an insulator that exists without pairing, while the Kitaev chain, in its topological
phase, is a metal without pairing, and the pairing that opens its gap is what makes it
topological.

\begin{table*}[t]
\centering
\footnotesize
\setlength{\tabcolsep}{3pt}
\renewcommand{\arraystretch}{1.25}
\begin{tabular}{|>{\raggedright\arraybackslash}p{0.13\linewidth}|>{\raggedright\arraybackslash}p{0.14\linewidth}|>{\raggedright\arraybackslash}p{0.21\linewidth}|>{\raggedright\arraybackslash}p{0.25\linewidth}|>{\raggedright\arraybackslash}p{0.17\linewidth}|}
\hline
Class & Dynamical matrix & Protected boundary zero modes, $d\leq3$ & How they sit in the zero invariant
subspace & A finite system keeps them for a time\\
\hline\hline
$\{{\cal N},{\cal S}\}$ & Hermitian & $d=1$: a Boson zero mode; $d=2$: a band through zero; $d=3$: from the weak invariants &
they pair into Bosons & exponential in the size, at least\\
\hline
$\{{\cal N}\}$ & Hermitian & $d=2$: a band through zero; $d=3$: from the weak invariants & they pair into Bosons &
exponential in the size, at least\\
\hline
$\{{\cal T},{\cal N}\}$, $\{{\cal T},{\cal S}_2\}$ & Hermitian; anti-Hermitian & none &
accidental zero modes pair into Bosons & --\\
\hline
$\{{\cal S}\}$ & not normal & $|w_a|$ quadratures per boundary cell & all of one canonical
type; they commute with each other; no protected partner & linear in the size, at least\\
\hline
$\{{\cal T}\}$, $\{I_B\}$ & not normal & none & accidental zero modes may pair or not: Jordan
blocks at zero occur & --\\
\hline
\end{tabular}
\caption{What an index theorem does not tell, class by class, at zero frequency. The first
three rows are the classes whose dynamical matrix is normal. ``Accidental'' zero modes are zero
modes that no invariant protects. The last column gives the growth of the lower bound of
Proposition~\ref{apx:time} with the size of the system.}
\label{fu:tab:zerospace}
\end{table*}

\subsection{Other presentations of the classifying many-body symmetry operations}
\label{sec:range}
A presentation of the classifying symmetries is a hypothesis about a physical setup, not about a model. It names the on-site operations (a time reversal, a phase rotation, a squeezing) that leave
invariant the Hamiltonian and every perturbation that the setup can produce. It is admissible under
three conditions, explained below. None of them refers to a Hamiltonian. First, its operations obey the
algebra of the standard ones, and its phase rotation is generated by the total number operator of some choice of modes. Second, the three together leave only the trivial QBH invariant. Third, they act on-site for some finite choice of the unit cell. Two admissible presentations are two different
hypotheses. Each has its own list of perturbations that cannot remove the boundary modes and of
perturbations that can, and that list is what an experiment tests (\cref{subsec:bosonicSSH} gives it
for the Bosonic SSH model). Fermions are no different: the SSH chain is non-trivial in the chiral
class BDI and trivial in class AI, and both statements are true. The framework does not find the
presentation; it supplies the consequences once the protecting symmetry is identified.

We call the combined theory of Sections~\ref{sec:topological-classification}
and \ref{sec:B-Bs} the ``many-body symmetry framework" for short. We built 
the framework on the basis of one concrete presentation of the 
classifying many-body symmetry operations, the one introduced at the beginning
of Section~\ref{sec:topological-classification}. In the following we will
call this presentation the standard one. The many-body symmetry framework holds
true verbatim for many other presentations of the classifying symmetries, but
there are some guidelines one should keep in mind to avoid overreaching. We will
discuss them here in preparation for the next section.

Suppose then that, in the context of some concrete physical setup, 
the appropriate presentation of the classifying symmetries is different from
the standard one. Let's denote the new presentation 
${\cal T}'$, $\widehat{\beta}_i'$, $i=1, 2, 3$. Naturally, at a minimum,
\begin{enumerate}
\item 
the primed symmetry operations should satisfy \cref{eq:comms,eq:TvsNS}, and ${\cal N}'$ should be the total number operator of some choice of modes, ${\cal N}'={\cal U}_0{\cal N}{\cal U}_0^\dagger$ for a Gaussian unitary ${\cal U}_0$. The algebra alone does not ensure this: ${\cal N}'=-{\cal N}$, ${\cal S}_1'={\cal S}_1$, ${\cal S}_2'=-{\cal S}_2$ and ${\cal T}'={\cal T}$ obey \cref{eq:comms,eq:TvsNS}, and no unitary or antiunitary operator maps ${\cal N}$ to $-{\cal N}$, whose spectrum is bounded above. 
\end{enumerate}
If we match the number of degrees of freedom to be the same for both 
presentations, the standard one and the primed one, then one additional condition 
guarantees that the two presentations are unitarily equivalent. In the current 
context, it is natural to choose the additional condition to be that 
\begin{enumerate}[start=2]
    \item the class $\{{\cal T}', {\cal N}', {\cal S}'\}$ contains only the trivial
QBHs ($G=0$). 
\end{enumerate}
Somewhat surprisingly, this condition can fail to hold on the algebraic 
requirement alone, so one should 
keep it in mind. For example, with the standard $\widehat\beta_i$ and ${\cal T}'$ equal to ${\cal T}$ followed by a change of sign of $a_2$, condition~1 holds, and the QBH $i(a_1^\dagger a_2-a_2^\dagger a_1)$ is in the class. In any case, if this additional 
condition is met, then there is a Gaussian unitary transformation
of the many-Boson Fock space, say, ${\cal U}=e^{i{\cal Q}}$
for some quadratic Hermitian Bosonic form ${\cal Q}$,
that intertwines the two presentations of the symmetries.
As a formula, 
\begin{align}
    \label{eq:intertwine}
    {\cal T}' = {\cal U}{\cal T} {\cal U}^\dagger,\quad 
\widehat{\beta}_i'= {\cal U}\widehat{\beta}_i{\cal U}^\dagger,\ i=1, 2, 3.
\end{align}
The first relation holds up to a phase and a factor $e^{i\pi{\cal N}}$, neither of which changes the action of ${\cal T}'$ on a QBH. In outline: by condition~1 the flow matrices $-i\beta_i'$ of the primed generators make the phase space a sum of copies of the phase plane of one mode, on which the symplectic form is the standard one because ${\cal N}'$ is positive, and this gives ${\cal U}$. Then ${\cal U}^\dagger{\cal T}'{\cal U}$ acts on the $\widehat\beta_i$ as ${\cal T}$ does, so it is ${\cal T}$ followed by a real orthogonal transformation $O$ of the modes with $O^2=1$. Condition~2 forces $O=\pm1$. Otherwise $O$ has eigenvectors $u$ and $w$ with eigenvalues $+1$ and $-1$, and the QBH with $K=i(uw^T-wu^T)$ is a non-zero member of the class.

Turning the analysis around, what we have established so
far is the
rather obvious statement that the structural implications
of the many-body symmetry classification, that is, the bulk
of the analysis in Section~\ref{sec:topological-classification},
carry over to any presentation of the many-body symmetries
that is equivalent to the standard one by way of a Gaussian unitary 
transformation. The same is not true of Section~\ref{sec:B-Bs}:
from the point of view of the bulk-boundary correspondences and
the topological classifications, one needs to restrict further the 
set of admissible unitary transformations. The additional condition
is that 
\begin{enumerate}[start=3]
    \item the primed symmetry operations should act locally, on-site, 
    for some finite but not necessarily minimal choice of the unit cell. 
\end{enumerate}
In other words, unitary transformations that mix sites that are increasingly far apart
as the system size grows are \underline{not admissible}, in the sense 
that the associated primed classifying symmetry conditions alone do not 
necessarily support the full set of conclusions of \cref{sec:B-Bs}. 
The potential obstruction is clear: unitary transformations that become 
increasingly non-local with system
size will reconstruct the bulk and the boundary completely, rendering
suspect any effort to export bulk-boundary correspondences 
to the associated non-local presentation of the classifying symmetries.  

There is nothing specifically Bosonic about these considerations: for Fermions, a non-local
duality maps the SSH model to the Majorana chain of Kitaev, both with open boundary conditions,
and turns the topological predictions upside down~\cite{PhysRevB.92.155125}.

In summary, if the physical context singles out a different (from the standard), local, presentation of the classifying symmetries, 
which obeys condition~1, and one can confirm that the class $\{{\cal T}', {\cal N}', {\cal S}'\}$ contains only the trivial
QBHs ($G=0$), 
then one can safely assume that the many-body symmetry framework holds true. 
To actually use the formulas of \cref{sec:topological-classification,sec:B-Bs} directly rather than re-working them, one needs in addition to find the actual unitary transformation that intertwines the two presentations of the classifying symmetries, and this calculation
is not too hard as a rule.
The reason is that the locality constraint effectively limits the 
problem to small matrices, that is, of size independent of the size of 
the system.

\section{How to use the results: a summary with examples}
\label{fu:sec:guide}\label{sec:applications}

This section is for the reader with a model in sight and interested
in knowing what its boundary might do. It is meant to be self-contained
and prescriptive: it states, as simply as possible, what to compute, 
what the answers mean, what the answers are robust against,
and what destroys their predictive value. Each statement is illustrated 
with a model and a numerical experiment.
Proofs and precise hypotheses are in \cref{sec:B-Bs} and in the appendices. 
The examples are three 
one-dimensional (\cref{fu:subsec:guide-1d}) and three two-dimensional models
(\cref{fu:subsec:guide-2d}). \Cref{fu:tab:experiments} collects 
the numerical experiments and take-home messages.

\subsection{The recipe}
\label{fu:subsec:recipe}

\textit{Step 1: extract the dynamical matrix.} A quadratic Bosonic Hamiltonian and its dynamical
matrix are
\begin{equation}
\label{fu:eq:guideG}
{\cal H}=\sum_{i,j}\Big(K_{ij}a_i^\dagger a_j + \frac{1}{2}\Delta_{ij}a_i^\dagger a_j^\dagger
+\frac{1}{2}\Delta_{ij}^*a_ja_i\Big),\qquad
G=\begin{bmatrix} K & -\Delta\\ \Delta^* & -K^*\end{bmatrix}.
\end{equation}
The matrix $G$ generates the equations of motion, and its eigenvalues are the normal
frequencies. It is not Hermitian in general. The Hermitian matrix $H=G\tau_3$, with blocks
$(K,\Delta;\Delta^*,K^*)$, has as many zero modes as $G$. The absolute values of the
eigenvalues of $H$ are the singular values of $G$; this connection is important.

\textit{Step 2: identify the symmetries.} As far as this paper goes, three many-body symmetries matter: time reversal ${\cal T}$,
total particle number ${\cal N}$, and on-site squeezing ${\cal S}$, which rescales every quadrature
$x_j=(a_j+a_j^\dagger)/\sqrt2$ by $e^{s}$ and every $p_j=-i(a_j-a_j^\dagger)/\sqrt2$ by $e^{-s}$. The practitioner may need to include other symmetries in the analysis.
Each many-body symmetry yields a condition on $G$ that can be diagnosed from $K$ 
and $\Delta$, as follows:
\begin{center}
\renewcommand{\arraystretch}{1.15}
\begin{tabular}{|c|c|c|}
\hline
Symmetry & Condition on $G$ & In words\\
\hline\hline
${\cal T}$ & $G^*=G$ & $K$ and $\Delta$ real\\
\hline
${\cal N}$ & $[G,\tau_3]=0$ & $\Delta=0$\\
\hline
${\cal S}$ & $[G,\tau_1]=0$ & $K$ and $\Delta$ purely imaginary\\
\hline
${\cal S}_2$ & $[G,\tau_1\tau_3]=0$ & $K$ purely imaginary, $\Delta$ real\\
\hline
\end{tabular}
\end{center}
The seven classes are the possible combinations: $\{I_B\}$ (no symmetry), $\{{\cal T}\}$, $\{{\cal N}\}$, $\{{\cal S}\}$,
$\{{\cal T},{\cal N}\}$, $\{{\cal T},{\cal S}_2\}$, and $\{{\cal N},{\cal S}\}$; ${\cal S}_2$ is the squeezing that rescales $(x_j+p_j)/\sqrt2$ and $(x_j-p_j)/\sqrt2$ instead. Two practical remarks. A squeezing symmetry along a
different pair of axes in phase space is brought to the form above by multiplying all the $a_j$ by
a common phase. And a symmetry may be hidden: the tests should also be tried after a local change of
variables. A case in point is the Bosonic SSH model, whose squeezing symmetry, while local,
only becomes apparent after multiplying the
operators of one sublattice by $i$ (\cref{subsec:bosonicSSH}).

\textit{Step 3: compute the protecting gap.} \emph{What protects a boundary mode is the point gap around zero in the singular values of $G$}. For a translation-invariant system, the
protecting gap is 
\begin{equation}
g=\min_{\mathbf{k}}\,\sigma_{\min}\big(G(\mathbf{k})\big)
=\min_{\mathbf{k}}\,\min\big|{\rm eigenvalues\ of\ }H(\mathbf{k})\big|,
\end{equation}
and it must be positive in a topological phase. It is the scale against which every perturbation below is measured. As things work out, this protecting gap need
not be the distance of the bands of $G$ from zero. That quantity can 
be much larger than the protecting gap, regardless of whether the bands of 
$G$ are real or complex~\cite{TrefethenEmbree2005}. Barnett's chain is an example: its protecting gap is $0.70J$ and its bands are $0.95J$ away from zero (\cref{fu:subsec:guide-barnett}).

\textit{Step 4: compute the topological invariant and read off the constraint
on the contents of the boundary.} \Cref{fu:tab:guide} lists, for each
class, the matrix to look at and the topological invariant to compute, 
dimension by dimension. \Cref{fu:tab:guide:boundary} lists the boundary modes that are predicted to
appear. Both tables assume that the protecting gap of Step~3 is open, and that the 
boundary is normal to the direction $a$; $k_a$ is the component of the crystal momentum normal to it, and $\mathbf{k}_\parallel$ collects the others. A
boundary zero mode is a Hermitian combination of quadratures, localized at the boundary, that
commutes with the Hamiltonian, that is, a conserved boundary quadrature. 
Two of them that do not commute with each other make up one Boson of zero frequency.

\begin{table*}[t]
\centering
\footnotesize
\setlength{\tabcolsep}{3pt}
\renewcommand{\arraystretch}{1.25}
\begin{tabular}{|>{\raggedright\arraybackslash}p{0.09\linewidth}|>{\raggedright\arraybackslash}p{0.2\linewidth}|>{\raggedright\arraybackslash}p{0.27\linewidth}|>{\raggedright\arraybackslash}p{0.355\linewidth}|}
\hline
Class & Matrix & Invariant & How to evaluate it\\
\hline\hline
$\{{\cal S}\}$
& $N=\Im K-\Im\Delta$,\par a real matrix in real space
& $d=1$: the winding number\par
$w=\displaystyle\oint\!\frac{dk}{2\pi i}\,\partial_{k}\ln\det N(k)$
& Unwrap the phase of $\det N(k)$ over one period of $k$ and divide its change by $2\pi$.\\
\cline{3-4}
& & $d\geq2$: the weak invariants $w_1,\dots,w_d$, one winding number for each direction $a$,\par
$w_a=\displaystyle\oint\!\frac{dk_a}{2\pi i}\,\partial_{k_a}\!\ln\det N(\mathbf{k})$
& As for $d=1$, with $k_a$ going around and the other components, $\mathbf{k}_\parallel$, held
fixed. Any value of $\mathbf{k}_\parallel$ will do as long as the protecting
gap of Step~3 is open. \\%
\cline{3-4}
& & $d=1$, when $N(k)$ has no real eigenvalue ($w=0$): the parity $\nu$ of the number of real eigenvalues of the half-line block $\widetilde N$
& If $N$ can be deformed, keeping that condition, into a real antisymmetric symbol $A$: $(-1)^{\nu}={\rm sign}\,[{\rm Pf}A(0)\,{\rm Pf}A(\pi)]$, as for $\{{\cal N},{\cal S}\}$ (Proposition~\ref{apx:Sparity}).\\
\hline
$\{{\cal N},{\cal S}\}$
& $A=\Im K$, real and antisymmetric in real space %
& $d=1$: $\nu=0$ or $\nu=1$ so that \par $(-1)^{\nu}={\rm sign}\,[{\rm Pf}A(0)\,{\rm Pf}A(\pi)]$
& Only two momenta are needed, $k=0$ and $k=\pi$. There, and only there, $A(k)$ is a real
antisymmetric matrix and has a Pfaffian. The number of bands must be even, or the gap is closed.
\\
\cline{3-4}
& & $d=2$: the Chern number ${\rm C}$ of the bands of $K$ below zero
& Calculated from the eigenvectors of $K(\mathbf{k})$ with negative eigenvalue, over the whole Brillouin
zone. (The sign convention is that of Theorem~III (\cref{app:index}).)\\
\cline{3-4}
& & $d=2$: the weak sign invariants $\nu_0$ and $\nu_\pi$
& Calculated by the formula for $d=1$ applied to the chains $A(k_a,k_\parallel=0)$ and
$A(k_a,k_\parallel=\pi)$. As a check, $(-1)^{\rm C}=(-1)^{\nu_0+\nu_\pi}$.\\
\hline
$\{{\cal N}\}$
& $K$, Hermitian
& $d=1$: none & Nothing to compute.\\
\cline{3-4}
& & $d=2$: the Chern number ${\rm C}$ of the bands of $K$ below a gap
& As for $\{{\cal N},{\cal S}\}$. Any gap of $K$ can be chosen, at any real frequency; for zero
frequency, take the bands below zero.\\
\hline
$\{I_B\}$, $\{{\cal T}\}$, $\{{\cal T},{\cal N}\}$, $\{{\cal T},{\cal S}_2\}$
& $H=G\tau_3$, for computing the protecting gap of Step~3 only
& $d\leq3$: none (\cref{fu:tab:strong})
& Nothing to compute.\\
\hline
\end{tabular}
\caption{The bulk topological invariants under the assumptions of Step~4.
Winding numbers are counted positive for counter-clockwise winding, and ${\rm Pf}$ is the
Pfaffian. The next \cref{fu:tab:guide:boundary} describes what each invariant 
implies for the content of an (appropriately chosen) boundary.}
\label{fu:tab:guide}
\end{table*}

\begin{table*}[t]
\centering
\footnotesize
\setlength{\tabcolsep}{3pt}
\renewcommand{\arraystretch}{1.25}
\begin{tabular}{|>{\raggedright\arraybackslash}p{0.09\linewidth}|>{\raggedright\arraybackslash}p{0.13\linewidth}|>{\raggedright\arraybackslash}p{0.27\linewidth}|>{\raggedright\arraybackslash}p{0.305\linewidth}|>{\raggedright\arraybackslash}p{0.1\linewidth}|}
\hline
Class & Invariant & Boundary of a half space (infinite size) & In a finite, quasi-one-dimensional sample & Protected by\\
\hline\hline
$\{{\cal S}\}$
& $d=1$: $w$
&  $|w|$ conserved, mutually commuting quadratures localized 
at the boundary.
& At each end, $|w|$ or more singular values of $G$ that decrease exponentially with the length:
combinations of the $x_j$ at the left end if $w<0$, or of the $p_j$ if $w>0$, and of the other kind at the right end.
& ${\cal S}$\\
\cline{2-5}
& $d\geq2$: $w_a$
& A flat surface band consisting of $|w_a|$ conserved, mutually commuting quadratures per boundary cell on a boundary perpendicular to the $a$ direction. 
& On a strip, at each edge and for every $\mathbf{k}_\parallel$, $|w_a|$ singular values of
$G(\mathbf{k}_\parallel)$ that decrease exponentially with the width.
& ${\cal S}$\\
\cline{2-5}
& $d=1$: $\nu$
& If $\nu=1$: an odd number of boundary squeezers, pairs of quadratures at the same boundary that decay and grow without oscillating, as $e^{\mp\lambda t}$.
& At that end, an odd number of pairs of purely imaginary frequencies $\pm i\lambda$ (Barnett's chain: one pair). A boundary term that keeps ${\cal S}$ can change the rates but cannot remove the last pair.
& ${\cal S}$\\
\hline
$\{{\cal N},{\cal S}\}$
& $d=1$: $\nu$
& One Boson zero mode if $\nu=1$, none if $\nu=0$.
& If $\nu=1$: one pair of eigenvalues $\pm\epsilon$ of $K$ with $\epsilon$ exponentially small
in the length, from one mode at each end.
& ${\cal N}$ and ${\cal S}$\\
\cline{2-5}
& $d=2$: ${\rm C}$
& A boundary band through zero with ${\rm C}$ net crossings.
& On a strip, the eigenvalues of $K(k_\parallel)$ that belong to states at one edge cross zero
as $k_\parallel$ goes around; the opposite edge carries the opposite crossings.
& ${\cal N}$\\
\cline{2-5}
& $d=2$: $\nu_0$, $\nu_\pi$
& A Boson zero mode at $k_\parallel=0$ if $\nu_0=1$ and at $k_\parallel=\pi$ if $\nu_\pi=1$, whatever
${\rm C}$; for odd ${\rm C}$ exactly one of the two, where the band crosses zero.
& Each sits at its momentum exactly, for every boundary condition that keeps ${\cal N}$, ${\cal S}$ and
the translations along the boundary.
& ${\cal N}$ and ${\cal S}$\\
\hline
$\{{\cal N}\}$
& $d=1$: none & None. & A zero mode, if one is found, is accidental. & --\\
\cline{2-5}
& $d=2$: ${\rm C}$
& A boundary band across the chosen gap, with ${\rm C}$ net crossings.
& On a strip, eigenvalues of $K(k_\parallel)$ of states at one edge cross the gap.
& ${\cal N}$\\
\hline
$\{I_B\}$, $\{{\cal T}\}$, $\{{\cal T},{\cal N}\}$, $\{{\cal T},{\cal S}_2\}$
& $d\leq3$: none
& None: the boundary can always be gapped.
& A zero mode, if one is found, is accidental: a small perturbation at the boundary  
removes it even if it keeps
the symmetries of the class.
& --\\
\hline
\end{tabular}
\caption{What the invariants of \cref{fu:tab:guide} imply for the boundary, at zero frequency,
under the assumptions of Step~4. ``Protected by'' means that no perturbation that keeps the listed
symmetries, and is small compared with the gap of Step~3, removes the boundary modes.}
\label{fu:tab:guide:boundary}
\end{table*}

\textit{Step 5: Robustness guarantees.}
\begin{itemize}
    \item \textit{Boundary conditions and boundary terms} of any strength are harmless
    as long as they respect
    the protecting symmetries and, for the zero modes pinned by the weak invariants
    $\nu_0$ and $\nu_\pi$, the translations along the boundary. The tests are the search for a boundary term that removes the band of the Bosonic Chern insulator (\cref{fu:subsec:guide-chern}) and the random boundary terms on Barnett's chain (\cref{fu:subsec:guide-barnett}).
    \item \textit{Bulk perturbations} that respect the protecting symmetries, translation
    invariance, and are weaker, in operator norm, than the gap $g$ are harmless (\cref{app:stability}); \cref{fu:fig:break1d} shows it for the Bosonic SSH model and the Bosonic Kitaev chain.
    \item \textit{Finite size.} On a finite system of linear size $L$, a boundary mode is conserved  only up to an error $\epsilon_L\sim e^{-L/\xi}$, and it stays conserved for a time of order $L/(\gamma\xi)$. Here, $\gamma$ is the strength of the terms that do not conserve particle number. If particle number is conserved, the time is of order $1/\epsilon_L$, that is, exponentially long. The Bosonic Kitaev chain shows the linear case and the Bosonic SSH model the exponential one (\cref{fu:subsec:guide-bkc}, \cref{subsec:bosonicSSH}).
\end{itemize}

\textit{Step 6: the consequences of breaking a protecting symmetry.} 
An arbitrarily weak boundary term that breaks the symmetry is enough 
to remove a protected zero mode. In $d\leq3$, the invariants
of \cref{fu:tab:guide} are the only obstructions. Whenever they vanish, or the symmetry 
constraint behind them is dropped, the boundary can be gapped by generic 
small perturbations. \Cref{fu:tab:experiments} lists the experiments that test this, one protecting symmetry at a time.

The rule that protection needs a symmetry is a rule about zero frequency. A pairing term couples
a mode of frequency $\omega$ to a mode of frequency $-\omega$. A chiral boundary band at a real
frequency $\omega\neq0$ is far from its partner, and no perturbation that is small compared with
the gap at $\omega$ removes it, whatever symmetry it breaks. This is the familiar robustness of
the edge bands of magnons and photons~\cite{Shindou2013, Peano2018}
(\cref{fu:subsec:symplectic}). At zero frequency the band meets its own conjugate, the pairing is
resonant, and a pairing term can remove the band. This coupling of a boundary band to its
conjugate is the mechanism of the edge-state instabilities and traveling-wave amplifiers of
Refs.~\cite{Barnett2013, GaliloLeeBarnett2015, Peano2016_PhysRevX.6.041026}. In the frame that
rotates with a parametric pump, zero frequency is half the pump frequency.

In the figures of this section that report experiments on symmetry breaking
(\cref{fu:fig:break1d,fu:fig:weak,fu:fig:ladder}) the quantity plotted is a singular
value of the dynamical matrix of a system with boundaries. A singular value at zero is a boundary
zero mode. On a finite system, ``zero'' means exponentially small in the size. 
The other figures show spectra.

\textit{Conventions for the examples.} Lattice sites are labeled $j=1,\dots,N$. The matrix
$T\equiv\sum_{j=1}^{N-1}|j\rangle\langle j+1|$ shifts to the left by one site and $T^\dagger$ to
the right; $\widetilde{T}$ and $\widetilde{T}^\dagger$ are the shifts of the half-infinite lattice
terminated on the left (\cref{fig:IndexThrms}), and in higher dimensions there is one pair of
shifts for each direction. The Fourier transform is
$a_j=N^{-1/2}\sum_{k\in[-\pi,\pi)}e^{-ijk}a_k$, so that $T^\dagger$ has the symbol $e^{ik}$.

\subsection{One dimension: three models in historical order}
\label{fu:subsec:guide-1d}

\begin{figure}[t]
    \centering
    \includegraphics[width=0.95\columnwidth]{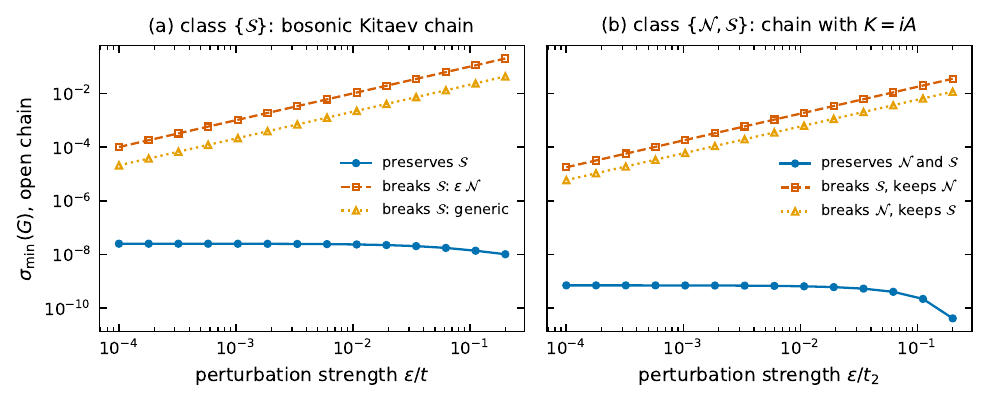}
    \caption{Breaking the protecting symmetry in one dimension. Smallest singular value of the
    dynamical matrix of an open chain, as a function of the strength $\epsilon$ of a perturbation
    with random on-site and nearest-neighbor couplings of unit norm. (a) Bosonic Kitaev chain,
    $t=1$, $\delta=0.4$, $40$ sites (\cref{fu:subsec:guide-bkc}). (b) Bosonic SSH chain in the
    variables in which $K=iA$, $t_1=0.5$, $t_2=1$, $30$ unit cells (\cref{fu:subsec:guide-ns1d}).}
    \label{fu:fig:break1d}
\end{figure}

Three one-dimensional models have shaped much of the subject.
We will investigate them in the order in which they
appeared in the literature. The Bosonic SSH model, the Bosonic 
counterpart of the chain of Su, Schrieffer and
Heeger~\cite{PhysRevLett.42.1698}, has a Boson zero mode at each 
end. Within our framework, it is protected by particle number 
together with a not-immediately-obvious local squeezing symmetry. 
Barnett's chain~\cite{Barnett2013} is the same chain with, in addition,
the particle number  broken by the interactions of a condensate; its 
topologically-mandated boundary modes are dynamically
unstable. The Bosonic Kitaev chain~\cite{2018McDonald}, 
the first example of a topological directional amplifier, has squeezing 
alone, and a winding number protects conserved quadratures of one canonical
type at each end. Taken together, the three illustrate what each protecting 
symmetry does at a boundary in one dimension: With particle number and squeezing, 
a stable Boson zero mode emerges. With squeezing alone
and no winding but a Pfaffian invariant still non-trivial, 
an exponential boundary instability emerges that a perturbation 
preserving the squeezing can move, but not remove. Finally, with squeezing alone 
and non-trivial winding, conserved quadratures that pair across the chain
emerge. The numerical experiments on symmetry breaking for the first and the 
third model are collected in \cref{fu:fig:break1d} and illustrate our 
theoretical expectations on matters of robustness.

\subsubsection{Class $\{{\cal N}, {\cal S}\}$: The Bosonic SSH model}
\label{fu:subsec:guide-ns1d}\label{subsec:bosonicSSH}

With both symmetries, $K=iA$ with $A$ real and antisymmetric, and the invariant is the sign of
a ratio of Pfaffians (\cref{fu:tab:guide}; Appendix~\ref{app:PfSSH} recalls the Pfaffian). An even
number of modes per unit cell is necessary: with an odd number the gap closes at $k=0$. The
example is the Bosonic Su-Schrieffer-Heeger (SSH) model,
\begin{equation}
\label{eq:ssh:hamiltonian}
{\cal H}_{SSH}=\sum_{j=1}^Nt_1(b_j^\dagger a_j+a_j^\dagger b_j)
+\sum_{j=1}^{N-1}t_2(a_{j+1}^\dagger b_j+b_j^\dagger a_{j+1}),
\end{equation}
with $t_1,t_2\geq0$. The Fermionic SSH model was introduced for the polymer
polyacetylene~\cite{PhysRevLett.42.1698} and belongs to class BDI of the many-body tenfold way
(Table~\ref{tab:many_body_AZ}). The Bosonic model was first realized in an optical
superlattice~\cite{Malkova:09}; Ref.~\cite{2024Qian} reports the experimental state of the art.

\textit{Which symmetries protect the zero modes.} The model supports two sets of candidate
classifying symmetries, which share only the total particle number. With respect to the standard
presentation of \cref{sec:topological-classification} it is time-reversal invariant, it conserves
particle number, and it does not commute with the squeezing symmetries. This places it in the
class $\{{\cal T},{\cal N}\}$, which is trivial in one dimension (Table~\ref{table:borrowaway}):
time reversal and particle number do not protect its boundary zero modes. The model has,
however, hidden squeezing symmetries. Its dynamical matrix $G_{SSH}=\beta_3\otimes K_{SSH}$
commutes with
\begin{equation}
\label{eq:symsbSSH}
\beta_1'=\beta_1\otimes\nu_3\otimes I_N,\quad
\beta_2'=\beta_2\otimes\nu_3\otimes I_N,\quad
\beta_3'=\beta_3\otimes I_2\otimes I_N,
\end{equation}
where the Pauli matrices $\nu_i$ act on the two flavors $a$ and $b$. This is a primed
presentation of the classifying symmetries in the sense of \cref{sec:range},
$\widehat{\beta}_i'={\cal U}\widehat{\beta}_i{\cal U}^\dagger$, with the local, hence admissible,
unitary
\begin{equation}
{\cal U}\equiv e^{-i\frac{\pi}{2}{\cal N}_b},\qquad
{\cal N}_b\equiv\frac12\sum_j(b_j^\dagger b_j+b_jb_j^\dagger).
\end{equation}
Here ${\cal N}'={\cal N}$, while ${\cal T}'=e^{-i\pi{\cal N}_b}{\cal T}\neq{\cal T}$ does not commute
with the model; the physical time reversal ${\cal T}$ does, and that picture is not disturbed.
With respect to the primed symmetries the model belongs to the class
$\{{\cal N}',{\cal S}'\}$. To use the formulas of \cref{sec:B-Bs} we map the primed symmetries to
the standard ones (with ${\cal U}^\dagger$ in place of ${\cal U}$ the result changes sign, and the
invariant does not),
\begin{equation}
\label{eq:ssh'}
{\cal H}_{st}\equiv{\cal U}{\cal H}_{SSH}{\cal U}^\dagger
=\sum_{j=1}^Nit_1(-b_j^\dagger a_j+a_j^\dagger b_j)+\sum_{j=1}^{N-1}it_2(a_{j+1}^\dagger b_j-b_j^\dagger a_{j+1}),
\end{equation}
so that $K_{st}(k)=iA(k)$ with
\begin{equation}
A(k)=\begin{bmatrix}0 & t_1+t_2e^{ik}\\ -t_1-t_2e^{-ik} & 0\end{bmatrix},\quad 
(-1)^{\nu}=%
{\rm sign}\,(t_1-t_2)(t_1+t_2).
\end{equation}
The model is trivial for $t_1>t_2$ and non-trivial for $t_2>t_1$, with one Boson zero mode at the
boundary, and the invariant jumps at $t_1=t_2$, where the gap closes. The protecting many-body
symmetries of the Bosonic SSH model are therefore total Boson number and the hidden squeezing
symmetries ${\cal S}'$.

\textit{Experiment: breaking either symmetry.} In \cref{fu:fig:break1d}(b), for the chain in the
variables in which $K=iA$, a random perturbation of $A$, which preserves both symmetries, leaves
the zero mode at its finite-size value. A real symmetric term added to $K$ breaks ${\cal S}$ and
keeps ${\cal N}$; an imaginary pairing term breaks ${\cal N}$ and keeps ${\cal S}$. In both cases
the zero mode is lifted in proportion to the perturbation, but not in the same way. With ${\cal N}$ kept, $G$ is Hermitian and the lifted modes are at real frequencies. With ${\cal S}$ kept and ${\cal N}$ broken, each end keeps a pair of quadratures, one growing and one decaying, without oscillation. For the random pairing of the figure, of strength $\epsilon=0.05$, exactly four frequencies are purely imaginary, two at each end. The other $116$ become complex, with real parts of at least $0.5$, so that the bulk is weakly unstable as well. A pairing that respects the two sublattices, as in Barnett's chain (\cref{fu:subsec:guide-barnett}), keeps the bulk stable and makes the boundary alone unstable. A uniform imaginary pairing does neither: it is $\epsilon$ times the squeezing generator, which commutes with $G$, and it moves every frequency, bulk included, by $\pm i\epsilon$. The reason for the lifting is in \cref{fu:tab:guide}:
with ${\cal N}$ alone nothing is protected in one dimension, and with ${\cal S}$ alone the
relevant number is the winding of $\det N(k)$, which vanishes for this chain.

\textit{Two sets of harmless perturbations.} The chiral description and the many-body description of the Bosonic SSH model protect its boundary zero modes against different sets of perturbations. Consider number-conserving perturbations $\delta K$ of the single-particle Hamiltonian, in the basis of the modes $a_j$ and $b_j$ of \cref{eq:ssh:hamiltonian}. The chiral constraint is respected by those $\delta K$ that couple $a$ modes to $b$ modes only. The symmetries ${\cal N}'$ and ${\cal S}'$ are respected by those $\delta K$ that are real between $a$ and $b$ modes and purely imaginary among the $a$ modes and among the $b$ modes; this is the form that $K_{st}=iA$, with $A$ real and antisymmetric, takes when the transformation ${\cal U}$ is undone. The two sets overlap, in the real couplings between $a$ and $b$ modes, and neither contains the other. An imaginary coupling within a sublattice, such as \cref{eq:ssh:perturbation}, breaks the chiral constraint only. An imaginary coupling between $a$ and $b$ modes breaks ${\cal S}'$ only. On-site energies and real couplings within a sublattice break both. We have tested the four kinds numerically with random short-range perturbations on a chain of 30 unit cells. Up to a strength of $0.2\,t_2$ the boundary zero modes stay in place for the first three kinds, and they are lifted in proportion to the strength of the perturbation for the fourth. A boundary zero mode of this model is thus removed only by a perturbation that breaks both structures.
The generic term that breaks ${\cal S}$ in \cref{fu:fig:break1d}(b) contains couplings of the fourth kind.

\textit{A perturbation that breaks the chiral constraint only.} The bulk perturbation
\begin{equation}
\label{eq:ssh:perturbation}
\delta{\cal H}=-\frac{it}{2}\sum_{i}\big(a_{i+1}^\dagger a_i+b_{i+1}^\dagger b_i-{\rm h.c.}\big),
\end{equation}
an imaginary coupling within each sublattice, breaks the chiral pseudo-symmetry of the
model~\cite{Ozawa2019} but not its protecting many-body symmetries. It tilts the two bulk bands
without changing the spacing between them,
\begin{equation}
\label{eq:ssh:bands}
E_\pm(k)=t\sin(k)\pm|t_1+t_2e^{ik}| ,
\end{equation}
and for $0<t_1<t_2$ the gap at zero energy, $g\equiv\min_{k,\pm}|E_\pm(k)|$, is open for $|t|<t_2$
and closes at $t=t_2$, at the momenta with $\cos(k)=-t_1/t_2$; for $t>t_2$ the bands cross zero.

\begin{figure}[t]
    \centering
    \includegraphics[width=\columnwidth]{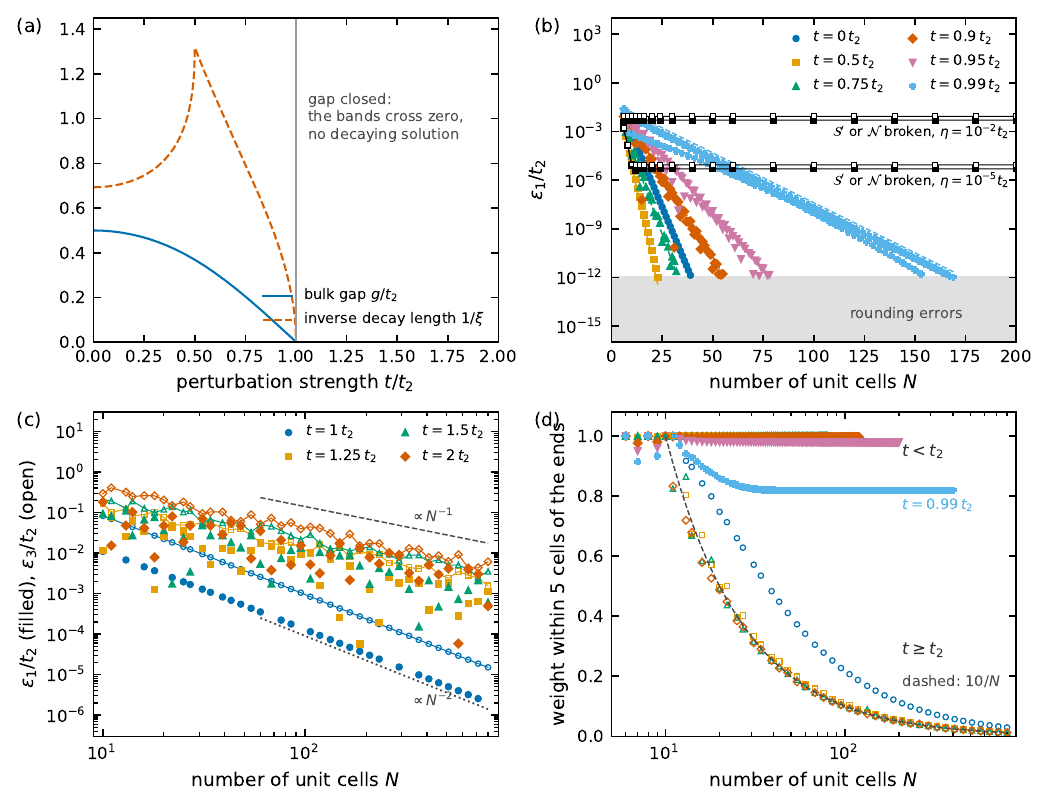}
    \caption{Finite-size scaling for the Bosonic SSH chain of \cref{eq:ssh:hamiltonian} with the perturbation of \cref{eq:ssh:perturbation}, for $t_1=t_2/2$ and open boundary conditions; $N$ is the number of unit cells. (a) Bulk gap at zero energy and inverse decay length $1/\xi$, from \cref{eq:ssh:bands,eq:ssh:quartic}; both vanish at $t=t_2$. (b) $t<t_2$: the smallest eigenvalue in absolute value, $\epsilon_1$, against $N$; the dashed lines have the bulk slope $-1/\xi$ and are not fits, and values below $10^{-12}\,t_2$, at the level of rounding errors, are not shown. (c) $t\geq t_2$: $\epsilon_1$ (filled symbols) and the third smallest eigenvalue in absolute value, $\epsilon_3$ (open symbols), on doubly logarithmic axes. (d) Weight of the two states closest to zero within five unit cells of either end, with the colors and symbols of (b) (filled, $t<t_2$) and (c) (open, $t\geq t_2$); the dashed line is the value $10/N$ of a uniformly spread state. Black squares in (b): the chain at $t=0.5\,t_2$ with a further term of strength $\eta$ that breaks ${\cal S}'$ (filled) or particle number (open), as described in the text; the level stops falling at a value proportional to $\eta$.}
    \label{fig:ssh:scaling}
\end{figure}

\textit{Finite-size scaling.} A zero-energy solution on the half-infinite chain behaves as $z^j$
away from the boundary, with $z$ a root of
\begin{equation}
\label{eq:ssh:quartic}
\frac{t^2}{4}\,(z^2-1)^2+z\,(t_1+t_2z)(t_1z+t_2)=0 .
\end{equation}
The roots come in pairs $(z,1/z)$. For $t<t_2$ two of them lie inside the unit circle and set the
decay length $\xi=-1/\ln(\max|z|)$; for $t\geq t_2$ all four lie on the unit circle, and there is
no normalizable zero-energy solution. Since a spectrum at one chain length cannot tell a boundary
mode from a bulk level close to zero, \cref{fig:ssh:scaling} follows the levels closest to zero as
the number $N$ of unit cells grows, up to $800$, for $t_1=t_2/2$. For $t<t_2$ they form a pair
$\pm\epsilon_1$ of states at the two ends, and $\epsilon_1\propto e^{-N/\xi}$ with $\xi$ within $7\%$
of the bulk value, up to $t=0.99\,t_2$: the boundary zero modes mandated by the Pfaffian invariant
survive the loss of the chiral pseudo-symmetry. For $t\geq t_2$ no level separates from the rest;
the levels closest to zero fall only as $N^{-2}$ at $t=t_2$ and as $N^{-1}$ beyond, and the states
that carry them are extended (\cref{fig:ssh:scaling}(d)).

Panel~(b) also shows what the protection consists of. At $t=0.5\,t_2$, where the chiral
pseudo-symmetry is already broken, we add a second term of strength $\eta$ that breaks one of the
two protecting symmetries and keeps the other. The coupling of \cref{eq:ssh:perturbation} with a
real amplitude in place of the imaginary one,
$\frac{\eta}{2}\sum_i(a_{i+1}^\dagger a_i+b_{i+1}^\dagger b_i+{\rm h.c.})$, conserves particle number
and breaks ${\cal S}'$. A uniform pairing, $\frac{\eta}{2}\sum_i(a_ia_i+b_ib_i+{\rm h.c.})$, keeps
${\cal S}'$ and breaks particle number. In both cases the fall stops (black squares). The level
closest to zero settles at $0.50\,\eta$ and at $0.87\,\eta$, respectively, for $\eta=10^{-2}t_2$ and
for $\eta=10^{-5}t_2$ alike, and it stays there up to $200$ cells while the level of the symmetric
chain goes on falling through it. The zero mode is removed by the term and not by the finite size,
in proportion to the strength of the term, and the lifted states remain at the ends. With the
pairing the lifted frequency is imaginary once the chain exceeds a critical length: the Boson zero
mode has become a boundary squeezer, the subject of \cref{fu:subsec:guide-barnett}.

\subsubsection{Class $\{{\cal S}\}$ with a gapped parent in $\{{\cal N},{\cal S}\}$: Barnett's chain}
\label{fu:subsec:guide-barnett}

Barnett~\cite{Barnett2013} considered Bosons condensing in the excited band of 
a double-well superlattice. The Bogoliubov theory of their fluctuations is 
captured by the quadratic Hamiltonian
\begin{equation}
\label{eq:barnett}
{\cal H}_{B}=-J\sum_{n}\big(1+\bar\epsilon(-1)^n\big)\big(a_n^\dagger a_{n+1}+{\rm h.c.}\big)
+(2J+u-\Delta_B)\sum_n a_n^\dagger a_n+\frac u2\sum_n\big(a_na_n+{\rm h.c.}\big),
\end{equation}
with $0<\bar\epsilon<1$, $u$ the mean-field interaction energy, and $\Delta_B$ the mean-field energy difference between the two bands (our $u$ is precisely Barnett's $\Delta$, 
renamed here so as not to clash with our pairing matrix). %
For an odd number of sites, starting with a weak bond, Barnett
found that at the detuning $\Delta_B=2J+u$ and for $u<2J\bar\epsilon$ the bulk is dynamically stable
while the boundary carries one pair of normal frequencies $\pm iu$. As a consequence,
one boundary quadrature grows as $e^{ut}$.

Within our framework, and considering first the standard presentation of the
many-body symmetries, $K$ and $\Delta$ are real and $\Delta\neq0$, so the
chain is in the class $\{{\cal T}\}$. The statements of \cref{sec:B-Bs} 
and of the appendices for this class hold. No zero mode is protected, and there 
is none. For example, on an open chain of $101$ sites with
$u=0.3J$ and $\bar\epsilon=0.5$, the smallest singular value of $G$ is $u$, against a bulk
protecting gap $g=2J\bar\epsilon-u=0.70J$. The chain also shows how the protecting gap differs from the band gap. The bulk frequencies are $\pm\sqrt{\kappa(k)^2-u^2}$, where $\pm\kappa(k)$ are the eigenvalues of $K(k)$, so that the bands of $G$ stay at the distance $\sqrt{g(g+2u)}=0.95J$ from zero, well above $g$. As $u$ approaches $2J\bar\epsilon$ the protecting gap closes linearly, and the band gap only as a square root. The dynamical matrix is not normal (remark~(c) after
Proposition~\ref{apx:reduction}), and at the two detunings $\Delta_B=2J$ and $\Delta_B=2J+2u$, where the boundary frequency passes from real to imaginary through zero, it has a Jordan block at zero. The second case of remark~(a) occurs here. 
The instability is not a skin effect in the sense of \cref{fu:subsec:zerospace}: the bulk is dynamically stable, so every index vanishes, at $z=iu$ in particular. Finally, the boundary 
can be gapped by a time-reversal invariant boundary term, as Theorem~\ref{fu:thm:complete} 
predicts must be the case. For example, an on-site energy $2J$ on the first site 
makes all the frequencies real and raises the smallest singular value, the 
protecting gap of the bulk, to $0.701J$.

None of this however explains why the instability is, as pointed out 
by Barnett, so hard to remove. There is a hint in the fact that, at $\Delta_B=2J+u$,
the on-site term vanishes, $K$ couples the two sublattices only, and the chain is the
Bosonic SSH model with an added uniform pairing. The pairing breaks particle number 
but commutes with the hidden squeezing symmetry ${\cal S}_2'$ of \cref{eq:symsbSSH}, 
and so does $G$, exactly at this detuning and at no other. Barnett's chain is, therefore,
an instance of the numerical experiment ``breaking ${\cal N}$,
keeping ${\cal S}$'' that we pursued for the Bosonic SSH model. In this case, 
the particle number symmetry is broken by the interactions of a condensate.

The chain is then in the class $\{{\cal S}'\}$, and it meets the hypothesis of the third
correspondence of \cref{fu:subsec:zerospace}: the bulk frequencies are real and non-zero, so
the eigenvalues of $N(k)$ are imaginary and non-zero, and $N(k)$ has no real eigenvalue. The
boundary of the Bosonic SSH model has one real eigenvalue of $\widetilde N$, the Boson zero
mode at $\lambda=0$, so that $\nu=1$ at the end with the weak bond. The pairing moves the
eigenvalue to $\lambda=u$ and cannot change the parity. As long as ${\cal S}'$ is kept, that end
carries an odd number of boundary squeezers, and at least one boundary quadrature grows
exponentially, except at the isolated values of a boundary term at which its rate passes
through zero. This is why the instability is so hard to remove. The Bosonic SSH model is the parent of Barnett's chain in the sense of \cref{fu:subsec:zerospace}: switching off the pairing, $u\to0$ along the optimal detuning, keeps the protecting gap open.

This picture holds well against numerical experiments. 
On the chain above, which has an odd number of sites, no boundary term that keeps
${\cal S}'$ can remove the pair of boundary quadratures that grow and decay without oscillating,
for an elementary reason. The real block $N$ has odd size, and a real matrix of odd size has a
real eigenvalue. Terms that break ${\cal S}'$ can remove it: random time-reversal invariant ones
did so in $47$ of $200$ trials at norm $J$ and in $50$ of $200$ at norm $3J$. Considering next three one-parameter
families of boundary terms that keep ${\cal S}'$, they only managed
to bring the growth rate to zero at one isolated point at most. 

By Theorem~II of \cref{app:index}, the protected  parity is the mod-two 
index $\nu$ of the Bosonic SSH model, carried over to the class $\{{\cal S}'\}$. Switching the pairing off, that is, letting $u\to0$, keeps the bulk frequencies real and 
non-zero, since $u<2J\bar\epsilon$ throughout, so the parity cannot change along 
the way. At $u=0,$ that parity is precisely the parity of the Boson zero modes 
at that end.%
The argument uses only that $N$ is real and that $N(k)$ has no real eigenvalue (see Proposition~\ref{apx:Sparity}). With particle number broken and squeezing kept, 
the Pfaffian invariant of the Bosonic SSH model protects, at each end where $\nu=1$, an odd number of quadratures that grow or decay without oscillating. 
Numerically, the parity belongs to each end, and the number does not. On the chain above,
random boundary terms that keep ${\cal S}'$ left one, three or five real eigenvalues of $N$ at
the weak-bond end, each of them a pair of such quadratures, and none, two or four at the
strong-bond end, where $\nu=0$, in $300$ trials at each end. With $101$ sites the two parities
are tied to each other: the number of real eigenvalues of a real matrix has the parity of its
size. On a chain of $100$ sites the size of $N$ is even and no real eigenvalue is forced. There,
with a weak bond at both ends, random terms at one end left one, three or five real eigenvalues at
that end and one at the other; with a strong bond at both ends, none, two or four at that end and
none at the other, in all of $300$ trials each.

\textit{Experiment: a boundary squeezer is not a skin effect.} \Cref{fu:tab:skin} applies
the tests of \cref{fu:subsec:zerospace} to Barnett's chain and to the Bosonic Kitaev chain of
\cref{fu:subsec:guide-bkc}, whose boundary quadratures are the output of an index. The two
chains have opposite signatures. In Barnett's chain the bulk is stable and the boundary is not.
The two frequencies $\pm iu$ are the only ones off the real axis, their left and right
eigenvectors sit at the same end, and the rate equals $u$ to twelve digits for $41$ and for
$81$ sites. In the Bosonic Kitaev chain the periodic chain is unstable and the open chain is
stable, the eigenvectors of the open chain are ill conditioned, and the two conserved
quadratures sit at opposite ends. Switching off the pairing separates the two chains as well. The protecting gap of Barnett's chain stays open, from $0.70J$ at $u=0.3J$ to $1.00J$ at $u=0$, where the chain is the Bosonic SSH model with $\nu=1$; that of the Bosonic Kitaev chain is $|\delta|$ and closes.

\begin{table}[t]
\centering
\footnotesize
\renewcommand{\arraystretch}{1.2}
\begin{tabular}{|l|c|c|}
\hline
 & Barnett's chain & Bosonic Kitaev chain\\
\hline\hline
Largest growth rate, periodic chain & $0$ & $0.4$\\
\hline
Largest growth rate, open chain & $0.3$ & $0$\\
\hline
Frequencies off the real axis, open chain & $2$ of $202$ & $0$ of $82$\\
\hline
Condition number of the eigenvectors, open chain & of order $10$ & of order $10^{7}$\\
\hline
Overlap of the left and right boundary eigenvectors & $1.000$ & of order $10^{-7}$\\
\hline
Index of the block $\widetilde N$ at the boundary rate & $0$ & $|w|=1$\\
\hline
Switching off the pairing & gap stays open: SSH model, $\nu=1$ & gap closes\\
\hline
\end{tabular}
\caption{A boundary squeezer against a skin effect. Barnett's chain, \cref{eq:barnett}, at
$\Delta_B=2J+u$ with $u=0.3J$, $\bar\epsilon=0.5$ and $101$ sites ($100$ for the periodic
chain), in units of $J$; the Bosonic Kitaev chain with $t=1$, $\delta=0.4$ and $41$ sites ($40$
for the periodic chain). The overlap is $|\langle l|r\rangle|/(\|l\|\,\|r\|)$ for the left and
right eigenvectors of the boundary frequency, which is $\pm iu$ for Barnett's chain and zero
for the Bosonic Kitaev chain. The condition number, and the overlap where it is small, depend on
the choice of eigenvectors within degenerate subspaces: only their orders of magnitude are
meaningful. In the last row the pairing is $u$, switched off along the optimal detuning, for Barnett's chain, and $\delta$ for the Bosonic Kitaev chain.}
\label{fu:tab:skin}
\end{table}

\begin{figure}[t]
    \centering
    \includegraphics[width=\columnwidth]{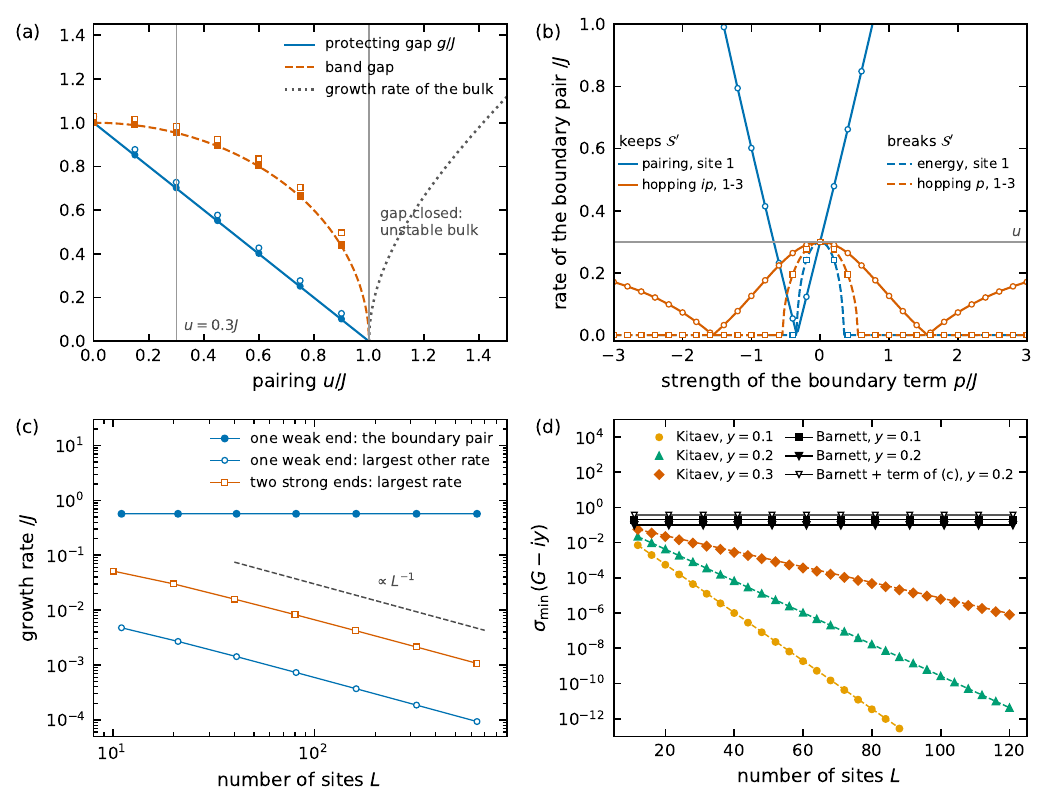}
    \caption{Finite-size scaling and protection for Barnett's chain, \cref{eq:barnett}, at
    $\Delta_B=2J+u$ with $\bar\epsilon=0.5$ and, except in (a), $u=0.3J$; $L$ is the number of
    sites. (a) Bulk: the protecting gap $g=2J\bar\epsilon-u$ and the band gap $\sqrt{g(g+2u)}$
    against the pairing, and the growth rate of the bulk once the gap has closed. Symbols: smallest
    singular value of $G$ (circles) and smallest frequency (squares) of open chains with two strong
    ends, of $20$ (open) and $80$ (filled) sites. (b) Protection: rate of the non-oscillating
    boundary pair of a chain with one weak end against the strength $p$ of a boundary term. Solid:
    terms that keep ${\cal S}'$, a pairing $\frac p2(a_1a_1+{\rm h.c.})$ and a hopping
    $ip\,a_1^\dagger a_3+{\rm h.c.}$ Dashed: terms on the same sites that break it, an on-site energy
    $p\,a_1^\dagger a_1$ and a hopping $p\,a_1^\dagger a_3+{\rm h.c.}$ Lines: $81$ sites; symbols: $21$
    sites. (c) Scaling with the first of these terms at $p=u$: rate of the boundary pair, largest of
    the other growth rates, and largest growth rate of a chain with two strong ends and the same
    term. (d) Smallest singular value of $G-iy$ on the open chain, for the Bosonic Kitaev chain with
    $t=1$ and $\delta=0.4$ (the dashed lines have the slope that the bulk predicts and are not fits)
    and for Barnett's chain with one weak end, without and with the boundary term of (c); $y$ is in
    units of $t$ and of $J$, respectively.}
    \label{fu:fig:barnett:scaling}
\end{figure}

\textit{Finite-size scaling and protection.} A spectrum at one chain length cannot tell a
boundary instability from a weak instability of the bulk, and a boundary term at one strength
cannot tell protection from chance. \Cref{fu:fig:barnett:scaling} addresses both, for $u=0.3J$
and $\bar\epsilon=0.5$.

Three kinds of open chain must be told apart. A chain with an odd number of sites has one weak
end, and its rate is $u$ at every length, because the zero mode of the parent chain is then exact.
As said above, no term that keeps ${\cal S}'$ can leave such a chain without a pair of non-oscillating
quadratures, because its real block $N$ has odd size. A chain with two
strong ends has no boundary mode, and it is the place to see the two gaps of the bulk: its
smallest singular value tends to the protecting gap, $0.70J$, and its smallest frequency to the
band gap, $0.95J$ (panel~a). A chain with two weak ends has two boundary squeezers, one at each
end. Their number is even, and in a short chain they annihilate: the boundary frequencies are
$\pm i\sqrt{u^2-\epsilon_1^2}$, where $\epsilon_1$ is the splitting of the Boson zero modes of the
parent chain of the same length (\cref{fig:ssh:scaling}(b), $t=0$). A chain of $n$ cells is
unstable only if $u$ exceeds $\epsilon_1(n)$, which falls as $e^{-n/\xi}$ with the decay length
$\xi$ of the bulk.

Panel~(b) is the test of protection. It compares two pairs of boundary terms of strength $p$
that act on the same sites and differ only in whether they commute with ${\cal S}'$. The first pair is a pairing and an on-site energy on the first site. The second is a hopping between the first and the third site with
an imaginary and with a real amplitude. The member of each pair that breaks ${\cal S}'$ removes
the instability, for $|p|>0.34J$ and for $|p|>0.55J$, respectively: every frequency is then real.
The member that keeps ${\cal S}'$ does not, up to $|p|=3J$, ten times $u$. The rate of the
non-oscillating pair vanishes only at isolated strengths, $p=-0.34J$ for the pairing and
$p=\pm1.56J$ for the hopping, where the pair is a Boson zero mode. The curves for $21$ and for
$81$ sites coincide, as they must for a property of one boundary, and on a chain of $40$ sites
with two weak ends a term at one end leaves an odd number of squeezers at that end and one at the
other. The
mechanism is the parity of \cref{fu:subsec:zerospace} and not an index, and the conclusion is
nonetheless that of the simpler models: \emph{the protecting symmetry is ${\cal S}'$}. What
differs is the scale. A zero mode is lifted by any term that breaks its protecting symmetry, in
proportion to the strength of the term (\cref{fig:ssh:scaling}(b)). The pair $\pm iu$ is not at
zero, and a term that breaks ${\cal S}'$ must be of the order of $u$ to remove it; not every such
term does.

A boundary term that keeps ${\cal S}'$ does spoil the simplicity of Barnett's spectrum, and here
the scaling is needed (panel~c). With the pairing on the first site raised to $2u$, all the
frequencies of the open chain leave the real axis. Only two are on the imaginary axis, at the
rate $0.570J$, which is the same to nine digits from $21$ to $641$ sites. The largest of the
other growth rates falls as $1/L$, as the effect of a boundary on extended modes does, and so
does the largest rate of the chain with two strong ends, which has no boundary pair. In the limit
of a long chain the bulk is stable, and one boundary squeezer remains at each weak end.

Panel~(d) is the test of a skin effect that needs no eigenvector. A non-zero index at the
frequency $z$ gives a finite chain a pseudomode, which $G-z$ annihilates up to an error that is
exponentially small in the length~\cite{ReichelTrefethen1992, TrefethenEmbree2005}; that error is
the smallest singular value of $G-z$. For the Bosonic Kitaev chain it falls exponentially for
$z=iy$ inside the loop of the periodic spectrum, $|y|<|\delta|$, at the rate that the bulk
predicts. For Barnett's chain it equals $|y-u|$, the distance from $iy$ to the boundary
frequency, at every length: the frequency $iu$ is an isolated eigenvalue, as well conditioned as
an eigenvalue of a normal matrix, with no pseudomodes around it.

\subsubsection{Class $\{{\cal S}\}$ with a gapless parent in $\{{\cal N}, {\cal S}\}$: 
the Bosonic Kitaev chain}
\label{fu:subsec:guide-bkc}\label{subsec:applications-to-bosonic-models}

The Bosonic Kitaev chain (BKC), the first example of a topological directional
amplifier~\cite{2018McDonald}, is
\begin{equation}
{\cal H}=\frac12\sum_j\big(it\,a_ja_{j+1}^\dagger+i\delta\,a_j^\dagger a_{j+1}^\dagger+{\rm h.c.}\big),
\qquad K=\frac{it}{2}(T^\dagger-T),\quad \Delta=\frac{i\delta}{2}(T+T^\dagger),
\end{equation}
with $t$ and $\delta$ real and $\delta\neq-t$. Both $K$ and $\Delta$ are purely imaginary, so the
class is $\{{\cal S}\}$, and
\begin{equation}
\label{eq:bkc:B1}
N(k)=\frac{t-\delta}{2}e^{ik}-\frac{t+\delta}{2}e^{-ik}=it\sin k-\delta\cos k,\qquad
g=\min(|t|,|\delta|),\qquad w=-{\rm sign}(t\delta).
\end{equation}
The gap condition holds for $t\delta\neq0$, and the half-infinite chain then has one conserved
boundary quadrature. Without pairing, $\delta=0$, the gap is closed: the chain has no gapped parent in $\{{\cal N},{\cal S}\}$, and its boundary modes are created by the pairing (\cref{fu:subsec:zerospace}). The same computation with $N(k)-E$ in place of $N(k)$ shows more: for every
real $|E|<|\delta|$ the boundary carries a quadrature that decays or grows exactly as
$e^{\mp Et}$. The conserved one is the member $E=0$ of this family.

\textit{The zero modes in closed form.} In terms of quadratures,
\begin{equation}
\label{eq:BKCquads}
{\cal H}=\frac{\delta+t}{2}\sum_{j=1}^{N-1}\big(x_jp_{j+1}+\epsilon\,p_jx_{j+1}\big),\qquad
\epsilon\equiv\frac{\delta-t}{\delta+t},
\end{equation}
with $|\epsilon|<1$ for $t\delta>0$ and $|\epsilon|>1$ for $t\delta<0$. For a chain of odd length
$N=2M+1$ the Hermitian operators
\begin{equation}
\label{eq:majboleft}
L\equiv\sum_{j=0}^{M}(-\epsilon)^jx_{2j+1},\qquad
R\equiv\sum_{j=0}^{M}(-\epsilon)^jp_{N-2j}
\end{equation}
commute with ${\cal H}$. For $|\epsilon|<1$, $L$ is localized at the left end and $R$ at the right
end: they are the conserved quadratures of the $x$ type and of the $p$ type that
\cref{fu:tab:guide:boundary} predicts for $w<0$. Their weights decay as $|\epsilon|^j=e^{-j/\ell}$, with $j$ counting pairs of sites and
$\ell=-1/\ln|\epsilon|$, which diverges at the topological transition, as it should. Their
commutator is $[L,R]=i(M+1)(-\epsilon)^M$, so that suitably normalized multiples $X_l$ of $L$ and
$P_r$ of $R$ satisfy $[X_l,P_r]=i$. The zero modes of the BKC are thus an example of Majorana
Bosons~\cite{Flynn2020, PRLFlynnCobaneraViola2021, PhysRevB.108.214312}, the Bosonic analogues of
the Majorana Fermions of the Fermionic Kitaev chain~\cite{Kitaev_2001}. The analogy is perfect at
the level of the algebra of the zero modes and breaks down for the rest of the spectrum. The Majorana Fermions lie in the middle of an energy gap, while the Majorana Bosons are embedded in
the rest of the spectrum, because of the non-Hermitian skin effect.

\textit{Experiment: breaking ${\cal S}$.} \Cref{fu:fig:break1d}(a) shows the smallest singular value of the
dynamical matrix of an open chain of $40$ sites under three perturbations of strength $\epsilon$. A
random perturbation of $t$, $\delta$ and of an on-site squeezing term preserves ${\cal S}$, and the
zero mode stays at its finite-size value of about $10^{-8}$ up to $\epsilon=0.2$. Adding
$\epsilon{\cal N}$, a detuning, breaks ${\cal S}$ and lifts the zero mode to exactly $\epsilon$. A generic
random perturbation lifts it to about $0.2\,\epsilon$.

\textit{Experiment: finite size.} On an open chain of even length the boundary quadrature is not
exactly conserved. For $t=1$, $\delta=0.4$ and $L=20,40,80$ sites it has moved by ten per cent at
times $16$, $38$ and $81$, against the guaranteed times $15$, $36$ and $78$
(Proposition~\ref{apx:time} with $\gamma=|\delta|$). The time grows linearly with $L$ although
the open chain is dynamically stable for $|t|>|\delta|$~\cite{2018McDonald}: what matters is not
the spectrum of the finite chain but its
pseudospectrum~\cite{PRLFlynnCobaneraViola2021, PhysRevB.108.214312, PhysRevA.110.032207} (\cref{app:stability}).

\subsection{Two dimensions}
\label{fu:subsec:guide-2d}

In two dimensions we take three models in the order of their protecting symmetries, which is also
the order in which they entered the subject. The Bosonic Chern insulator, the simplest model of the
topological bands that have been studied for magnons and in optomechanics~\cite{Shindou2013,
Peano2015}, has particle number alone, and its Chern number forces a boundary band through zero. A
model of our own in the class $\{{\cal N},{\cal S}\}$ adds squeezing, which pins the crossing at an
invariant boundary momentum that the weak invariants choose. A stack of Bosonic Kitaev chains has
squeezing alone, and its boundary carries a flat band of conserved quadratures.

\subsubsection{Class $\{{\cal N}\}$: The Bosonic Chern insulator}
\label{fu:subsec:guide-chern}

A Bosonic Chern insulator,
$K=\sin k_x\sigma_x+\sin k_y\sigma_y+(\cos k_x+\cos k_y-1)\sigma_z+0.3\sin k_y$, has a protecting gap of $0.70$
and a boundary band that crosses zero. We searched numerically for a real symmetric term, acting on
the outermost layer of a ribbon only, that removes the crossing. Among the terms that conserve particle
number the search fails: the smallest singular value, minimized over $k_y$, stays at zero. A term
that breaks particle number raises it to $0.58$. The boundary is then gapped in the sense that no normal frequency, real or complex, lies near zero, and the model is no
longer dynamically stable.

\subsubsection{Class $\{{\cal N}, {\cal S}\}$: A ladder of symmetries}
\label{fu:subsec:guide-ladder}

\begin{figure}[t]
    \centering
    \includegraphics[width=\columnwidth]{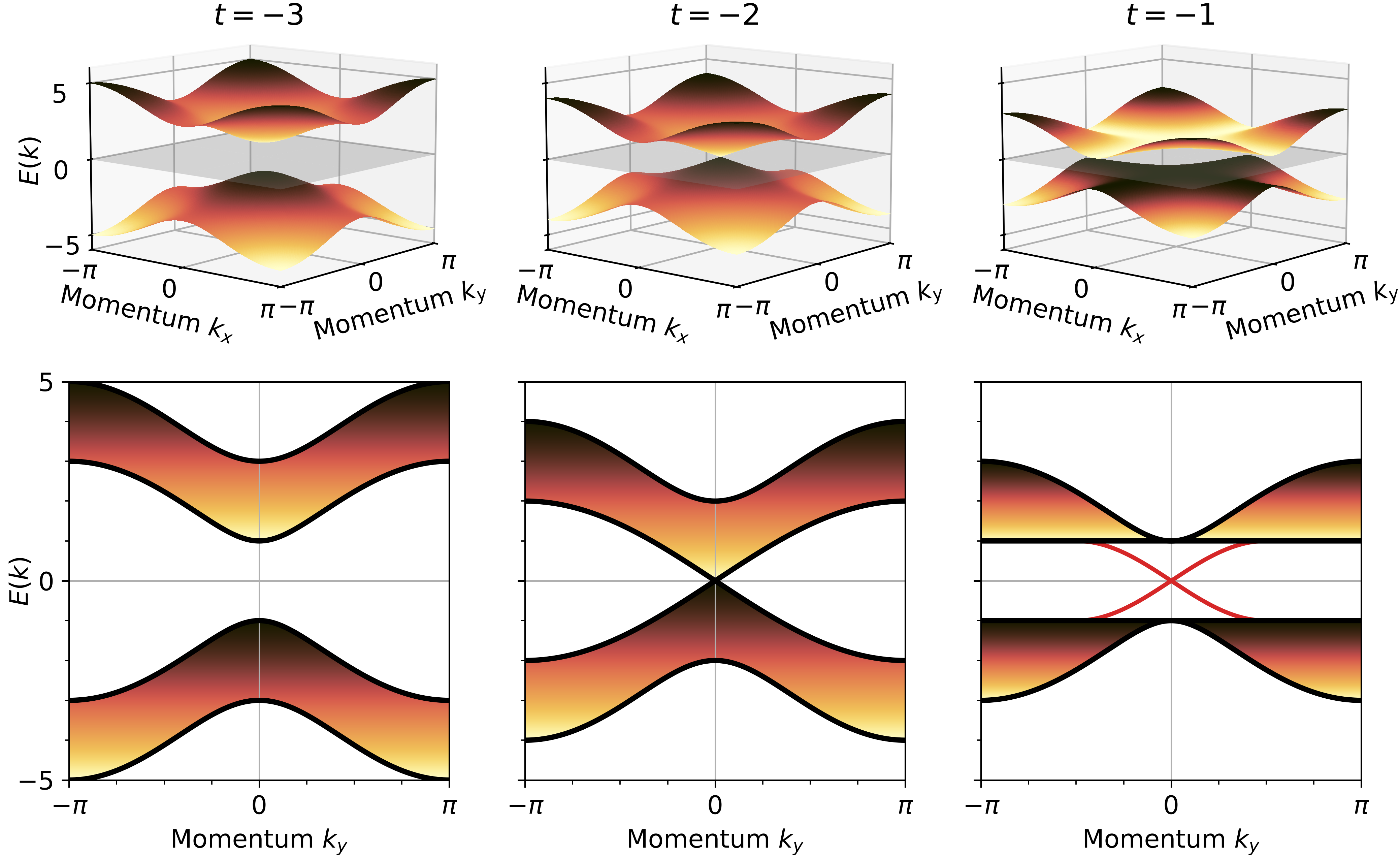}
    \vspace{-2em}
    \caption{Bulk bands of the model of \cref{eq:2Dmodel} for $t=-3$ (the trivial phase), $t=-2$ (the transition point) and $t=-1$ (the non-trivial phase). The red lines correspond to the spectrum when the $x$ direction is finite, and are only plotted within the band gap.}
    \label{fig:2D-unperturbed}
\end{figure}

\begin{figure}[t]
    \centering
    \includegraphics[width=\columnwidth]{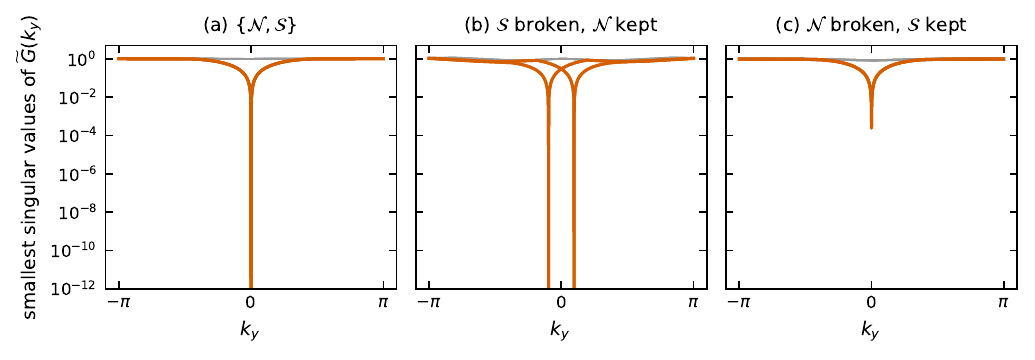}
    \caption{A ladder of symmetries in $d=2$: the two-dimensional model of \cref{eq:2Dmodel} in class $\{{\cal N},{\cal S}\}$ at $t=-1$,
    on a ribbon of $24$ sites open along $x$. Ten smallest singular values of the dynamical matrix
    at each $k_y$; the four smallest are in red. (a) Both symmetries.
    (b) ${\cal S}$ broken by an energy difference $0.3\,\sigma_z$ between the two modes, ${\cal N}$ kept; the zeros sit at $k_y=\pm0.30$ because the dynamical matrix contains both $K(k_y)$ and $-K(-k_y)^*$. (c) ${\cal N}$ broken by a
    random on-site and nearest-neighbor pairing of strength $0.3$ that keeps ${\cal S}$; the dip at $k_y=0$ stops at $2\times10^{-4}$, the rate of a quadrature that grows without oscillating (see the text).}
    \label{fu:fig:ladder}
\end{figure}

In two dimensions the class $\{{\cal N},{\cal S}\}$, with an even number of modes per site, has the
structure of the Fermionic class D (Tables~\ref{tab:many_body_AZ} and~\ref{table:borrowaway}), and
its invariant is the Chern number of the bands below zero~\cite{2013Bernevig}. Unlike class D,
which has no symmetry constraint, it has two protecting symmetries, and breaking ${\cal S}$ takes
it to the class $\{{\cal N}\}$ of the Bosonic Chern insulator. We illustrate this with the model
\begin{equation}
\label{eq:2Dmodel}
K(\mathbf{k})=iA(\mathbf{k}),\qquad
A(\mathbf{k})=\begin{bmatrix} i\sin k_y & -(t+e^{ik_x}+\cos k_y)\\ t+e^{-ik_x}+\cos k_y & -i\sin k_y\end{bmatrix},
\end{equation}
with two modes $a$ and $b$ per site. Its only parameter, $t$, is an on-site hopping amplitude
that mixes them. In real space $A$ is real and antisymmetric, so the class is
$\{{\cal N},{\cal S}\}$, and the bands are real because particle number is conserved. The model is
gapped around zero except for $t=-2,0,2$, where the bands touch at zero, and it is non-trivial
for $|t|<2$ and trivial for $|t|>2$ (\cref{fig:2D-unperturbed}). At the four invariant momenta
${\rm Pf}\,A=-(t\pm1\pm1)$, so the parity of the Chern number is $(-1)^{\rm C}={\rm sign}(t^2-4)$,
in agreement. For an edge normal to $x$ and $t=-1$ we find ${\rm C}=-1$, $\nu_0=1$ and
$\nu_\pi=0$: one boundary band crosses zero, and the crossing is pinned at $k_y=0$. For $t=+1$,
${\rm C}=+1$, $\nu_0=0$ and $\nu_\pi=1$, and the crossing sits at $k_y=\pi$.
\Cref{fu:fig:ladder}(a) shows the case $t=-1$.


\textit{Experiment: descending the ladder.} Breaking ${\cal S}$ with a real on-site term in $K$ takes the
model to class $\{{\cal N}\}$, where the Chern number alone protects the boundary band. In \cref{fu:fig:ladder}(b) the term is an energy difference $0.3\,\sigma_z$ between the two modes: the band still crosses zero, but nothing pins the crossing any more, and it has moved, on both edges, from $k_y=0$ to the momentum with $\sin k_y=0.3$. Not every such term moves it. The bulk perturbation
\begin{equation}
\label{eq:2Dmodel-perturbation}
\delta{\cal H}=v_0\sum_{\mathbf k}\big(a_{\mathbf k}^\dagger b_{\mathbf k}+b_{\mathbf k}^\dagger a_{\mathbf k}\big),\qquad
\delta K_{\mathbf k}=v_0\sigma_x ,
\end{equation}
also breaks ${\cal S}$ and keeps ${\cal N}$, but it leaves $K$ block off-diagonal at $k_y=0$, and the crossing stays there. For small $v_0$ it deforms the non-trivial phase of the class $\{{\cal N},{\cal S}\}$ at $t=-1$ into a non-trivial phase of the class $\{{\cal N}\}$, and at $v_0=1$ there is a transition to the trivial phase of that class. Breaking
${\cal N}$ instead, with a random pairing of strength $0.3$ that keeps ${\cal S}$, takes the model to class
$\{{\cal S}\}$, where the relevant winding numbers vanish: in \cref{fu:fig:ladder}(c) no singular value
reaches zero, and the boundary band has left zero frequency. It has not left the boundary entirely. At $k_y=0$, where $\nu_0=1$, each edge keeps a pair of quadratures that grow and decay without oscillating,
at the rates $2\times10^{-4}$ and $6\times10^{-3}$ on the two edges, as in Barnett's chain
(\cref{fu:subsec:guide-barnett}). At $k_y=\pi$, where $\nu_\pi=0$, there is none, and the frequencies of
the bulk become complex. A uniform squeezing term would have shown nothing: it is a multiple of the
squeezing generator and moves every frequency by $\pm0.3i$.

\subsubsection{Class $\{ {\cal S}\}$: Boundary flat bands}
\label{fu:subsec:guide-flat}

\begin{figure}[t]
    \centering
    \includegraphics[width=\columnwidth]{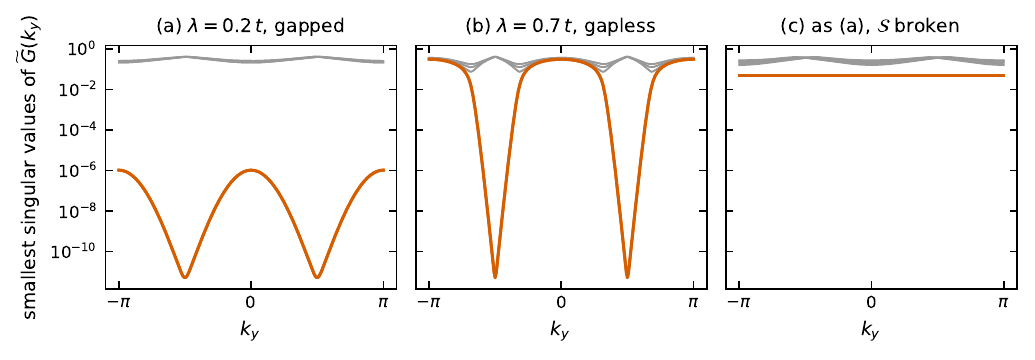}
    \caption{Boundary flat band of the squeezing class in $d=2$, for the model of
    \cref{fu:eq:2Dmodel} with $t=1$, $\delta=0.4$ on a ribbon of $60$ sites, open along $x$. Eight
    smallest singular values of the dynamical matrix at each $k_y$; the two smallest (red) are the
    boundary zero modes, a conserved $x$-type quadrature on one edge and a $p$-type one on the
    other. (a) Gapped bulk: zero modes at every $k_y$, with a finite-size splitting of at most
    $10^{-6}$. (b) Gapless bulk: zero modes only where $|\lambda\cos k_y|<\delta$. (c) As (a), with
    ${\cal S}$ broken by the term $0.05\,{\cal N}$.}
    \label{fu:fig:weak}
\end{figure}

A stack of Bosonic Kitaev chains coupled by terms that respect ${\cal S}$ has
\begin{equation}
\label{fu:eq:2Dmodel}
N(\mathbf{k})=it\sin k_x-\delta\cos k_x+\lambda\cos k_y .
\end{equation}
The bulk is gapped for $|\lambda|<|\delta|$, with $g=|\delta|-|\lambda|$, $w_x=-{\rm sign}(t\delta)$
and $w_y=0$: an edge normal to $x$ carries a flat band of conserved quadratures, one per boundary
cell, and an edge normal to $y$ carries none. At $|\lambda|=|\delta|$ the gap closes, and for
$|\lambda|>|\delta|$ the bulk has point zeros at $k_x=0$ or $\pi$, $\cos k_y=\pm\delta/\lambda$; the
boundary zero modes then survive only on the arcs of $k_y$ where $|\lambda\cos k_y|<|\delta|$, as
for the flat bands of nodal chiral systems. \Cref{fu:fig:weak}(a,b) shows both regimes.

\textit{Experiment: breaking ${\cal S}$.} Adding $\epsilon{\cal N}$ lifts the whole flat band to $\epsilon$
(\cref{fu:fig:weak}(c), $\epsilon=0.05$).

\begin{passage}

\begin{table}[H]
\centering
\footnotesize
\setlength{\tabcolsep}{4pt}
\renewcommand{\arraystretch}{1.25}
\resizebox{\linewidth}{!}{%
\begin{tabular}{|l|c|c|l|l|}
\hline
Boundary feature & Class & Protection & Perturbation & Outcome\\
\hline\hline
Boson zero mode, $d=1$ & $\{{\cal N},{\cal S}\}$ & ${\cal N}$ and ${\cal S}$ & perturbation of $A$ & survives\\
 & & & breaking ${\cal S}$ & lifted in proportion to $\epsilon$, to real frequencies\\
 & & & breaking ${\cal N}$, keeping ${\cal S}$ & moved to imaginary frequencies (parity)\\
\hline
Boundary squeezer, $d=1$ & $\{{\cal S}'\}$ & ${\cal S}'$ (parity $\nu$) & boundary term keeping ${\cal S}'$ & survives\\
 & & & boundary term keeping ${\cal T}$, breaking ${\cal S}'$ & can be removed\\
\hline
Conserved quadrature, $d=1$ & $\{{\cal S}\}$ & ${\cal S}$ & perturbation preserving ${\cal S}$ & survives\\
 & & & $\epsilon{\cal N}$, or generic & lifted in proportion to $\epsilon$\\
\hline
Boundary band at zero, $d=2$ & $\{{\cal N}\}$ & ${\cal N}$ & boundary term conserving ${\cal N}$ & cannot be removed\\
 & & & boundary term breaking ${\cal N}$ & removed\\
\hline
Pinned boundary band, $d=2$ & $\{{\cal N},{\cal S}\}$ & ${\cal N}$; ${\cal S}$ pins & breaking ${\cal S}$ & band survives, unpinned\\
 & & & breaking ${\cal N}$ & removed from zero frequency (parity at $k_y=0$)\\
\hline
Flat band, $d=2$ & $\{{\cal S}\}$ & ${\cal S}$ & $\epsilon{\cal N}$ & lifted to $\epsilon$\\
\hline
\end{tabular}}
\caption{The numerical experiments of this section. In every case the outcome is the one
predicted by the index theorems, or, for the growing quadratures, by the parity
argument of \cref{fu:subsec:guide-barnett}: a feature survives the perturbations that respect its
protecting symmetries and is removed when one of them is broken. \Cref{fig:ssh:scaling}(b) and \cref{fu:fig:barnett:scaling}(b) show the first two.}
\label{fu:tab:experiments}
\end{table}

\end{passage}

\section{\label{sec:conclusion}Conclusions and outlook}
In this paper we have established that there exists a collection 
of
three (out of seven) Bosonic many-body symmetry classes
of quadratic Bosonic Hamiltonians
that support robust, many-body symmetry-protected
bulk-boundary correspondences in various space
dimensions $d\leq 3$ (the other four have only the zero-dimensional invariant in $d=1,2,3$, which no boundary sees).
For illustration, we classified and investigated from
the many-body point of view three crucially important models:
the Bosonic SSH model, the chain of Barnett~\cite{Barnett2013}, and the Bosonic Kitaev chain. Since we
prove in this paper that Bosons do not support chiral 
pseudo-symmetries of the sublattice type at the many-body level, 
our analysis of the Bosonic SSH model does not rely on its chiral pseudo-symmetry. The two descriptions coexist. Each protects the boundary zero modes against its own set of perturbations, and the two sets overlap without coinciding (Section~\ref{subsec:bosonicSSH}).
Within the many-body framework, the Bosonic SSH model is characterized 
by a 
Pfaffian invariant and its protecting symmetries are 
total particle number and non-compact squeezing symmetries. With particle number broken and squeezing kept, as in Barnett's chain, its Pfaffian invariant survives as long as no bulk mode has a purely imaginary frequency, and it protects at each end an odd number of quadratures that grow or decay without oscillating.
We also applied the many-body framework to three models
in two space dimensions. 
 
For a quadratic Hamiltonian a many-body symmetry is equivalent to a constraint on the dynamical matrix, and nothing that follows from it is invisible at that level. What the many-body formulation adds is this. (i) It selects the constraints: particle number and squeezing commute with the dynamical matrix and single out the blocks that carry the indices, which a classification by the intrinsic symmetries of that matrix does not see (\cref{fu:tab:comparison}). 

(ii) It explains why a winding number appears for Bosons at all: squeezing commutes with the dynamical matrix and splits it into two blocks that are not Hermitian in general, and the winding number is the index of one of them (\cref{eq:aux_b1}). (iii) It identifies the boundary zero modes of the squeezing class as conserved quadratures, of the $x$ or of the $p$ type according to the sign of the winding number (Proposition~\ref{apx:S1d}). (iv) It separates the classes by a measurable property: a boundary mode of a finite system is conserved for a time that grows at least exponentially with the size if particle number is conserved, and at least linearly if it is not (Proposition~\ref{apx:time}). (v) It states the protection in operational terms: the harmless perturbations are those invariant under named physical operations, which the numerical experiments of \cref{fu:sec:guide} test one symmetry at a time. What the formulation does not change is the scale of the protection. It is the protecting gap of the bulk, the gap around zero in the singular values of the dynamical matrix. Where the dynamical matrix is not normal, this gap can be much smaller than the distance of its bands from zero (\cref{fu:subsec:zerospace}).

A key take-home message is that, at least for quadratic \underline{Hermitian} 
systems of Fermions or Bosons, and as far as bulk-boundary correspondences go, 
a band topological invariant alone grants no certifiable protection or robustness 
of topologically mandated boundary modes. For Fermions the exception is class D, whose boundary modes need no protecting symmetry (Table~\ref{tab:many_body_AZ}). For Bosons this holds at zero frequency and in the physical dimensions. The exceptions, away from zero frequency and in four dimensions, are recorded in \cref{fu:subsec:symplectic,fu:subsec:alld}. Beyond such cases, pure topological protection is, if it
exists at all, most likely a property of strongly interacting systems like
the fractional quantum Hall effects~\cite{1999Stormer, 2017Wen}. For weakly-interacting systems, 
dynamically stable or not, one must ground the topological
analysis on symmetry conditions, and then the classifying symmetries control 
the separation of perturbations into relevant and irrelevant. Hence, it
is important to know that the symmetries can be chosen to be symmetry operations
of the many-particle Fock space. This is 
particularly important because models with topological band structures are easy to come 
by~\cite{2016Bansil} but, without a protection mechanism, need not be robust in any 
useful way.   

In a companion forthcoming paper, partially already available as a preprint~\cite{gardin2026manybodysymmetryprotectedzeroboundary}, 
we will propose and investigate a new class of Bosonic quantum meta-materials 
on the foundation of cavity magnonics \cite{ZARERAMESHTI20221}. 
These synthetic photo-magnonic crystals happen to provide a very high degree of design control on the effective Hamiltonians they realize to high accuracy. 
Hence, it will be feasible to test the theory of this paper in considerable experimental detail on this platform. 

Let us conclude with some topics for future research. For starters,
we have zoomed in on a very minimal set of Bosonic many-body 
symmetries. Are there additional on-site, non-spatial,
many-body symmetries, that one should consider? 
If yes, on what physical grounds? And, would they enrich the 
topological picture of this paper further? Proposition~\ref{apx:other} gives a first answer. For a single mode the one remaining kind of on-site operation adds no type, whereas an internal symmetry of a doublet of modes brings in a quaternionic structure, whose bulk-boundary correspondence, if there is one, is open. Allowing next for point
crystal symmetries in the spirit of Ref.~\cite{annurev:/content/journals/10.1146/annurev-conmatphys-031214-014501}, the key questions seem to be whether
they have any interesting consequences for the symplectic class or 
some unexpected interplay with the 
squeezing symmetry operations in the classes with this symmetry. 
In addition, since Bosons 
can and do carry electrical charge in a fair number of physical contexts, 
another very interesting direction for investigation would be to extend 
the many-body framework to explicitly include magnetic translations in
the classes that break time reversal. 
For Fermions~\cite{2016Prodan}, this topic is tightly intertwined with the 
investigation of disorder but we suspect the two problems will become more
independent for Bosons even at a technical level. 

We close with two questions about the symplectic class $\{I_B\}$ and the squeezing class $\{{\cal S}\}$, and with what this paper can say about each. Does the symplectic class support a bulk-boundary correspondence? At zero frequency it does not for $d\leq3$: no boundary zero mode is protected in one dimension or for a boundary of finite size (Lemma~\ref{apx:noindex}), and in $d=2,3$ every boundary can be gapped once all symmetries are given up (\cref{fu:subsec:symplectic}). 
In $d=4$, where the class has a strong invariant, it does: whenever the invariant does not vanish there are boundary zero modes that no quadratic perturbation removes (Proposition~\ref{fu:prop:alld}). What these modes are, beyond the fact that they exist, is open, and \cref{fu:subsec:alld} records what we know beyond three dimensions. Does the squeezing class support a correspondence beyond one dimension? It has no strong invariant for $d=2,3,4$ (\cref{fu:tab:strong}), but in every $d\geq2$ it supports flat bands of boundary zero modes, counted by the winding number along the direction normal to the boundary (Proposition~\ref{apx:Sflat}). When $N(\mathbf{k})$ has no real eigenvalue, the class carries a further invariant, the parity of Barnett's chain, which protects boundary quadratures that grow or decay without oscillating (\cref{fu:subsec:guide-barnett}); in two dimensions it shows at the invariant boundary momentum $k_y=0$ of \cref{fu:fig:ladder}(c), and what the invariants of that line gap, which are those of the type D~\cite{PhysRevX.9.041015}, protect at a boundary beyond one dimension is open.

\section*{Acknowledgments}
Emilio Cobanera thanks Abhijeet Alase for teaching him the many-body approach to the 
tenfold way and Mariam Ughrelidze and Vincent P. Flynn for many discussions on Bosonic physics. He also gratefully 
acknowledges the hospitality of Lorenza Viola and the Physics and Astronomy 
Department at Dartmouth  during his Fall 2025 sabbatical leave when this research 
was still ongoing.
He also acknowledges the support of the Center for Safe and Secure AI Robotics (CESSAIR) at SUNY Polytechnic Institute.
Giuseppe C. Tettamanzi acknowledges funding from Australia's Economic Accelerator Innovate Program scheme project number IV240100119. 
    Giuseppe C. Tettamanzi also acknowledges the generous support of the Office of Naval Research Global (ONRG) Prestigious Visiting Scientist Program that allowed him to visit SUNY Polytechnic Institute, Utica, and start the collaboration that has led to this publication.

\section*{Author contributions}AG and EC performed formal analysis and validation. AG created the software for data visualization, and performed the numerical simulations. All authors helped with conceptualization and writing the manuscript. GT and EC initiated the project and acquired funding.

\section*{Data availability}The Python code that generates the figures and checks the numbers quoted in this paper is available at \url{https://github.com/emiliocobanera/MBSP-BBB} and archived on Zenodo \cite{zenodo}.

\appendix

\begin{passage}
\section{Chiral constraints and Bosonic many-body symmetries}
\label{app:nombchiral}
\end{passage}

\begin{passage}
\subsection{No many-body symmetry induces a chiral constraint}
\label{app:nochiral}
\end{passage}

A chiral class, as the concept materializes for Fermions,
is a class of $N\times N$ single-particle Hamiltonians $K$ 
that satisfy a chiral constraint $cKc=-K$ with $c$ some fixed
matrix, the same for every member of the chiral class.  
There are a number of different physical considerations in different
subjects that boil down to a chiral constraint with the additional
structure
\begin{equation}
    \label{eq:matrixc}
    c=c^*=c^T=c^{-1}
\end{equation}
for the matrix $c$.
Here we will investigate chiral classes associated to some matrix that
meets all of these requirements already, possibly %
after some prior processing of the class of models under investigation. 
We call $c$ the chiral pseudo-symmetry of the chiral class because the chiral constraint
looks like $\{K, c\}=0$ rather than $[K, c]=0$. 
For Fermions, Pauli exclusion makes it possible to derive chiral pseudo-symmetry constraints
from many-body symmetry constraints. 
For Bosons, Bose-Einstein statistics makes the link impossible. 
The goal of this appendix is to anchor this claim to the mathematical description of Bosons. 
The claim concerns what a many-body symmetry can enforce. It says nothing against chiral constraints that hold for other reasons, such as a bipartite lattice whose couplings connect the two sublattices only: where they hold they have their usual consequences, and they come with their own set of harmless perturbations (\cref{subsec:bosonicSSH}). What the claim excludes is that this set consists of the perturbations invariant under some operation of Fock space.
We will use freely the notations introduced in \cref{subsec:formalism-qbh}.

Let us start with some motivation and context. Given a single-particle 
Hamiltonian $K$, there is no way to tell whether it is associated to a 
QBH or a quadratic Fermionic Hamiltonian just from its numerical entries. 
That crucial distinction is an additional piece of information. 
Starting from a chiral class of single-particle Hamiltonians (e.g., one borrowed
from Fermions), one can promote the chiral pseudo-symmetry to a 
pseudo-symmetry of a chiral class of Bosonic dynamical matrices as follows:
\begin{eqnarray}    
\begin{bmatrix} c & 0 \\ 0 & c\end{bmatrix} 
    G 
    \begin{bmatrix} c & 0 \\ 0 & c\end{bmatrix}=-G.
\end{eqnarray}
Out of this chiral class of Bosonic dynamical matrices, one recovers
the original class of chiral single-particle Hamiltonians by additionally
imposing the total particle number symmetry. We take this observation as 
our cue to investigate the full set of $2N\times 2N$ matrices $C$ such that 
$C=C^*=C^T=C^{-1}$ from the point of view of the Bosonic chiral classes they
define  by way of the constraint $CGC=-G$. 
\smallskip

\noindent
\textbf{Proposition}: \textit{
Let $C$ be some $2N\times 2N$ 
matrix such that $C=C^*=C^T=C^{-1}$. Suppose there exists some 
unitary or anti-unitary transformation ${\cal V}$ of the many-Boson
Fock space such that 
$$\{G\ |\ {\cal V}\widehat{G}{\cal V}^{-1}=\widehat{G}\}= \{G\ | \ CGC=-G\}.$$ 
Then, the associated class of single-particle Hamiltonians 
$$
\{K\}_C \equiv 
\{K\ | \ G=\begin{bmatrix} K & 0\\ 0 & -K^*\end{bmatrix} \ \& \ \ 
G=-CGC\}= \{K\ |\ {
\cal V}\widehat{G}{\cal V}^{-1}=\widehat{G}
\ \& \ \ [\widehat{G},{\cal N}]=0\}
$$ 
is \underline{not} a chiral class of Hermitian matrices.
}
\smallskip

\noindent
\textbf{Proof}: 
The set of matrices $C$ with the stated properties is the set
of chiral pseudo-symmetries, in the sense that one can use
any of them to characterize some (not necessarily interesting)
chiral class of Bosonic dynamical matrices. The strategy of the 
proof is to characterize fully two subsets of the set of 
chiral pseudo-symmetries. Each subset has one desirable quality and contains all $C$s with that quality. The proposition follows from the
fact that the two subsets happen to be disjoint and one additional 
observation. We will need this information: the block structure 
of a chiral pseudo-symmetry 
is $C=\begin{bmatrix}s_1 & d \\ d^T & s_2\end{bmatrix}$ 
with $s_1$, $s_2$
real 
symmetric matrices and $d$ a real matrix such that
\begin{align}
    \label{eq:stC}
    s_1^2+dd^T = 1_N, \quad
    s_2^2+d^Td = 1_N, \quad s_1d+ds_2 =0. 
\end{align}

Let us characterize first the subset of chiral pseudo-symmetries
$C$ that induce a chiral constraint on single-particle Hamiltonians. 
On setting $\Delta=0$, the chiral constraint $CGC=-G$ boils down to
\begin{align}
    \label{eq:ConK}
    s_1Ks_1-dK^*d^T = -K,\quad d^TKd-s_2K^*s_2 = K^*, \quad s_1Kd-dK^*s_2=0.
\end{align}
Considering the additional conditions on $s_1, s_2$ and $d$, we conclude
that a chiral $G$ is associated to a chiral $K$ if and
only if $d=0$. 
Not accidentally, since $\tau_3$ is the Bosonic
dynamical matrix of the total particle number operator, this is equivalent 
to requiring that $[C, \tau_3]=0$. 
Let us remark before moving on that, if $s_1\neq s_2$, then
they still define one and the same chiral constraint up
to some symmetry since $s_2=(s_2s_1^{-1})s_1$ and $[s_2s_1^{-1}, K]=0$
given what we know to be true about these matrices. 
In short, the $C$s that induce a chiral constraint on single-particle Hamiltonians
are the \underline{block-diagonal} chiral pseudo-symmetries,
$C=\begin{bmatrix} s_1 & 0\\ 0 & s_2\end{bmatrix}$.

The other subset of interest is that of matrices $C$ such that the chiral constraint $CGC=-G$ is 
induced by some many-body symmetry. 
Recalling \cref{subsec:formalism-qbh}, this connection to the many-body
level exists if and only if $C\tau_1$ is a Bosonic canonical transformation,
because then one can re-express the chiral constraint as the
symmetry constraint 
$$ (C\tau_1) G^* (C\tau_1)^{-1} = G.$$
A Bosonic canonical transformation $S$ is characterized by
two properties, 
$$\tau_1S^*\tau_1 = S,\quad S^\dagger \tau_3S=\tau_3,$$
as one can conclude for example from the relationship $S=e^{iQ}$ for some 
Bosonic dynamical matrix $Q$.
Let's see what this says about the Bosonic chiral
pseudo-symmetry $C$ by setting $S=C\tau_1$. First,
$$
\tau_1(C\tau_1)^*\tau_1=\tau_1C=C\tau_1.
$$
That is, $C$ must commute with $\tau_1$. Second,
$$
S^\dagger \tau_3 S = \tau_1C\tau_3C\tau_1=-C\tau_3C=\tau_3
$$
That is, $C$ must, in addition, anti-commute with $\tau_3$. It follows
that $s_1=s_2=0$ necessarily: the subset of $C$s associated
to some Bosonic canonical transformation is a set of  \underline{block off-diagonal}
matrices, $C=\begin{bmatrix} 0 & d\\ d &0\end{bmatrix}$. 

Comparing the outcomes of the two paragraphs above, we conclude
that a Bosonic 
many-body symmetry condition can induce a chiral constraint 
on Bosonic dynamical matrices but not on single-particle 
Hamiltonians. What is, then, the associated class of single-particle
Hamiltonians?
By virtue of the analysis of the previous paragraph and Eq.~\eqref{eq:ConK}, by imposing (in addition to the many-body chiral constraint) the conservation of total Boson number one 
obtains the class 
$$ \{K\}_C = \{K\ |\  dKd=K^*\}, \quad d=d^*=d^T=d^{-1},$$
of single-particle Hamiltonians. 
This class is, at least as a matter of how
it is characterized, an ordinary, not a chiral symmetry class.
To finish the proof, we must confirm that 
we have not overlooked
some characterization of this class $\{K\}_C$ in terms of 
some chiral pseudo-symmetry that is somehow hidden from our analysis. 
The general spectral characteristic of a 
chiral class of Hermitian matrices is that the eigenvalues
of any and every member of the class are symmetrically distributed 
around zero. Contrary to this, it is immediate to find members of $\{K\}_C$ 
that violate this condition. Consider for example 
$K\equiv I_N+\omega_0 d$ with $\omega_0$ real. A matrix whose eigenvalues are symmetrically distributed around zero has zero trace, and ${\rm tr}\,K=N+\omega_0\,{\rm tr}\,d$ vanishes for at most one value of $\omega_0$; every other value, $\omega_0=0$ included, gives a member of $\{K\}_C$ that violates the condition.
\hfill $\Box$

\begin{passage}
\subsection{Normal forms of the dynamical matrix}
\label{app:quadrature}
\end{passage}

\begin{passage}
The proposition above says what a many-body symmetry cannot enforce. This subsection collects what the classifying symmetries do enforce on the dynamical matrix: the normal form of $G$ in each class, the step that counts its zero modes, what that count leaves undecided, and which reversals of a Hamiltonian are symmetries. We work with creation and annihilation operators throughout. The translation to quadratures is given at the end of the subsection.

\textit{The classifying symmetries.}--- Let ${\cal H}$ be the QBH of \cref{eq:tracefulQBH}, with $S_1=\Im(\Delta)$, $S_2=\Re(\Delta)$, $S_3=\Re(K)$ and $A=\Im(K)$, so that $G=\beta_1\otimes S_1+\beta_2\otimes S_2+\beta_3\otimes S_3+i1_2\otimes A$ (\cref{eq:gen_bdm}). The generators ${\cal S}_1$, ${\cal S}_2$ and ${\cal N}$ are QBHs with the dynamical matrices $\beta_1$, $\beta_2$ and $\beta_3$ of \cref{eq:betas}, two QBHs commute if and only if their dynamical matrices do (\cref{subsec:formalism-qbh}), and time reversal replaces $K$ and $\Delta$ by their complex conjugates. Hence
\begin{align}
\label{apx:symT}
[{\cal T},{\cal H}]=0 \quad&\Longleftrightarrow\quad G^*=G
\quad\Longleftrightarrow\quad S_1=A=0,\\
\label{apx:symS1}
[{\cal S}_1,{\cal H}]=0 \quad&\Longleftrightarrow\quad [G,\beta_1]=0
\quad\Longleftrightarrow\quad S_2=S_3=0,\\
\label{apx:symS2}
[{\cal S}_2,{\cal H}]=0 \quad&\Longleftrightarrow\quad [G,\beta_2]=0
\quad\Longleftrightarrow\quad S_1=S_3=0,\\
\label{apx:symN}
[{\cal N},{\cal H}]=0 \quad&\Longleftrightarrow\quad [G,\beta_3]=0
\quad\Longleftrightarrow\quad S_1=S_2=0 .
\end{align}
The last three can be read off from \cref{eq:gen_bdm}, because the $\beta_a$ anticommute with each other: commuting with one of them removes the two terms along the other two. Particle number and squeezing are thus on the same footing. Each is a commutation constraint on $G$, and each splits $G$ into blocks. Time reversal has no generator and is a reality condition; by \cref{eq:Gstructure} it can also be written $\tau_1G\tau_1=-G$. It follows at once that ${\cal T}$ and ${\cal S}_1$ together force $G=0$. For a general squeezing direction ${\cal S}=\cos(\theta){\cal S}_1+\sin(\theta){\cal S}_2$ one first multiplies all the $a_j$ by a common phase, which brings the constraint to the form of \cref{apx:symS1}. In the remaining appendices we take ${\cal S}={\cal S}_1$.

\textit{The blocks.}--- The blocks appear in the basis of eigenvectors of $\tau_1$, and it is here that the quadratures enter. Let $E\equiv(\tau_1+\tau_3)/\sqrt2=E^T=E^{-1}$, so that $E\tau_1E=\tau_3$. Then $\Phi^\dagger E=\begin{bmatrix}x_1&\dots&x_N&-ip_1&\dots&-ip_N\end{bmatrix}$ with
\begin{equation}
x_j=\frac{a_j+a_j^\dagger}{\sqrt2},\qquad p_j=\frac{a_j-a_j^\dagger}{i\sqrt2},
\end{equation}
the Hermitian operators that the squeezing ${\cal S}_1$ rescales by $e^{s}$ and $e^{-s}$. In this basis
\begin{equation}
\label{apx:EGE}
EGE=\begin{bmatrix} iN & V\\ M & -iN^T\end{bmatrix},\qquad N\equiv A-S_1,\quad V\equiv S_3+S_2,\quad M\equiv S_3-S_2,
\end{equation}
with $N$ an arbitrary real matrix and $V$, $M$ arbitrary real symmetric ones. Squeezing removes the off-diagonal blocks, which is \cref{eq:aux_b1}, and time reversal the diagonal ones. On a lattice, $E$, the $\tau_a$ and the $\beta_a$ act on-site and identically on every site.

\begin{table*}[t]
\centering
\footnotesize
\setlength{\tabcolsep}{3pt}
\renewcommand{\arraystretch}{1.25}
\resizebox{\linewidth}{!}{%
\begin{tabular}{|c|c|c|c|c|c|c|}
\hline
Class & Constraints on $G$ & Normal form & Block & Structure & $\dim\ker G$ & Dynamical\\
      &                    &             &       & of the block & & stability\\
\hline\hline
$\{I_B\}$ & none &
$G=H\tau_3$ & $H$ & Hermitian, $\tau_1H^*\tau_1=H$ & $\dim\ker H$ & mixed\\
\hline
$\{{\cal T}\}$ & $G^*=G$ &
$EGE=\begin{bmatrix} 0 & V\\ M& 0\end{bmatrix}$ & $V$, $M$ & two real symmetric
& $\dim\ker V+\dim\ker M$ & mixed\\
\hline
$\{{\cal N}\}$ & $[G,\beta_3]=0$ &
$G=\begin{bmatrix} K & 0\\ 0& -K^*\end{bmatrix}$ & $K=S_3+iA$ & Hermitian & $2\dim\ker K$ & yes\\
\hline
$\{{\cal S}\}$ & $[G,\beta_1]=0$ &
$EGE=i\begin{bmatrix} N & 0\\ 0& -N^T\end{bmatrix}$ & $N=A-S_1$ & real
& $\dim\ker N+\dim\ker N^T$ & mixed\\
\hline
$\{{\cal T},{\cal N}\}$ & $G^*=G$, $[G,\beta_3]=0$ &
$G=\beta_3\otimes S_3$ & $S_3$ & real symmetric & $2\dim\ker S_3$ & yes\\
\hline
$\{{\cal T},{\cal S}_2\}$ & $G^*=G$, $[G,\beta_2]=0$ &
$G=\beta_2\otimes S_2$ & $S_2$ & real symmetric & $2\dim\ker S_2$ & no\\
\hline
$\{{\cal N},{\cal S}\}$ & $[G,\beta_1]=[G,\beta_3]=0$ &
$G=i1_2\otimes A$ & $A$ & real antisymmetric & $2\dim\ker A$ & yes\\
\hline
\end{tabular}}
\caption{Normal forms of the dynamical matrix in the seven many-body symmetry classes, for the standard presentation of the classifying symmetries with ${\cal S}={\cal S}_1$; $E$ is the change to the eigenvectors of $\tau_1$, \cref{apx:EGE}. The block is the operator to which an index theorem is applied. Its kernel determines the kernel of $G$, and its invertibility in the bulk is the gap condition. Only in the class $\{I_B\}$, where no symmetry splits $G$, is the block the Hermitian matrix $H=G\tau_3$ and not a block of $G$ itself. The last column says whether the members of the class are dynamically stable: all of them (yes: with particle number conserved, $G$ is Hermitian), none of them other than ${\cal H}=0$ (no: the normal frequencies are $\pm i$ times the eigenvalues of $S_2$), or some of them (mixed).}
\label{apx:tab}
\end{table*}

\result{Proposition}{\leanfull{} (normal forms)}\label{apx:reduction}
\textit{Let ${\cal H}$ be a QBH on a finite or infinite lattice, with or without translation invariance, with dynamical matrix $G$ and Hermitian matrix $H=G\tau_3$. Then:
\begin{enumerate}[label=(\roman*)]
    \item $\ker G=\tau_3\ker H$, and the singular values of $G$ are the absolute values of the eigenvalues of $H$. In particular, $G$ has a bounded inverse if and only if $H$ has a spectral gap at zero, and $\|G^{-1}\|=\|H^{-1}\|$.
    \item ${\cal H}$ belongs to one of the many-body symmetry classes if and only if $G$ satisfies the constraints listed in Table~\ref{apx:tab}, and the QBHs in each class are in one-to-one, linear, locality-preserving correspondence with the blocks listed there.
    \item For every real $\omega$, $G-\omega=(H-\omega\tau_3)\tau_3$, where $H-\omega\tau_3$ is Hermitian, and $\ker(G-\omega)=\tau_3\ker(H-\omega\tau_3)$.
\end{enumerate}
}
\smallskip

\noindent\textbf{Proof}: Items (i) and (iii) hold because $\tau_3$ is unitary and Hermitian, so that $GG^\dagger=H^2$. Item (ii) follows from \cref{apx:symT,apx:symS1,apx:symS2,apx:symN} applied to \cref{eq:gen_bdm,apx:EGE}. \hfill $\Box$
\smallskip

Item (i) is the one step at which a Hermitian matrix stands in for the dynamical matrix, and it is needed in full only for the class $\{I_B\}$; in the other classes the blocks of $G$ are at hand. It gives the kernel of $G$ and the gap, and nothing else. The spectrum of $G$, dynamical stability, exceptional points and the non-Hermitian skin effect are not properties of $H$, and neither is the structure of $G$ at zero frequency beyond its kernel. The latter is the subject of the first of two remarks that are used below.

\textit{(a) Conserved quadratures and the zero invariant subspace.} By \cref{eq:Heisenberg}, $\frac{d}{dt}(\Phi^\dagger v)=i\,\Phi^\dagger Gv$ for a vector $v$ (we set $\hbar=1$ in the appendices), so that $\Phi^\dagger v$ is conserved if and only if $Gv=0$. The operator $\Phi^\dagger v$ is Hermitian if and only if $\tau_1v^*=v$, and we then call it a quadrature. Since $\tau_1G^*\tau_1=-G$, the kernel of $G$ has a basis of such vectors, and $\dim\ker G$ counts linearly independent conserved quadratures. Two quadratures commute to a number,
\begin{equation}
\label{apx:form}
[\Phi^\dagger v,\Phi^\dagger w]=v^\dagger\tau_3w\;I_B ,
\end{equation}
and two conserved ones that do not commute make up one Boson of zero frequency. Whether the conserved quadratures pair up in this way is not decided by their number. For a finite system, the form $v^\dagger\tau_3w$ is non-degenerate on $\ker G$ if and only if $G$ has no Jordan block at zero: by $\tau_3G^\dagger\tau_3=G$ the range of $G$ is the orthogonal complement of $\ker G$ with respect to this form, and a Jordan block at zero is a non-zero vector that lies in both. If the form is non-degenerate, the zero invariant subspace of $G$ is its kernel and the conserved quadratures make up $\frac12\dim\ker G$ Bosons. If it is degenerate, the zero invariant subspace is larger than the kernel: some conserved quadrature has no conserved partner, and a partner grows linearly in time, as $x$ does for the free particle ${\cal H}=p^2/2$. Neither $H$ nor an index tells the two cases apart, and the classes differ in this respect. With particle number conserved, and in the class $\{{\cal T},{\cal S}_2\}$, $G$ is a normal matrix and the conserved quadratures pair up. In the class $\{{\cal S}\}$ the form pairs the $x_j$ with the $p_j$ only, so that conserved quadratures of the same type commute (remark (b)); those that an index protects on a half-space are of one type (Proposition~\ref{apx:S1d}): they commute with each other, and none of them has a protected partner. In the classes $\{I_B\}$ and $\{{\cal T}\}$ both cases occur.

\textit{(b) The squeezing class.} In the class $\{{\cal S}\}$, \cref{apx:EGE} is $EGE=i\,{\rm diag}(N,-N^T)$, with the first block acting on the $x_j$ and the second on the $p_j$. Explicitly, ${\cal H}=-\frac12\sum_{ij}N_{ij}(x_ip_j+p_jx_i)$, and the equations of motion are the two decoupled first-order flows $\dot x=-N^Tx$ and $\dot p=Np$. A real vector $c\in\ker N$ gives the conserved quadrature $c^Tx$, and a real vector $c\in\ker N^T$ gives the conserved quadrature $c^Tp$, with $[c^Tx,c'^Tp]=i\,c^Tc'\,I_B$. Moreover, ${\cal H}+E\,{\cal S}_1$ is in the class for every real $E$ and has block $N-E$. Finally, $\tau_1H\tau_1=-H$ in this class, so that $H$ has as many negative as positive eigenvalues, and no QBH in the classes $\{{\cal S}\}$ and $\{{\cal N},{\cal S}\}$ is thermodynamically stable.

\textit{(c) Normality.} Since $GG^\dagger=H^2$ and $G^\dagger G=\tau_3H^2\tau_3$, the dynamical matrix is normal if and only if $H^2$ commutes with $\tau_3$, that is, if and only if
\begin{equation}
\label{apx:normal}
K\Delta+\Delta K^*=0 .
\end{equation}
This holds for every member of four classes: where particle number is conserved, $\Delta=0$ and $G={\rm diag}(K,-K^*)$ is Hermitian (classes $\{{\cal N}\}$, $\{{\cal N},{\cal S}\}$, $\{{\cal T},{\cal N}\}$), and in $\{{\cal T},{\cal S}_2\}$, where $K=0$ and $G=\beta_2\otimes S_2$ is anti-Hermitian. It fails for a generic member of each of the other three. In $\{{\cal S}\}$ the condition reads $[A,S_1]=0$, which says that the block $N$ is normal; in $\{{\cal T}\}$ it reads $K\Delta+\Delta K=0$ for the real symmetric matrices $K$ and $\Delta$.

\textit{Other on-site operations.}--- The classifying symmetries of this paper are time reversal, particle number and squeezing. We record here what two further kinds of on-site operation would add: the one kind of quadratic generator of a single mode that is neither a particle number nor a squeezing, and an internal symmetry that acts on several modes of a unit cell. The first adds no type. The second can, and it shows that a quaternionic structure does not require half-integer spin.
\smallskip

\result{Proposition}{\leanpart{} (other on-site operations)}\label{apx:other}
\textit{Let ${\cal H}$ be a QBH with dynamical matrix $G$ as in \cref{eq:gen_bdm}.
\begin{enumerate}[label=(\roman*)]
    \item A Hermitian quadratic form of one mode has the dynamical matrix $g=a\beta_1+b\beta_2+c\beta_3$ with $a$, $b$, $c$ real, and $g^2=c^2-a^2-b^2$. Up to a Bogoliubov transformation of the mode and a real factor, $g$ is $\beta_3$ if $g^2>0$, $\beta_1$ if $g^2<0$, and $\beta_2+\beta_3$ if $g^2=0$ and $g\neq0$: a time-like, a space-like or a light-like element of the Lorentz algebra of \cref{eq:comms}. Summed over the modes, the first two are ${\cal N}$ and ${\cal S}_1$. The third is ${\cal N}+{\cal S}_2=\sum_jx_j^2$, which generates a shear of the phase plane of each mode. ${\cal H}$ commutes with it if and only if $S_1=0$ and $S_2=S_3$. In that case $EGE$ is block triangular with both diagonal blocks equal to $iA$, so that $|\det G|=(\det A)^2$ and the gap condition does not involve $S_3$; the QBHs obtained by replacing $S_2=S_3$ with $sS_3$, $0\leq s\leq1$, form a path in the same class along which the gap stays open and which ends in the normal form of the class $\{{\cal N},{\cal S}\}$. If ${\cal H}$ commutes in addition with ${\cal N}$ or with ${\cal S}_1$, then $S_3=0$ and ${\cal H}$ is in the class $\{{\cal N},{\cal S}\}$; if it commutes in addition with ${\cal T}$, then $A=0$ and $G$ is not invertible.
    \item Let the modes come in $N$ doublets, $a_j=(a_{j\uparrow},a_{j\downarrow})^T$, and let ${\cal L}_\alpha=\frac12\sum_j a_j^\dagger\sigma_\alpha a_j$, $\alpha=1,2,3$, with $\sigma_\alpha$ the Pauli matrices, be the generators of the internal $SU(2)$ that rotates each doublet. Their dynamical matrices are $\ell_\alpha/2$ with $\ell_\alpha={\rm diag}(I_N\otimes\sigma_\alpha,\,-I_N\otimes\sigma_\alpha^*)$. The matrices $e_\alpha\equiv-i\ell_\alpha$ satisfy $e_\alpha^2=-1$, $e_\alpha e_\beta=-e_\beta e_\alpha$ for $\alpha\neq\beta$, $e_1e_2=e_3$ and $\tau_1e_\alpha^*\tau_1=e_\alpha$, and ${\cal H}$ commutes with the three ${\cal L}_\alpha$ if and only if $[G,e_\alpha]=0$ for $\alpha=1,2,3$. The $e_\alpha$ make the real vector space of the quadratures, of dimension $4N$, a quaternionic vector space of dimension $N$, and the condition says that the flow matrix $-iG$ is quaternion-linear and that $H=G\tau_3$ is a quaternionic Hermitian matrix of order $N$~\cite{Rodman2014}. Particle number need not be conserved. If it is, then ${\cal H}=\sum_{ij}K_{ij}(a_{i\uparrow}^\dagger a_{j\uparrow}+a_{i\downarrow}^\dagger a_{j\downarrow})$ with $K$ Hermitian of order $N$.
\end{enumerate}
}
\smallskip

\noindent\textbf{Proof}: (i) The $\beta_a$ anticommute, with $\beta_1^2=\beta_2^2=-1$ and $\beta_3^2=1$, which gives $g^2$. A Bogoliubov transformation of the mode acts as $g\mapsto sgs^{-1}$ and preserves $g^2$. On the coefficients $(a,b,c)$ these transformations act as the proper orthochronous Lorentz group in $2+1$ dimensions, which is transitive on each sheet of the hyperboloids $c^2-a^2-b^2>0$, on the hyperboloids $c^2-a^2-b^2<0$, and on each half of the light cone; this gives the three normal forms up to a real factor. Next, by \cref{eq:gen_bdm},
\begin{equation}
[G,\beta_2+\beta_3]=-2i\,(\beta_2+\beta_3)\otimes S_1+2i\,\beta_1\otimes(S_2-S_3),
\end{equation}
which vanishes if and only if $S_1=0$ and $S_2=S_3$. Then \cref{apx:EGE} reads $EGE=\begin{bmatrix} iA&2S_3\\ 0&iA\end{bmatrix}$ and $\det G=(\det iA)^2$. For a translation-invariant QBH the same holds at each momentum, with $A(\mathbf{k})^\dagger=-A(\mathbf{k})$ in both diagonal blocks. In both cases $S_3$ does not enter, which gives the path; its end point, $G=i1_2\otimes A$, is the normal form of $\{{\cal N},{\cal S}\}$ in \cref{apx:tab}. The last statements follow from \cref{apx:symN,apx:symS1,apx:symT}: the first two conditions give $S_2=0$ and $S_2=S_3=0$ respectively, hence $S_3=0$ because $S_2=S_3$, and the third gives $A=0$.

(ii) The ${\cal L}_\alpha$ conserve particle number, so their dynamical matrices are block diagonal, with blocks $m_\alpha=\frac12\,I_N\otimes\sigma_\alpha$ and $-m_\alpha^*$. The matrices $-\sigma_\alpha^*$ obey the same multiplication rules as the $\sigma_\alpha$. Hence the $e_\alpha$ multiply as the matrices $-i\sigma_\alpha$ do, and these are the relations of the quaternion units. The $e_\alpha$ commute with $\tau_3$, and $\tau_1e_\alpha^*\tau_1=e_\alpha$ says that they map quadratures to quadratures. Two QBHs commute if and only if their dynamical matrices do, so ${\cal H}$ commutes with ${\cal L}_\alpha$ if and only if $[G,e_\alpha]=0$, and then $[H,e_\alpha]=0$ as well. On the real vector space of the vectors with $\tau_1v^*=v$ the Hermitian matrix $H$ acts as a real symmetric one, because $\tau_1H^*\tau_1=H$, and a real symmetric matrix that commutes with the three $e_\alpha$ is, by definition, the real form of a quaternionic Hermitian matrix. If ${\cal H}$ conserves particle number as well, then $G={\rm diag}(K',-K'^*)$ with $K'$ a Hermitian matrix that commutes with the three $I_N\otimes\sigma_\alpha$, that is, $K'=K\otimes I_2$. \hfill$\Box$
\smallskip

Part (i) concerns the on-site operations that are defined for a single mode, and therefore on any lattice, with no reference to its geometry or to the number of modes per site. Of these, the classifying symmetries of this paper leave out one kind of generator only, and that one leads to no new type: a gapped QBH that commutes with ${\cal N}+{\cal S}_2$ can be deformed into a member of the class $\{{\cal N},{\cal S}\}$, and two of them can be deformed into each other, without closing the gap and without ceasing to commute with ${\cal N}+{\cal S}_2$, exactly when their end points can be within $\{{\cal N},{\cal S}\}$. Its invariants are those of the type D in \cref{fu:tab:strong}.

Part (ii) concerns operations that act on several modes of a cell, and these can lead to further types. Gapped quaternionic Hermitian matrices are the type AII of the tenfold way (Table~\ref{tab:many_body_AZ}), which for Fermions requires a time reversal that squares to minus one. Here time reversal is untouched and squares to one; the quaternionic structure comes from the doublet. A related construction is known for magnons and photons as pseudo-time-reversal symmetry: time reversal followed by a suitable unitary operation on an internal doublet, $i\sigma_2$ in the simplest case, is an antiunitary operation that squares to $-1$ on the modes~\cite{KondoAkagiKatsura2019}, and for photonic crystals such an operation has been built from time reversal and a crystal symmetry~\cite{WuHu2015}. It is a single operation and not a group, but like part (ii) it presupposes a doublet of modes in each cell, and with particle number conserved it makes $K$ quaternionic Hermitian. Ref.~\cite{KondoAkagiKatsura2019} uses it to define a $\mathds{Z}_2$ index for the bands of magnon spin Hall systems, in analogy with the Fermionic type AII, and finds helical edge states in the gaps between bands where the index is non-trivial. Whether the invariants of the type AII, a gray row of \cref{fu:tab:strong}, are accompanied by a bulk-boundary correspondence at zero frequency in the setting of part (ii) we have not examined. An internal symmetry of this kind is a property of a particular platform and not of Bosons as such, and for this reason it is not among the classifying symmetries of this paper.

\textit{Reversal and invariance.}--- The proposition at the head of this appendix says that no many-body symmetry induces a chiral constraint on the single-particle Hamiltonian. Its proof finds on the way that a constraint of the same form on the dynamical matrix, $CGC=-G$, is a many-body symmetry for some matrices $C$ and not for others. What tells the two kinds apart is best stated for operators of Fock space.

A Gaussian operation is a unitary or antiunitary operator ${\cal V}$ of Fock space that maps quadratures to quadratures: ${\cal V}(\Phi^\dagger v){\cal V}^{-1}=\Phi^\dagger Mv$ for all $v$ with $\tau_1v^*=v$, with a matrix $M$ that satisfies $\tau_1M^*\tau_1=M$. By \cref{apx:form} the commutation relations require $M^\dagger\tau_3M=\tau_3$ if ${\cal V}$ is unitary and $M^\dagger\tau_3M=-\tau_3$ if it is antiunitary, because an antiunitary operation changes the sign of the imaginary number $v^\dagger\tau_3w$. The Hermitian matrix of ${\cal V}{\cal H}{\cal V}^{-1}$ is $MHM^\dagger$, and its dynamical matrix is therefore $MGM^{-1}$ in the first case and $-MGM^{-1}$ in the second. For time reversal, $M=\tau_1$. A symmetry leaves the Hamiltonian invariant. A chiral constraint, as Fermions know it, says something else: that an operation reverses it,
\begin{equation}
\label{apx:reversal}
{\cal V}{\cal H}{\cal V}^{-1}=-{\cal H} .
\end{equation}
Whether a chiral constraint is a many-body symmetry is therefore the question whether the statement that some operation reverses ${\cal H}$ can be restated as the invariance of ${\cal H}$ under another operation.

For Fermions it always can, by way of the exchange of creation and annihilation operators (Table~\ref{tab:many_body_AZ}). The antiunitary operator ${\cal X}$ with ${\cal X}c_j{\cal X}^{-1}=c_j^\dagger$ for every mode commutes with the Majorana operators $c_j+c_j^\dagger$ and $-i(c_j-c_j^\dagger)$. Collected in an array $\gamma$, these bring a quadratic Fermionic Hamiltonian to the form $\frac{i}{4}\gamma^TA\gamma$ with $A$ real and antisymmetric, up to an additive constant, and so ${\cal X}$ reverses every one of them, because of the factor $i$. A quadratic Fermionic Hamiltonian is then reversed by an operation ${\cal V}$ that acts linearly on the modes if and only if it is invariant under ${\cal X}{\cal V}$. The sublattice symmetry of the tenfold way is of this kind: the unitary operation that changes the sign of the modes of one sublattice reverses a Hamiltonian that couples the two sublattices only, and its product with ${\cal X}$ is a many-body symmetry of that Hamiltonian.

For Bosons there is no operator ${\cal X}$. An exchange of $a_j$ and $a_j^\dagger$ turns $[a_j,a_j^\dagger]=1$ into $[a_j^\dagger,a_j]=1$, whether it is unitary or antiunitary; put differently, an antiunitary exchange would commute with every $x_j$ and $p_j$, against $[x_j,p_j]=i$. The imaginary unit, which for Fermions sits in the Hamiltonian, sits for Bosons in the commutation relations: an antiunitary operation reverses the form of \cref{apx:form} and not $H$. More generally, no unitary or antiunitary operator of Fock space, Gaussian or not, reverses every QBH, since the spectrum of ${\cal N}$ is bounded below and not above. This is the argument that makes time reversal an antiunitary operation~\cite{Weinberg1995}. For Fermions the spectrum of the number operator is bounded on both sides, and ${\cal X}$ exchanges the empty state with the filled one.

The proposition that follows says what holds for Bosons without ${\cal X}$. A reversal by an antiunitary operation can be restated as a symmetry, and the symmetry is a squeezing. A reversal by a unitary operation cannot.
\smallskip

\result{Proposition}{\leanpart{} (reversal and invariance)}\label{apx:chiral}
\textit{Let $C$ be a matrix of order $2N$ with $C=C^\dagger=C^{-1}$, $\tau_1C^*\tau_1=C$ and $C\neq\pm1$.
\begin{enumerate}[label=(\roman*)]
    \item If $C\tau_3C=\epsilon_\tau\tau_3$ and $CGC=\epsilon_GG$ with signs $\epsilon_\tau,\epsilon_G=\pm1$, then $C$ is the matrix of a Gaussian operation ${\cal V}_C$, unitary for $\epsilon_\tau=+1$ and antiunitary for $\epsilon_\tau=-1$, and ${\cal V}_C{\cal H}{\cal V}_C^{-1}=\epsilon_\tau\epsilon_G\,{\cal H}$: the sign for the Hamiltonian is the product of the other two. Three of the four cases are many-body symmetry conditions:
    \begin{center}
    \renewcommand{\arraystretch}{1.15}
    \begin{tabular}{|c|c||c|c||l|}
    \hline
    \rule{0pt}{2.7ex}${\cal V}_C$ & ${\cal V}_C{\cal H}{\cal V}_C^{-1}$ & $C\tau_3C$ & $CGC$ & Many-body symmetry\\
    \hline\hline
    unitary & $+{\cal H}$ & $+\tau_3$ & $+G$ & unitary symmetry\\
    \hline
    antiunitary & $+{\cal H}$ & $-\tau_3$ & $-G$ & time reversal\\
    \hline
    antiunitary & $-{\cal H}$ & $-\tau_3$ & $+G$ & squeezing, generated by $\widehat{iC}$\\
    \hline
    unitary & $-{\cal H}$ & $+\tau_3$ & $-G$ & none\\
    \hline
    \end{tabular}
    \end{center}
    The first two columns refer to operators of Fock space, the next two to matrices.
    \item The set of the QBHs that ${\cal V}_C$ reverses is the set of the QBHs invariant under some group of Gaussian operations if and only if ${\cal V}_C$ is antiunitary, that is, $C\tau_3=-\tau_3C$. The group is then the squeezing group of the third line of the table. In particular, the fourth line is not a many-body symmetry class: the QBHs that an antiunitary operation ${\cal V}_C$ reverses are those that a squeezing group leaves invariant, and the QBHs that a unitary operation ${\cal V}_C$ reverses are not the invariants of any group of Gaussian operations.
\end{enumerate}
}
\smallskip

\noindent\textbf{Proof}: (i) The matrix $C$ is unitary with $\tau_1C^*\tau_1=C$ and $C^\dagger\tau_3C=\epsilon_\tau\tau_3$, so it is the matrix $M$ of a Gaussian operation, unitary or antiunitary according to the sign. In the second case $C\tau_1$ is a Bogoliubov matrix and ${\cal V}_C$ is time reversal followed by a unitary Gaussian operation, as in the proof at the head of this appendix. The dynamical matrix of ${\cal V}_C{\cal H}{\cal V}_C^{-1}$ is $\epsilon_\tau CGC=\epsilon_\tau\epsilon_GG$; \cref{apx:symT} is the second line for $C=\tau_1$. In the third case $iC$ satisfies the two identities of \cref{eq:Gstructure}, $\tau_1(iC)^*\tau_1=-iC$ and $\tau_3(iC)^\dagger\tau_3=iC$, so it is the dynamical matrix of a QBH, $\widehat{iC}$, and this QBH commutes with ${\cal H}$ if and only if $[G,C]=0$; \cref{apx:symS1,apx:symS2} are the cases $C=\tau_1$ and $C=\tau_2$. Since $(iC)^2=-1$, the group that $\widehat{iC}$ generates acts on the quadratures by the matrices $e^{sC}$, $s\in\mathds{R}$, and is not compact.

(ii) The third case of (i) proves one direction. For the other, note that ${\cal V}_C$ reverses ${\cal H}$ if and only if $CHC=-H$, and consider the real vector space ${\cal P}$ of the vectors with $\tau_1v^*=v$, of dimension $2N$, with the inner product $v^\dagger w$, which is real there. On ${\cal P}$ the Hermitian matrices $H$ of the QBHs are the symmetric maps, $C$ is a symmetric involution, the matrices $M$ of the Gaussian operations are invertible maps, and $M^\dagger$ is the transpose of $M$. Let ${\cal L}$ be the set of the symmetric maps that anticommute with $C$, and suppose that ${\cal L}$ is the set of the $H$ invariant under a group of Gaussian operations. Every $M$ of the group satisfies $MHM^\dagger=H$ for all $H\in{\cal L}$. We claim that $M=\pm e^{sC}$ for some real $s$. In an orthonormal basis of ${\cal P}$ made of eigenvectors of $C$, with eigenvalues $+1$ and $-1$ in this order, ${\cal L}$ consists of the matrices $\begin{bmatrix} 0&B\\ B^T&0\end{bmatrix}$ with $B$ an arbitrary real matrix of $p$ rows and $q$ columns, $p+q=2N$. Write $M=\begin{bmatrix} M_1&M_2\\ M_3&M_4\end{bmatrix}$. The diagonal blocks of $MHM^T=H$ say that $M_1BM_2^T$ and $M_3BM_4^T$ are antisymmetric for every $B$. For $B=uv^T$ of rank one the first is $(M_1u)(M_2v)^T$, and a matrix of rank one is not antisymmetric, so $M_1u=0$ or $M_2v=0$ for all $u$ and $v$: one of $M_1$, $M_2$ vanishes, and likewise one of $M_3$, $M_4$. Since $M$ is invertible, either $M_2=M_3=0$ or $M_1=M_4=0$. In the first case the off-diagonal block gives $M_1BM_4^T=B$ for all $B$, hence $M_1=\alpha$ and $M_4=\alpha^{-1}$ for a real number $\alpha\neq0$, which is $M=\pm e^{sC}$ with $e^s=|\alpha|$. In the second case it gives $M_2B^TM_3^T=B$ for all square $B$, which is impossible for $p=q\geq2$. Now $M=\pm1$ leaves every QBH invariant, so the group contains $e^{sC}$ with $s\neq0$, and $e^{sC}\tau_3e^{sC}=\pm\tau_3$. (For $N=1$ the second case does occur. A group made of $\pm1$ and of one such matrix and its negative leaves more than ${\cal L}$ invariant, and the product of two such matrices that are not equal up to sign is $\pm e^{sC}$ with $s\neq0$, so the conclusion is the same.) Split $\tau_3=t_++t_-$ with $Ct_\pm C=\pm t_\pm$. Then
\begin{equation}
e^{sC}\tau_3e^{sC}=\big(\cosh2s+C\sinh2s\big)t_++t_-=\pm(t_++t_-).
\end{equation}
The part that commutes with $C$ gives $(\cosh2s\mp1+C\sinh2s)t_+=0$, and the matrix in brackets is invertible for $s\neq0$, its eigenvalues being $e^{\pm2s}\mp1$. Hence $t_+=0$, that is, $C\tau_3=-\tau_3C$. \hfill$\Box$
\smallskip

Three remarks put the proposition in context.

\textit{(a) The proposition at the head of this appendix.} The matrices $C=C^*=C^T=C^{-1}$ considered there are among the present ones when they commute with $\tau_1$. The constraint $CGC=-G$ is then the second line of the table if $C$ is block off-diagonal, and the fourth if $C$ is block diagonal. The second is a time-reversal symmetry, as found there. The fourth is the constraint that reduces to $cKc=-K$ when particle number is conserved: it is the sublattice symmetry of the tenfold way, the reversal of the Hamiltonian by a unitary operation, and by part (ii) it is not a many-body symmetry class. The third line is the other reversal, by an antiunitary operation. It is a symmetry, the squeezing symmetry, and for the dynamical matrix it is a commutation constraint like any other. For this reason we do not count the squeezing class among the chiral ones.

\textit{(b) Operations that square to $-1$.} If $C$ is unitary with $C^2=-1$ and $\tau_1C^*\tau_1=C$, a similar argument, with $C$ as an imaginary unit of ${\cal P}$, shows that $MHM^\dagger=H$ for all $H$ with $CHC^{-1}=-H$ only if $M=\pm1$, so that the QBHs reversed by such an operation never form a many-body symmetry class. Together with part (ii) this says that the reversals which are many-body symmetries are exactly those of the third line: the matrix $C$ is Hermitian, it squares to $+1$, and it anticommutes with $\tau_3$.

\textit{(c) Squeezing and time reversal.} For $C=\tau_1$ the operation ${\cal V}_C$ is ${\cal T}$, and the second and third lines say that the QBHs that commute with ${\cal S}_1$ are exactly those that are odd under time reversal, ${\cal T}{\cal H}{\cal T}^{-1}=-{\cal H}$, as the time-reversal invariant ones are those that are even. In general, an antiunitary operation that reverses ${\cal H}$ commutes with the evolution operator $e^{-it{\cal H}}$, and its matrix $C$, being Hermitian and anticommuting with $\tau_3$, is at the same time $-i$ times the dynamical matrix of the generator of a group of Gaussian unitary operations that is not compact. Fermions have no generators of this kind, and Bosons have no exchange ${\cal X}$: for Fermions every reversal is a symmetry because of an operation, and for Bosons some reversals are symmetries because of a generator.

\textit{Dictionary to quadratures.}--- Everything above can be restated in terms of the column array $r=(x_1,\dots,x_N,p_1,\dots,p_N)^T$, with $[r_\alpha,r_\beta]=iJ_{\alpha\beta}I_B$ and the real matrices
\begin{equation}
J=\begin{bmatrix} 0 & I_N\\ -I_N & 0\end{bmatrix},\qquad
\Sigma=\begin{bmatrix} I_N & 0\\ 0 & -I_N\end{bmatrix},\qquad
\Sigma_x=\begin{bmatrix} 0 & I_N\\ I_N & 0\end{bmatrix}.
\end{equation}
Up to an additive constant,
\begin{equation}
\label{apx:Hq}
{\cal H}=\frac{1}{2}\,r^T H_{\rm q}\, r,\qquad
H_{\rm q}=\begin{bmatrix} V & -N\\ -N^T & M\end{bmatrix}=H_{\rm q}^T=H_{\rm q}^*,
\end{equation}
the equations of motion are $\dot r=JH_{\rm q}\,r$, and
\begin{equation}
\label{apx:GvsHq}
G={\cal W}^\dagger\,\big(iJH_{\rm q}\big)\,{\cal W},\qquad {\cal W}=\frac{1}{\sqrt2}\begin{bmatrix} -iI_N & iI_N\\ -I_N & -I_N\end{bmatrix},
\end{equation}
with ${\cal W}$ unitary, on-site and independent of the Hamiltonian. It carries $\tau_3$, $\tau_1$ and $\tau_2$ to $iJ$, $-\Sigma$ and $\Sigma_x$, and the condition $\tau_1v^*=v$ to $v^*=v$. Thus $JH_{\rm q}$ is the dynamical matrix in a basis in which it is real, where it is an arbitrary element of the Lie algebra $\mathfrak{sp}(2N,\mathds{R})$, and $H_{\rm q}$ is unitarily equivalent to $H$. The conditions of \cref{apx:symT,apx:symS1,apx:symS2,apx:symN} read $\Sigma(JH_{\rm q})\Sigma=-JH_{\rm q}$, $[JH_{\rm q},\Sigma]=0$, $[JH_{\rm q},\Sigma_x]=0$ and $[JH_{\rm q},J]=0$. For a real vector $v$, $\frac{d}{dt}(v^Tr)=-(H_{\rm q}Jv)^Tr$, so that the conserved quadratures of remark (a) are the operators $L_c=(Jc)^Tr$ with $c$ a real vector in $\ker H_{\rm q}$, and $[L_c,L_{c'}]=i\,c^TJc'\,I_B$. A reader who works with $H_{\rm q}$ alone will meet the squeezing symmetry in the form $\Sigma H_{\rm q}\Sigma=-H_{\rm q}$, which has the look of a chiral constraint. It is the third line of the table of Proposition~\ref{apx:chiral} and not the fourth: it is $[JH_{\rm q},\Sigma]=0$ with the factor $J$, which anticommutes with $\Sigma$, taken out.
\end{passage}

\begin{passage}
\section{Index theorems on the half-line and the count of boundary zero modes}
\label{app:index}\label{app:PfSSH}
\end{passage}

\begin{passage}

\textit{Conventions.}--- Half-line sites are $j=1,2,\dots$. A translation-invariant operator of finite range acts as $(\widetilde{B}c)_i=\sum_{j\geq 1}B_{i-j}c_j$ and has the symbol $B(k)=\sum_rB_re^{ikr}$. With this convention the shift to the right, $\widetilde{T}^\dagger$ in the notation of Section~\ref{sec:applications}, has the symbol $e^{ik}$. For a boundary normal to the direction $a$ in $d\geq 2$ dimensions, the momentum $\mathbf{k}_\parallel$ along the boundary is conserved, and at fixed $\mathbf{k}_\parallel$ the half-space operator is the half-line operator with symbol $k_a\mapsto B(\mathbf{k})$.

\result{Lemma}{ (Fredholm property)}\label{apx:fredholm}
\textit{Let $B$ be a bounded operator of finite range on $\ell^2(\mathds{Z})\otimes\mathds{C}^m$, not necessarily translation invariant, and let $\widetilde B=PBP$ be its compression to the half-line, with $P$ the projector onto the sites $j\geq1$. If $B$ is invertible, then $\widetilde B$ is a Fredholm operator. If $B$ is translation invariant, it is invertible if and only if $\det B(k)\neq0$ for all $k$.}
\smallskip

\noindent\textbf{Proof}: With $Q=1-P$, the operator $PBQ+QBP$ has finite rank because $B$ has finite range. Hence $PBP\oplus QBQ$ is a compact perturbation of the invertible operator $B$, so it is Fredholm, and so is each summand. If $B$ is translation invariant, the Fourier transform $c\mapsto\sum_jc_je^{ikj}$ turns it into multiplication by the continuous symbol $B(k)$ on the square-integrable functions of $k$ with values in $\mathds{C}^m$, and such a multiplication operator is invertible if and only if $B(k)$ is invertible for every $k$, with $\|B^{-1}\|=\max_k\|B(k)^{-1}\|$~\cite{BottcherSilbermann2006}. \hfill$\Box$
\smallskip

Applied to the blocks of Table~\ref{apx:tab}, the lemma turns the gap condition into the Fredholm property of the half-space block. The type of Fredholm operator is what distinguishes the classes: a general real operator $\widetilde N$ for $\{{\cal S}\}$, a real skew-adjoint operator $\widetilde A$ for $\{{\cal N},{\cal S}\}$, a self-adjoint operator $\widetilde K$ for $\{{\cal N}\}$, and real self-adjoint operators for the remaining classes. We quote the three index theorems that are used in this paper.

\smallskip
\noindent\textbf{Theorem I} (Gohberg-Krein~\cite{GohbergKrein1960, BottcherSilbermann2006, lax2014functional}).
\textit{If $B(k)$ is a continuous matrix symbol with $\det B(k)\neq0$ for all $k$, then
\begin{equation}
\label{apx:GK}
\dim\ker\widetilde{B}-\dim\ker\widetilde{B}^\dagger=-w,\qquad
w\equiv\mbox{winding number}\,(\det B(k),0).
\end{equation}
}

\noindent\textbf{Theorem II} (mod-two index~\cite{PMIHES_1969__37__5_0, Kitaev_2001}).
\textit{On the set of real skew-adjoint Fredholm operators the parity of $\dim\ker$ is invariant under norm-continuous deformations and under real skew-adjoint compact perturbations. If $\widetilde A$ is the half-line compression of a real antisymmetric translation-invariant operator with $\det A(k)\neq0$ for all $k$, then $(-1)^{\dim\ker\widetilde A}={\rm sign}\,[{\rm Pf}\,A(0)\,{\rm Pf}\,A(\pi)]$.}
\smallskip

Here ${\rm Pf}$ is the Pfaffian. For a real antisymmetric matrix $A=[a_{ij}]$ of even order $2n$,
\begin{equation}
{\rm Pf}(A)=\frac{1}{2^{n}n!}\sum_{\sigma\in S_{2n}}{\rm sgn}(\sigma)\prod_{i=1}^{n}a_{\sigma(2i-1),\sigma(2i)},
\qquad {\rm Pf}(A)^2=\det A ,
\end{equation}
the sum being over the permutations of $2n$ letters; for order two, ${\rm Pf}\begin{bmatrix}0&a\\-a&0\end{bmatrix}=a$.

The sign in \cref{apx:GK} is fixed by the shift to the right: its symbol $e^{ik}$ has winding number $+1$, its kernel is trivial and the kernel of its adjoint is one dimensional.

In two dimensions a symbol is $h(\mathbf{k})=\sum_{\mathbf{r}}h_{\mathbf{r}}e^{i\mathbf{k}\cdot\mathbf{r}}$, the half-plane consists of the sites with $x_1\geq1$, and at fixed $k_2$ the half-plane operator $\widetilde h(k_2)$ is the half-line operator with symbol $k_1\mapsto h(k_1,k_2)$.
\smallskip

\noindent\textbf{Theorem III} (spectral flow equals Chern number~\cite{Hatsugai1993,
KellendonkRichterSchulzBaldes2002, 2016Prodan, GrafPorta2013, AvilaSchulzBaldesVillegas2013}).
\textit{Let $h(\mathbf{k})=\sum_{\mathbf{r}}h_{\mathbf{r}}e^{i\mathbf{k}\cdot\mathbf{r}}$ be a
Hermitian matrix symbol of finite range on the two-torus with $0\notin{\rm spec}\,h(\mathbf{k})$ for
all $\mathbf{k}$, let $P(\mathbf{k})$ be the spectral projector of $h(\mathbf{k})$ on its negative
eigenvalues, and
\begin{equation}
\label{fu:eq:chern}
{\rm C}\equiv\frac{1}{2\pi i}\int_{T^2}{\rm Tr}\Big(P\,\big[\partial_{k_1}P,\partial_{k_2}P\big]\Big)\,d^2k .
\end{equation}
Let $\widetilde h(k_2)$ be the half-plane operator and $\widetilde c(k_2)$ a norm-continuous loop
of compact self-adjoint operators. Then $k_2\mapsto\widetilde h(k_2)+\widetilde c(k_2)$ is a
norm-continuous loop of self-adjoint Fredholm operators, and its spectral
flow~\cite{AtiyahPatodiSinger1976, Phillips1996} through zero, that is, the number of eigenvalues
that cross zero upwards minus the number that cross it downwards as $k_2$ increases from $-\pi$ to
$\pi$, equals ${\rm C}$. For the opposite half-plane, $x_1\leq-1$, it equals $-{\rm C}$.}
\smallskip

\noindent\textbf{Proof and comments}: \textit{(a) Fredholm property.}
Lemma~\ref{apx:fredholm} at fixed $k_2$; continuity in $k_2$ is clear for finite range.
\textit{(b) Boundary conditions.} A boundary condition, or any modification of the QBH near the
boundary that respects translation invariance along it, is a loop $\widetilde c(k_2)$ of compact
self-adjoint operators. The loops $\widetilde h+s\,\widetilde c$, $s\in[0,1]$, are loops of
self-adjoint Fredholm operators, and the spectral flow of a loop is a homotopy
invariant~\cite{Phillips1996}, so it suffices to take $\widetilde c=0$.
\textit{(c) The equality.} In the form of a quantized boundary current,
$\int dk_2\,{\rm Tr}\big[\rho(\widetilde h(k_2))\,\partial_{k_2}\widetilde h(k_2)\big]=\pm{\rm C}$ for
every smooth $\rho\geq0$ of unit integral supported in the bulk gap, the statement is proved in
Refs.~\cite{KellendonkRichterSchulzBaldes2002, 2016Prodan} for matrix-valued hopping of finite
range, with no further assumption on the hopping matrices and including disorder.
In the gap, the spectrum of $\widetilde h(k_2)$ consists of eigenvalue branches
$\lambda_j(k_2)$, and
${\rm Tr}[\rho(\widetilde h)\,\partial_{k_2}\widetilde h]=\sum_j\rho(\lambda_j)\,\lambda_j'$; the
integral over $k_2$ of each term is the net number of times the branch traverses the support of
$\rho$ upwards, so the boundary current is the spectral flow. Elementary proofs that count the
crossings directly, for nearest-neighbor hopping with invertible hopping matrices and general
boundary conditions, are given in Refs.~\cite{GrafPorta2013, AvilaSchulzBaldesVillegas2013}; the
original argument is Ref.~\cite{Hatsugai1993}.
\textit{(d) The sign.} The references use different conventions for the Chern number, the Fourier
transform, and the orientation of the half-plane. The sign is nevertheless universal: both the
spectral flow and ${\rm C}$ are additive under direct sums and invariant under deformations of the
symbol that keep the gap open, and complex vector bundles over the two-torus are classified by
their rank and Chern number, so the spectral flow is a fixed integer multiple of ${\rm C}$ and
the multiple can be read off from a single example. With the conventions stated here it is $+1$.
One example can be solved by hand. Take the two-band model
$h=\mathbf{d}\cdot\boldsymbol{\sigma}$ with $\mathbf{d}=(\sin k_1,\ \sin k_2,\ m+\cos k_1+\cos k_2)$ at $m=-1$.
The unit vector $\mathbf{d}/|\mathbf{d}|$ points to the north pole only at $\mathbf{k}=0$, where
$\mathbf{d}\approx(k_1,k_2,1)$, so that this map from the torus to the sphere has degree $+1$. The
projector on the negative eigenvalue is $P=\frac12(1-\mathbf{d}\cdot\boldsymbol{\sigma}/|\mathbf{d}|)$,
for which \cref{fu:eq:chern} is minus that degree: ${\rm C}=-1$. On the half-plane $x_1\geq1$, let
$\chi$ be the eigenvector of $\sigma_y$ with eigenvalue $-1$. Since $(\sigma_z-i\sigma_x)\chi=0$ and
$\frac12(\sigma_z+i\sigma_x)\chi=\sigma_z\chi$, the vector $\psi_j=\lambda^j\chi$ with
$\lambda=-(m+\cos k_2)$ is an eigenvector of $\widetilde h(k_2)$ with eigenvalue $-\sin k_2$. It is
normalizable for $|m+\cos k_2|<1$, that is, for $\cos k_2>0$. Moreover $\sigma_y$ anticommutes with
$\widetilde h(k_2)-\sin k_2\,\sigma_y$, so that $\widetilde h(k_2)^2\geq\sin^2k_2$ and an eigenvalue
can vanish only at $k_2=0$ or $\pi$; at $k_2=\pi$ the kernel is trivial, because there the two
blocks of $\widetilde h$ between the eigenspaces of $\sigma_y$ are scalar half-line operators
whose symbols, $-2+e^{\pm ik_1}$, do not wind. The boundary band above is therefore the only one
that crosses zero. It does so once, at $k_2=0$, downwards: the spectral flow is $-1={\rm C}$.
We also verified the sign numerically on six models: the two-band model
$h=\sin k_1\sigma_x+\sin k_2\sigma_y+(m+\cos k_1+\cos k_2)\sigma_z$ at $m=\mp1$ and $m=3$
(${\rm C}=\mp1$ and $0$), its images under $k_2\mapsto-k_2$ and $k_2\mapsto2k_2$ (${\rm C}=+1$ and
$-2$), and a four-band model of range two with random couplings (${\rm C}=+1$). In every case the
net number of upward crossings at the boundary of the half-plane $x_1\geq1$ equals ${\rm C}$ as
defined in \cref{fu:eq:chern}.
\smallskip
\smallskip

All three theorems are invariant under compact perturbations of the half-space operator that respect its structure, which is what makes the resulting boundary modes robust against boundary perturbations, and under deformations that keep the bulk symbol invertible.

\subsection{Admissible frequencies}
\label{fu:subsec:step4}

Zero frequency is not the only point at which the construction can be carried out. The modes of
${\cal H}$ at another frequency are zero modes of a shifted operator, and the question is whether
the shifted operator still belongs to the class. The operator $G-z$ never does, since the identity
is not a dynamical matrix. But the classifying symmetry generators themselves can be added to
the Hamiltonian whenever they commute with all the classifying symmetries:
\begin{itemize}
    \item In $\{{\cal N}\}$ and $\{{\cal T},{\cal N}\}$, ${\cal H}-\mu{\cal N}$ is in the class and replaces $K$ by
    $K-\mu$. Its zero modes are the modes of ${\cal H}$ at the real frequency $\mu$. Every gap of
    $K$ can be treated as the gap at zero.
    \item In $\{{\cal S}\}$, ${\cal H}+E{\cal S}_1$ is in the class and replaces $N$ by $N-E$, with $E$ real.
    Its zero modes are quadratures of ${\cal H}$ with a purely exponential time dependence:
    by remark (b) of \cref{app:quadrature}, $c\in\ker(N-E)$ gives $L=\sum_jc_jx_j$ with
    $\dot L=-EL$, and $c\in\ker(N^T-E)$ gives $R=\sum_jc_jp_j$ with $\dot R=ER$. These are the modes
    of $G$ at the imaginary frequencies $\pm iE$. In $\{{\cal T},{\cal S}_2\}$ the same holds with ${\cal S}_2$.
    \item In $\{{\cal N},{\cal S}\}$ neither generator can be added, because ${\cal N}$ and ${\cal S}$ do not commute.
    Zero is the only admissible frequency. The same is true for $\{{\cal T}\}$ and $\{I_B\}$, which
    have no continuous classifying symmetry.
\end{itemize}
For the symplectic class there is a second possibility, discussed in \cref{fu:subsec:symplectic}:
index theorems can be applied to operators that are built from $G$ but are not themselves
dynamical matrices.

\subsection{The squeezing class $\{{\cal S}\}$}
\label{fu:subsec:S}

We call a number of boundary zero modes \emph{protected} if it is a lower bound on $\dim\ker\widetilde G$ for every symmetry-preserving boundary perturbation, and \emph{sharp} if the bound is attained for some arbitrarily small one. In the squeezing class the block is the real matrix $N=A-S_1$, with no further constraint, and under the gap condition $\widetilde N$ is Fredholm but neither self-adjoint nor normal in general. Theorem~I applies.
\smallskip

\result{Proposition}{\leanpart{} (class $\{{\cal S}\}$, one dimension)}\label{apx:S1d}
\textit{Let ${\cal H}$ be a translation-invariant QBH of finite range in the class $\{{\cal S}\}$ on the half-infinite chain, 
satisfying the gap condition $\det G_{\cal S}(k)\neq0$ for all $k$, and let $w$ be the winding number of $\det N(k)$. Then $\dim\ker\widetilde{G}_{\cal S}\geq|w|$, and $|w|$ is the sharp number of boundary zero modes that are protected against boundary perturbations in the class. The protected zero modes are mutually commuting conserved quadratures, of the form $c^Tx$ if $w<0$ and of the form $c^Tp$ if $w>0$.}
\smallskip

\noindent\textbf{Proof}: By Table~\ref{apx:tab} and Theorem~I, $\dim\ker\widetilde G_{\cal S}=\dim\ker\widetilde N+\dim\ker\widetilde N^T\geq|w|$, and the index is invariant under compact perturbations. For sharpness, choose a real operator $F$ of finite rank that maps a subspace of $\ker\widetilde N$ of dimension $\min(\dim\ker\widetilde N,\dim\ker\widetilde N^T)$ isometrically into $\ker\widetilde N^T=({\rm ran}\,\widetilde N)^\perp$. Then, for small $\epsilon\neq 0$, $\widetilde N+\epsilon F$ has either trivial kernel or trivial cokernel, and it is the block of a QBH in the class. The type of the quadratures follows from remark (b) of Appendix~\ref{app:quadrature}: $w<0$ means $\dim\ker\widetilde N=|w|$ and $\ker\widetilde N^T=\{0\}$ in the sharp case, and quadratures of the same type commute. \hfill$\Box$
\smallskip

For a chain with its boundary on the right the roles of $\widetilde N$ and $\widetilde N^T$ are exchanged. A long finite chain therefore hosts $|w|$ quadratures of one type on one end and $|w|$ of the other type on the other end, conserved up to an error that is exponentially small in the length (Appendix~\ref{app:stability}).

\result{Proposition}{\leanpart{} (class $\{{\cal S}\}$, boundary quadratures of prescribed rate)}\label{apx:Srate}
\textit{Under the hypotheses of Proposition~\ref{apx:S1d}, let $E$ be real with $\det(N(k)-E)\neq0$ for all $k$, and let $w(E)$ be the winding number of $\det(N(k)-E)$. Then the half-infinite chain has at least $|w(E)|$ boundary-localized quadratures with purely exponential time dependence: of the form $L=c^Tx$ with $L(t)=e^{-Et}L(0)$ if $w(E)<0$, and of the form $R=c^Tp$ with $R(t)=e^{Et}R(0)$ if $w(E)>0$. The number is sharp and protected against boundary perturbations that preserve the squeezing symmetry.}
\smallskip

\noindent\textbf{Proof}: Apply Proposition~\ref{apx:S1d} to ${\cal H}+E\,{\cal S}_1$, which is in the class $\{{\cal S}\}$ and has block $N-E$. A vector $c\in\ker(\widetilde N-E)$ gives $\frac{d}{dt}(c^Tx)=-(\widetilde Nc)^Tx=-E\,c^Tx$, and similarly for $\ker(\widetilde N^T-E)$. \hfill$\Box$
\smallskip

\result{Proposition}{ (class $\{{\cal S}\}$, a parity under a line gap)}\label{apx:Sparity}
\textit{Let ${\cal H}$ be a translation-invariant QBH of finite range in the class $\{{\cal S}\}$ on the half-infinite chain, such that $N(k)$ has no real eigenvalue for any $k$. Then:
\begin{enumerate}[label=(\roman*)]
    \item the real eigenvalues of $\widetilde N$ are finitely many and of finite algebraic multiplicity, and the parity of their total multiplicity $\mu$ does not change under boundary perturbations in the class, nor under deformations of the QBH in the class along which $N(k)$ keeps no real eigenvalue;
    \item if $N$ can be so deformed into a real antisymmetric symbol $A$, then $(-1)^{\mu}={\rm sign}\,[{\rm Pf}\,A(0)\,{\rm Pf}\,A(\pi)]$, the mod-two index of Theorem~II;
    \item each real eigenvalue $\lambda$ of $\widetilde N$ gives two boundary quadratures, $L=c^Tx$ with $L(t)=e^{-\lambda t}L(0)$ and $R=c'^Tp$ with $R(t)=e^{\lambda t}R(0)$, that is, the frequencies $\pm i\lambda$ of $\widetilde G$.
\end{enumerate}}
\smallskip

\noindent\textbf{Proof}: For real $\lambda$, $\det(N(k)-\lambda)$ is the product of the determinants of $N(k)-\lambda$ on its spectral subspaces for the upper and for the lower half-plane, which depend continuously on $k$ because the real axis separates the two parts of the spectrum. The first is a product of factors with arguments in $(0,\pi)$ and the second of factors with arguments in $(-\pi,0)$, so that neither winds: by Theorem~I, $\widetilde N-\lambda$ is Fredholm with index zero for every real $\lambda$. The real axis lies in the unbounded component of the complement of the bulk spectrum, where the spectrum of $\widetilde N$ consists of isolated eigenvalues of finite algebraic multiplicity~\cite{BottcherSilbermann2006}; none of them accumulate on the real axis, which the essential spectrum avoids, and $\widetilde N$ is bounded, which gives finiteness. Since $\widetilde N$ is real, its non-real eigenvalues come in conjugate pairs. Along a norm-continuous path of such operators the eigenvalues near the real axis move continuously with their multiplicities, a real one can leave the axis only together with another one, and none can come from the essential spectrum. Boundary perturbations in the class are real compact perturbations of $\widetilde N$, and deformations of the QBH change $\widetilde N$ continuously in norm; this proves (i). (ii) For $A$ the operator $\widetilde A$ is real and skew-adjoint, so its real eigenvalues are its zero eigenvalues, with algebraic equal to geometric multiplicity, and Theorem~II gives their parity. (iii) By remark (b) of Appendix~\ref{app:quadrature}, a real $c\in\ker(\widetilde N-\lambda)$ gives $\dot L=-\lambda L$; since $\widetilde N-\lambda$ has index zero, $\ker(\widetilde N^T-\lambda)$ has the same dimension, and a real $c'$ in it gives $\dot R=\lambda R$. \hfill$\Box$
\smallskip

Barnett's chain at its optimal detuning is an example, with the deformation $u\to0$ to the Bosonic SSH chain (\cref{fu:subsec:guide-barnett}). The condition on $N(k)$ is stronger than the gap condition: it excludes bulk modes with purely imaginary frequencies, zero included.

\textit{Why these modes are not skin modes.} The proof shows that $\widetilde N-\lambda$ has
index zero for every real $\lambda$. A real eigenvalue $\lambda$ of $\widetilde N$ is therefore
an eigenvalue of $\widetilde N^T$ as well, with eigenvectors $c$ and $c'$ that are both square
summable and so both localized at the boundary, whereas a non-zero index, as in
Propositions~\ref{apx:S1d} and~\ref{apx:Srate}, gives a kernel to one of the two operators
only. If $\lambda$ is a simple eigenvalue, $c^Tc'\neq0$, and $[L,R]=i\,c^Tc'$ for the
quadratures of item (iii): they are a canonical pair at one boundary, with $\dot L=-\lambda L$
and $\dot R=\lambda R$. In the terms of Ref.~\cite{PhysRevX.9.041015}, the hypothesis is a line
gap of the real matrix $N$ along the real axis, and Theorem~2 of that reference provides a
deformation as in item (ii).

\result{Proposition}{ (class $\{{\cal S}\}$, boundary flat bands)}\label{apx:Sflat}
\textit{Let ${\cal H}$ be a translation-invariant QBH of finite range in the class $\{{\cal S}\}$ in $d\geq2$ dimensions satisfying the gap condition, and let $w_a$ be the winding number of $k_a\mapsto\det N(\mathbf{k})$. Then $w_a$ does not depend on the remaining components of $\mathbf{k}$ and, for a boundary normal to the direction $a$,
\begin{equation}
\label{apx:flat}
\dim\ker\widetilde G_{\cal S}(\mathbf{k}_\parallel)\geq|w_a|\qquad\forall\,\mathbf{k}_\parallel .
\end{equation}
The boundary carries a flat band of conserved quadratures, $|w_a|$ per boundary unit cell, all of the same type and mutually commuting.}
\smallskip

\noindent\textbf{Proof}: At fixed $\mathbf{k}_\parallel$ the symbol $k_a\mapsto N(\mathbf{k})$ is continuous with non-vanishing determinant, and Theorem~I applies; it does not require a real operator. The winding number is an integer that depends continuously on $\mathbf{k}_\parallel$ as long as $\det N(\mathbf{k})\neq 0$, hence it is constant. The type of the quadratures is determined by the sign of $w_a$ as in Proposition~\ref{apx:S1d}. \hfill$\Box$
\smallskip

\textit{What the index theorems leave behind.} The integers $w_1,\dots,w_d$ label
disconnected sets of gapped QBHs in the class. Theorem~I produces no other integer, and whether
an index theorem of a different kind applies in a given dimension is answered by the
classification of \cref{fu:tab:strong}: none does for $d=2,3,4$. 
Conversely, for $d\leq4$, if $w_a=0$
the boundary normal to $a$ can be gapped (\cref{fu:subsec:complete}).

\subsection{When no index applies}
\label{fu:subsec:noindex}

\result{Lemma}{\leanfull{} (no index, no protection)}\label{apx:noindex}
\textit{Let $\widetilde h$ be the half-space block of a QBH in one of the classes $\{I_B\}$, $\{{\cal T}\}$, $\{{\cal N}\}$, $\{{\cal T},{\cal N}\}$, $\{{\cal T},{\cal S}_2\}$, for a boundary of finite size, and suppose it is Fredholm. Then for every $\epsilon\neq0$ small compared with the gap there is a QBH in the same class, differing from the original one by a boundary term of finite rank and norm $|\epsilon|$, that has no zero modes.}
\smallskip

\noindent\textbf{Proof}: In these classes the block is Hermitian, or real symmetric, or a pair of real symmetric operators, and every such operator is the block of a QBH in the class. The kernel of $\widetilde h$ is finite dimensional, and the orthogonal projector $P_0$ onto it has finite rank, is localized at the boundary, and is real whenever $\widetilde h$ is. Then $\widetilde h+\epsilon P_0$ has trivial kernel. \hfill$\Box$
\smallskip

The lemma fails in the classes $\{{\cal S}\}$ and $\{{\cal N},{\cal S}\}$ for a transparent reason: 
the proof uses that the block is self-adjoint and that $\epsilon P_0$ is again a block of the class. The block $\widetilde N$ of $\{{\cal S}\}$ is not self-adjoint, and its kernel cannot be removed when its index is not zero; the block $\widetilde A$ of $\{{\cal N},{\cal S}\}$ is real and antisymmetric, and $\epsilon P_0$ is not. The lemma covers one-dimensional systems and systems of any dimension whose boundary has finite size. It does not exclude boundary bands that cross zero in the limit of an infinite boundary, as happens in the class $\{{\cal N}\}$ in two dimensions.

\subsection{The class $\{{\cal N},{\cal S}\}$}
\label{fu:subsec:NS}

\textit{Normal form and Fredholm operator.} The block is the real antisymmetric matrix $A$, with
$K=iA$ and $\dim\ker G=2\dim\ker A$. Under the gap condition $\widetilde A$ is a real
skew-adjoint Fredholm operator. Its Fredholm index vanishes, and Theorem~II applies.
At $\mathbf{k}=0$ the matrix $A(0)$ is real antisymmetric of order $n$, so its determinant
vanishes if $n$ is odd: the requirement of an even number of modes per unit cell, stated in
\cref{sec:topological-classification} as an extra condition, is forced by the gap condition.
\smallskip

\result{Proposition}{\leanpart{} ($\{{\cal N},{\cal S}\}$, one dimension)}\label{fu:prop:NS1d}
\textit{Let ${\cal H}$ be a translation-invariant QBH of finite range in class $\{{\cal N},{\cal S}\}$ on
the half-infinite chain, satisfying the gap condition. The sharp number of protected boundary zero
modes is $2\nu$, with $(-1)^\nu={\rm sign}\,[{\rm Pf}\,A(0)\,{\rm Pf}\,A(\pi)]$ and $\nu\in\{0,1\}$.
For $\nu=1$ the two protected zero modes form a canonical pair, that is, one boundary-localized
Boson of zero frequency.}
\smallskip

\noindent\textbf{Proof}: The count is Theorem~II, as in \cref{sec:B-Bs}. Sharpness follows by pairing up
kernel vectors of $\widetilde A$ with a real antisymmetric finite-rank perturbation. Since
$G=i1_2\otimes A$ in this class, a real vector $c$ in the kernel of $\widetilde A$ gives two conserved
quadratures, $c^Tx$ and $c^Tp$, with $[c^Tx,c^Tp]=i\,c^Tc\neq 0$ (remarks (a) and (b) of
\cref{app:quadrature}). \hfill$\Box$
\smallskip

\textit{Admissible frequencies.} Zero only (Step~4).

\textit{Two dimensions.} At fixed boundary momentum $K=iA$ gives a self-adjoint Fredholm operator
$\widetilde K(k_\parallel)=i\widetilde A(k_\parallel)$, to which Theorem~III applies, and at the two
invariant boundary momenta $k_\parallel=0,\pi$ the operator $\widetilde A(k_\parallel)$ is real
skew-adjoint, so that Theorem~II applies as well. The two theorems fit together as follows.
\smallskip

\result{Proposition}{\leanpart{} ($\{{\cal N},{\cal S}\}$, two dimensions)}\label{fu:prop:NS2d}
\textit{Let ${\cal H}$ be a translation-invariant QBH of finite range in class $\{{\cal N},{\cal S}\}$ in
$d=2$ satisfying the gap condition, on the half-plane $x_1\geq1$ with any boundary condition that
preserves both symmetries and translation invariance along the boundary. Let ${\rm C}$ be the
Chern number \eqref{fu:eq:chern} of the bands of $K=iA$ below zero, and for $k_0\in\{0,\pi\}$ let
$\nu_{k_0}\in\{0,1\}$ be defined by
$(-1)^{\nu_{k_0}}={\rm sign}\,[{\rm Pf}\,A(0,k_0)\,{\rm Pf}\,A(\pi,k_0)]$. Then:
\begin{enumerate}[label=(\roman*)]
    \item the spectral flow of the boundary bands of $\widetilde K(k_\parallel)$ through zero equals
    ${\rm C}$, and these bands are bands of $\widetilde G$, with real frequencies;
    \item the boundary spectrum is symmetric under
    $(k_\parallel,\omega)\mapsto(-k_\parallel,-\omega)$, and crossings at $\pm k_\parallel$ with
    $k_\parallel\neq0,\pi$ have slopes of the same sign;
    \item at $k_\parallel=k_0\in\{0,\pi\}$ the number of zero modes of $\widetilde A(k_0)$ has the
    parity of $\nu_{k_0}$; for $\nu_{k_0}=1$ a Boson zero mode at that boundary momentum is protected;
    \item ${\rm C}\equiv\nu_0+\nu_\pi \pmod 2$, that is,
    $(-1)^{\rm C}=\prod_{\mathbf{k}\in\{0,\pi\}^2}{\rm sign}\,{\rm Pf}\,A(\mathbf{k})$.
\end{enumerate}
In particular, if ${\rm C}$ is odd, exactly one of the two invariant boundary momenta carries a
protected zero mode, and the invariants $\nu_0,\nu_\pi$ say which one.}
\smallskip

\noindent\textbf{Proof}: (i) is Theorem~III; since particle number is conserved,
$G={\rm diag}(K,-K^*)$ and the boundary bands of $\widetilde K$ are boundary bands of $\widetilde G$.
(ii) Since $A$ is real in real space, $K(-\mathbf{k})=-K(\mathbf{k})^*$ and
$\widetilde K(-k_\parallel)=-\widetilde K(k_\parallel)^*$, for symmetry-preserving boundary
conditions as well. An eigenvalue branch $\lambda(k_\parallel)$ therefore comes with the branch
$-\lambda(-k_\parallel)$, whose slope at $-k_\parallel$ equals the slope of $\lambda$ at
$k_\parallel$. (iii) is Theorem~II applied to the one-dimensional symbol $k_1\mapsto A(k_1,k_0)$,
which is real antisymmetric in real space. 
(iv) By (i) and (iii) it is enough to show that the spectral flow of
$k_\parallel\mapsto\widetilde K(k_\parallel)$ has the parity of
$\dim\ker\widetilde K(0)+\dim\ker\widetilde K(\pi)$, for every symmetry-preserving boundary
condition. The spectral flow of a loop of self-adjoint Fredholm operators can be computed on
any sufficiently fine partition of the loop, as the sum over its intervals $[k,k']$ of
$N(k')-N(k)$, where $N$ is the number of eigenvalues in $[0,\delta)$ and $\delta>0$ is chosen
for each interval so that, on it, $\pm\delta$ are not in the spectrum and the spectrum in
$(-\delta,\delta)$ consists of finitely many eigenvalues~\cite{Phillips1996}; let $m$ be their
number, which is constant on the interval. Around a loop the sum does not change if $N$ is
replaced by $N'=n_++z/2$, with $n_+$ the number of eigenvalues in $(0,\delta)$ and $z$ the
dimension of the kernel, because the differences of $z/2$ add up to zero. Take a partition
that is symmetric under $k\mapsto-k$ and has $0$ and $\pi$ as midpoints of intervals
$[-\epsilon,\epsilon]$ and $[\pi-\epsilon',\pi+\epsilon']$. By (ii) the spectrum at $-k$ is
minus the spectrum at $k$, so that $N'(-k)=m-N'(k)$ and $z(-k)=z(k)$. Hence an interval in
$(0,\pi)$ and its mirror image contribute the same amount, and the interval centered at
$k_0=0$ contributes $2N'(\epsilon)-m_0=2n_+(\epsilon)+z(\epsilon)-m_0$; the one centered at
$\pi$ contributes $2n_+(\pi+\epsilon')+z(\pi-\epsilon')-m_\pi$, since $z(\pi+\epsilon')=z(\pi-\epsilon')$.
Each contribution of an interval $[k,k']$ in $(0,\pi)$ is an integer plus $[z(k')-z(k)]/2$, so
that twice their sum is an even integer plus $z(\pi-\epsilon')-z(\epsilon)$. Modulo two, the
spectral flow is therefore
$z(\pi-\epsilon')-z(\epsilon)+z(\epsilon)-m_0+z(\pi-\epsilon')-m_\pi\equiv m_0+m_\pi$. Finally, at an
invariant momentum the eigenvalues in $(-\delta,\delta)$ other than zero come in pairs
$\pm\lambda$, again by (ii), so that $m_{k_0}\equiv\dim\ker\widetilde K(k_0)$ modulo two. \hfill$\Box$
\smallskip

The integers $\nu_0$ and $\nu_\pi$ are the weak invariants of the class for a boundary normal to
the direction $1$ (\cref{fu:tab:full}); the proposition shows that they have a boundary signature of
their own, and that the parity of the strong invariant is determined by the weak ones.
A Pfaffian formula for the parity of the Chern number in class D, valid more generally for
non-Hermitian matrices with a point gap, is given in Ref.~\cite{PhysRevX.9.041015} (Sec.~VII and
Appendix~G).
The two-dimensional model of \cref{eq:2Dmodel}, which is in this class, is analyzed in \cref{fu:subsec:guide-ladder}.

\subsection{The class $\{{\cal N}\}$}
\label{fu:subsec:N}

\textit{Normal form and Fredholm operator.} The block is the Hermitian matrix $K$, and
$\dim\ker G=2\dim\ker K$. Under the gap condition $\widetilde K$ is a self-adjoint Fredholm
operator.

\textit{One dimension.} A single self-adjoint Fredholm operator carries no index, and
Lemma~\ref{apx:noindex} shows that no zero mode is protected.

\textit{Admissible frequencies.} The whole real axis (Step~4): every gap of $K$ is on the same
footing.

\textit{Two dimensions.} Theorem~III applies to the loop $k_\parallel\mapsto\widetilde
K(k_\parallel)-\mu$ for $\mu$ in any gap of $K$: the spectral flow of the boundary bands through
$\mu$ equals the Chern number \eqref{fu:eq:chern} of the bands below $\mu$, for every boundary
condition that conserves particle number. The boundary modes are number
conserving and dynamically stable. This is the Bosonic copy of the integer quantum Hall
correspondence, with total Boson number as the only protecting symmetry.

\subsection{The classes with time reversal: $\{{\cal T}\}$, $\{{\cal T},{\cal N}\}$, $\{{\cal T},{\cal S}_2\}$}
\label{fu:subsec:AI}

\textit{Normal forms and Fredholm operators.} The blocks are real symmetric: the pair $(V,M)$ for
$\{{\cal T}\}$, $S_3$ for $\{{\cal T},{\cal N}\}$, and $S_2$ for $\{{\cal T},{\cal S}_2\}$. Under the gap condition the
half-space blocks are real self-adjoint Fredholm operators.

\textit{One dimension, and boundaries of finite size.} Lemma~\ref{apx:noindex}: no zero mode is
protected.

\textit{Admissible frequencies.} The real axis for $\{{\cal T},{\cal N}\}$, the imaginary axis for
$\{{\cal T},{\cal S}_2\}$, zero only for $\{{\cal T}\}$ (Step~4). Since the shifted blocks $S_3-\mu$ and $S_2-E$
are again real symmetric, nothing changes away from zero.

\textit{Two and three dimensions.} Theorem~III applies in $d=2$ but its output vanishes: a real
symmetric block obeys $\widetilde h(-k_\parallel)=\widetilde h(k_\parallel)^*$, so the boundary
spectrum is symmetric under $k_\parallel\mapsto-k_\parallel$, crossings at $\pm k_\parallel$ have
opposite slopes, and the spectral flow is zero. Hence no index theorem forces boundary bands
through zero, in agreement with the vanishing of the Chern number of a real bundle of this kind.
By Lemma~\ref{apx:noindex}, any zero mode that a boundary of finite
size happens to have can be removed by an arbitrarily small boundary term.
The absence of an index can be turned into a construction. For $d\leq3$ every gapped real symmetric
symbol is stably homotopic, through gapped real symmetric symbols, to a constant one: the group of
\cref{fu:tab:full} is generated by constant symbols, in agreement with the classification of bundles
with real structure over the Brillouin torus, which has no non-trivial classes for
$d\leq3$~\cite{DeNittisGomi2014}. Proposition~\ref{fu:prop:gappable}
then shows that the boundary can be gapped by a symmetry-preserving boundary term, with a gap equal
to the protecting gap of the bulk and independent of the size of the boundary.

In particular, the class $\{{\cal T},{\cal S}_2\}$, which consists of dynamically unstable systems only,
has no protected zero modes for $d\leq3$.

\subsection{The symplectic class $\{I_B\}$}
\label{fu:subsec:symplectic}

\textit{Zero frequency.} No symmetry splits $G$, and the block is the Hermitian matrix $H=G\tau_3$
(Proposition~\ref{apx:reduction}). It is an arbitrary Hermitian operator with $\tau_1H^*\tau_1=H$, real
symmetric in a basis of quadratures, and the situation is that of \cref{fu:subsec:AI}: by
Lemma~\ref{apx:noindex} no zero mode is protected in $d=1$ or for a boundary of finite size, and in
$d=2$ the spectral flow of $\widetilde H(k_\parallel)$ vanishes.
By Proposition~\ref{fu:prop:gappable} and the argument of \cref{fu:subsec:AI}, for $d\leq3$ the boundary of
any gapped QBH can be gapped by a boundary term once all symmetries are given up. A Bosonic Chern
insulator makes the point concrete (\cref{fu:subsec:guide-chern}): its chiral boundary band cannot be
removed by any number-conserving boundary term, and it is removed by one that breaks particle
number.
For $d=4$ the strong invariant of the class is an even integer, the second Chern number of the
negative bundle of $H=G\tau_3$, and it does have a consequence at the boundary
(\cref{fu:subsec:alld}).

Away from zero there is no symmetry generator to add (Step~4). Two index theorems can
nevertheless be applied to operators built from $G$.

\textit{Theorem~I for $G-z$.} For complex $z$ outside the bulk spectrum of $G$ the operator
$\widetilde G-z$ is Fredholm by Lemma~\ref{apx:fredholm}.
\smallskip

\result{Proposition}{\leanpart{} (index of $\widetilde G-z$)}\label{fu:prop:Gz}
\textit{Let $G$ be the dynamical matrix of a translation-invariant QBH of finite range in one
dimension and $z\in\mathds{C}$ with $\det(G(k)-z)\neq0$ for all $k$. Then
${\rm ind}(z)\equiv\dim\ker(\widetilde G-z)-\dim\ker(\widetilde G^\dagger-\bar z)$ equals minus
the winding number of $\det(G(k)-z)$, and
\begin{equation}
{\rm ind}(\bar z)=-\,{\rm ind}(z),\qquad {\rm ind}(-\bar z)={\rm ind}(z).
\end{equation}
In particular ${\rm ind}(\omega)=0$ for every real $\omega$.}
\smallskip

\noindent\textbf{Proof}: The first statement is Theorem~I. Since $\tau_3$ acts on-site,
$\widetilde G^\dagger=\tau_3\widetilde G\tau_3$, so
$\dim\ker(\widetilde G^\dagger-\bar z)=\dim\ker(\widetilde G-\bar z)$ and
${\rm ind}(z)=\dim\ker(\widetilde G-z)-\dim\ker(\widetilde G-\bar z)$, which is odd under
$z\mapsto\bar z$. Complex conjugation and $\tau_1\widetilde G^*\tau_1=-\widetilde G$ give
$\dim\ker(\widetilde G-z)=\dim\ker(\widetilde G+\bar z)$, hence the second identity.
\hfill$\Box$
\smallskip

Proposition~\ref{fu:prop:Gz} has two readings. Off the real axis a non-zero index is a
correspondence that needs no symmetry at all: the half-infinite chain has at least
$|{\rm ind}(z)|$ boundary-localized eigenmodes of complex frequency $z$, stable against every
perturbation that keeps $z$ outside the bulk spectrum. This is not new: it is the statement that
the spectrum of a Toeplitz operator is the bulk curve together with the points it encloses with
non-zero winding number~\cite{ReichelTrefethen1992, BottcherSilbermann2006}, known in physics as the
non-Hermitian skin effect in its half-line
form~\cite{2018Gong, YaoWang2018, OkumaKawabataShiozakiSato2020, ZhangYangFang2020, Ashida02072020, 2023Okuma},
which QBHs can display without dissipation~\cite{2018McDonald, WangClerk2019, Flynn2020}. What is
specific to QBHs is the symmetry of the index under complex conjugation. It
requires a dynamically unstable bulk. On the real axis, and at zero in particular, the index
of $\widetilde G-\omega$ vanishes identically. A non-trivial index at a real frequency can
therefore only be the index of a \emph{block} of $G$, and a block exists only if a symmetry
provides it. This is the precise sense in which the zero modes of the squeezing class are
symmetry protected while skin modes are not: in class $\{{\cal S}\}$, $G$ is similar to
$i\,{\rm diag}(N,-N^T)$. For real $E$ the indices of the two blocks at $z=iE$ are $-w(E)$ and
$w(-E)$, whose sum is ${\rm ind}(iE)$, and the squeezing symmetry is what allows one to keep
them apart (Proposition~\ref{apx:Srate}). A dynamical matrix made of a block and minus its
transpose, with boundary modes on both ends that a symmetry-breaking perturbation removes, is
reminiscent of the symmetry-protected skin effect of
Ref.~\cite{OkumaKawabataShiozakiSato2020}, where the two copies are related by a transposition-type
time-reversal symmetry and the invariant is a $\mathds{Z}_2$ number. Here the protecting symmetry is a
unitary many-body symmetry and the invariant is an integer.

\textit{Theorem~III for $H-\omega\tau_3$.} By Proposition~\ref{apx:reduction}(iii), a real
$\omega$ is an eigenvalue of $G$ exactly when the Hermitian matrix
\begin{equation}
h_\omega\equiv H-\omega\tau_3,\qquad G-\omega=h_\omega\tau_3,
\end{equation}
has a zero eigenvalue. If $\det(G(\mathbf{k})-\omega)\neq 0$ for all $\mathbf{k}$, which
does not require any band of $G$ to be real, then $h_\omega(\mathbf{k})$ is a gapped Hermitian
symbol. The reality condition $\tau_1H^*\tau_1=H$ relates $h_\omega(\mathbf{k})$ to $h_{-\omega}(-\mathbf{k})$,
not to itself, so for $\omega\neq0$ the reality constraint that made Theorem~III vanish at zero
frequency is absent.
\smallskip

\result{Proposition}{\leanpart{} (symplectic class, real frequencies, two dimensions)}\label{fu:prop:omega}
\textit{Let $G$ be the dynamical matrix of a translation-invariant QBH of finite range in $d=2$,
and $\omega\neq0$ real with $\det(G(\mathbf{k})-\omega)\neq0$ for all $\mathbf{k}$. Let
${\rm C}_\omega$ be the Chern number of the bundle of negative eigenvectors of
$h_\omega(\mathbf{k})$. Then on the half-plane $\widetilde G(k_\parallel)$ has a boundary-localized
eigenvector with eigenvalue exactly $\omega$ for at least $|{\rm C}_\omega|$ values of
$k_\parallel$. If the QBH is time-reversal invariant, ${\rm C}_\omega=0$.}
\smallskip

\noindent\textbf{Proof}: Apply Theorem~III to $h_\omega$ and use
$\ker(\widetilde G(k_\parallel)-\omega)=\tau_3\ker\widetilde h_\omega(k_\parallel)$, which is
Proposition~\ref{apx:reduction}(iii). For a time-reversal invariant QBH,
$h_\omega(\mathbf{k})^*=h_\omega(-\mathbf{k})$, which is the constraint of
\cref{fu:subsec:AI}. \hfill$\Box$
\smallskip

More precisely, the spectral flow of $\widetilde h_\omega(k_\parallel)$ through zero equals
${\rm C}_\omega$. For thermodynamically stable systems this statement is known. If $H>0$, the congruence
$H^{-1/2}h_\omega H^{-1/2}=1-\omega X$ with $X=H^{-1/2}\tau_3H^{-1/2}$ Hermitian, whose
eigenvalues are the inverse normal frequencies, shows that the number of negative eigenvalues of
$h_\omega$ is the number of positive-frequency bands below $\omega$ and that ${\rm C}_\omega$ is,
up to a convention-dependent sign, the sum of their symplectic Chern
numbers~\cite{Shindou2013, Peano2018}. The corresponding bulk-boundary correspondence was proved
in Ref.~\cite{Peano2018}, including disorder, through a similarity transformation of the dynamical
generator to a self-adjoint operator that exists when the Hamiltonian matrix is positive; see also
Refs.~\cite{Barnett2013, GaliloLeeBarnett2015, EngelhardtBrandes2015, BardynKarzigRefaelLiew2016,
Peano2016_PhysRevX.6.041026} for topological boundary modes of Bosonic Bogoliubov excitations and
their instabilities. The formulation in terms of $h_\omega$ does not use positivity. The bulk may
be thermodynamically unstable, and even dynamically unstable, as long as $\omega$ is not in the
bulk spectrum of $G$.

As a bulk invariant, ${\rm C}_\omega$ is the point-gap invariant of class A with
pseudo-Hermiticity in the classification of Ref.~\cite{PhysRevX.9.041015} (Table~VIII there).
What is added here is the statement about the boundary outside the stable regime. An example is
the Bosonic version of a two-band Chern insulator with on-site pairing,
\begin{equation}
\nonumber
K=\sin (k_x)\,\sigma_x+\sin (k_y)\,\sigma_y+(m+\cos (k_x)+\cos (k_y))\,\sigma_z+\mu,\qquad
\Delta=\nu I_2,
\end{equation}
at $m=-1$, $\mu=2.5$ and $\nu=0.3$. Here $K$ has eigenvalues as low as $-0.5$, and the bulk bands
of $G$ have imaginary parts as large as $0.3$ in magnitude: the model is neither
thermodynamically nor dynamically stable. Nevertheless $\omega=2.5$ lies outside the bulk bands,
$|{\rm C}_\omega|=1$, and on a ribbon of $30$ sites the smallest singular value of
$\widetilde G(k_y)-\omega$ vanishes at two momenta, one for each edge. A generic perturbation of
strength $0.15$, which breaks particle number and time reversal, moves the two momenta and
removes neither zero.

In summary, the symplectic class has no protected boundary zero modes in the physical dimensions, and
it nevertheless supports two index-theoretic correspondences away from zero
frequency, neither of which needs a symmetry.

\end{passage}
\begin{passage}

\section{Stability of the boundary zero modes: the protecting gap and finite size}
\label{app:stability}
\end{passage}

\begin{passage}
The scale against which a perturbation of a gapped QBH must be measured is the \emph{protecting gap} of the main text, the singular-value gap
\begin{equation}
\label{apx:g}
g\equiv\min_{\mathbf{k}}\,\sigma_{\min}\big(G(\mathbf{k})\big)
=\min_{\mathbf{k}}\,\min\big|{\rm spec}\,H(\mathbf{k})\big| ,\qquad H=G\tau_3,
\end{equation}
where $\sigma_{\min}$ denotes the smallest singular value and the second equality is Proposition~\ref{apx:reduction}(i). For the non-normal matrix $G(\mathbf{k})$, $g$ can be much smaller than the distance from the bands of $G$, complex in general, to zero~\cite{TrefethenEmbree2005}. The two coincide when $G(\mathbf{k})$ is normal, for instance for any number-conserving QBH. In the class $\{{\cal S}\}$, $g=\min_{\mathbf{k}}\sigma_{\min}(N(\mathbf{k}))$.

\textit{Translation-invariant perturbations.} Let $\delta G$ be a translation-invariant perturbation of finite range in the same class with $\|\delta G\|<g$. Singular values move by at most the norm of a perturbation~\cite{HornJohnson2012}, so $G(\mathbf{k})+s\,\delta G(\mathbf{k})$ is invertible for all $\mathbf{k}$ and all $s\in[0,1]$. The gap stays open along this path, the bulk invariants do not change, and neither do the boundary zero modes that the correspondences of Section~\ref{sec:B-Bs} and Appendix~\ref{app:index} predict. ``Weak'' thus means weak compared with $g$, not compared with the distance of the complex bands of $G$ from zero: the eigenvalues of a non-normal matrix can move much further than the norm of a perturbation~\cite{TrefethenEmbree2005, Ashida02072020}.

\textit{Boundary terms.} A boundary term of finite range that respects the symmetries of the class is, in one dimension or at fixed boundary momentum, a perturbation of finite rank of the half-space block. It does not change the index of the block, whatever its strength.

\textit{Disorder.} Perturbations that are extended and not translation invariant are outside the scope of this paper.

\textit{Finite systems and the lifetime of boundary modes.} An index theorem supplies exact kernel vectors on the half-infinite system. A finite system has two boundaries, and its dynamical matrix need not have a kernel at all. A kernel vector of the half-space block decays exponentially into the bulk, so its truncation to a system of linear size $L$ is annihilated by the finite dynamical matrix up to an error $\epsilon_L$ that is exponentially small in $L$. For non-normal matrices such a pseudo-mode need not be close to an eigenvector~\cite{ReichelTrefethen1992, TrefethenEmbree2005, 2018Gong}; for quadratic Bosonic systems see Refs.~\cite{PRLFlynnCobaneraViola2021, PhysRevB.108.214312, PhysRevA.110.032207}. 

\result{Proposition}{\leanpart{} (conservation time)}\label{apx:time}
\textit{Let ${\cal H}$ be a QBH on a finite lattice with dynamical matrix $G$, and let $v$ be a unit vector with $\tau_1v^*=v$ and $\|Gv\|=\epsilon$. The quadrature $\Phi^\dagger v(t)$, with $v(t)=e^{iGt}v$, satisfies
\begin{equation}
\label{apx:duhamel}
\|v(t)-v(0)\|\leq\epsilon\,\frac{e^{\gamma t}-1}{\gamma},\qquad
\gamma\equiv\|\Delta\| ,
\end{equation}
where $\|\Delta\|$ is the largest singular value of the pairing matrix, and the right-hand side is $\epsilon t$ for $\gamma=0$, that is, if ${\cal H}$ conserves particle number.}
\smallskip

\noindent\textbf{Proof}: By remark (a) of Appendix~\ref{app:quadrature}, $v(t)=e^{iGt}v(0)$, and $\tau_1v(t)^*=v(t)$ at all times. Hence $v(t)-v(0)=i\int_0^te^{iGs}\,Gv(0)\,ds$ with $\|Gv(0)\|=\epsilon$. The Hermitian part of $iG$ is $\frac{i}{2}(G-G^\dagger)=\frac{i}{2}[H,\tau_3]$, the matrix with blocks $(0,-i\Delta;\,i\Delta^*,0)$, whose eigenvalues are plus and minus the singular values of $\Delta$. Hence $\|e^{iGs}\|\leq e^{\gamma s}$ with $\gamma=\|\Delta\|$, and $\gamma=0$ if and only if $\Delta=0$, which is \cref{apx:symN}. \hfill$\Box$
\smallskip

Hence a boundary pseudo-mode of a finite system is conserved to accuracy $\eta$ at least up to the time $T_\eta=\gamma^{-1}\ln(1+\eta\gamma/\epsilon_L)$. If particle number is conserved, as in the classes $\{{\cal N}\}$, $\{{\cal T},{\cal N}\}$ and $\{{\cal N},{\cal S}\}$, this is $\eta/\epsilon_L$, exponentially long in the system size. 
Otherwise $T_\eta$ grows linearly with the size, as $L/(\gamma\xi)$ if $\epsilon_L\sim e^{-L/\xi}$, where $\gamma=\|\Delta\|$ is the strength of the terms that do not conserve particle number. In the squeezing class $\gamma=\|(N+N^T)/2\|$, which is the pairing strength $|\delta|$ for the Bosonic Kitaev chain. 
For a pseudo-mode of a non-Hermitian chain with generator $X$, the same estimate with $\|X\|$ in place of $\gamma$ was obtained in Ref.~\cite{2018Gong}. The replacement of the norm by $\gamma$ matters in one case: when particle number is conserved the rate vanishes.
\end{passage}

\begin{passage}
\section{Completeness: when a boundary can be gapped}
\label{app:complete}
\label{fu:subsec:complete}
\end{passage}

\begin{passage}

The index theorems of Appendix~\ref{app:index} give obstructions to removing boundary zero modes, that is, they protect the boundary zero modes, and Lemma~\ref{apx:noindex} shows that without an index, nothing protects the zero modes of a boundary of finite size. This appendix shows that the invariants that involve the direction normal to a boundary are the only obstructions to removing the boundary zero modes, in every dimension and uniformly in the size of the boundary. In the physical dimensions, these invariants are the outputs of the index theorems.

For boundaries of infinite size, and with a gap that does not shrink with the size of the boundary, the absence of an obstruction can be turned into a construction.
\smallskip

\result{Proposition}{\leanpart{} (gappable boundary)}\label{fu:prop:gappable}
\textit{Let $h$ be the block symbol of a translation-invariant QBH of finite range in one of the
classes, in $d$ dimensions, and fix the boundary normal to the direction $a$. Suppose that $h$ is
stably homotopic within the class to a symbol that does not depend on $k_a$: there is a constant
gapped block $e$ of the class, on additional modes, and a norm-continuous path of gapped block symbols of the class
from $h\oplus e$ to a symbol $h_0$ independent of $k_a$. Let $g$ be the protecting gap of
$h\oplus e$. Then there is a boundary term $\widehat c$, self-adjoint, with the structure of the
class, translation invariant along the boundary, and compact in the normal direction at each
boundary momentum, such that the half-space block of $h\oplus e$ plus $\widehat c$ is invertible
with inverse bounded by $1/g$. The same boundary term gaps boundaries of every finite size, by the
same amount.}
\smallskip

\noindent\textbf{Proof}: \textit{Half-space algebra.} Let $T(f)$ denote the half-space compression
of a continuous matrix symbol $f$, and ${\cal E}$ the operators that are norm-continuous functions
of $\mathbf{k}_\parallel$ with values in the compact operators on the half-line. For continuous
symbols $T(f)T(f')-T(ff')\in{\cal E}$~\cite{BottcherSilbermann2006}, so in the $C^*$-algebra
generated by the $T(f)$ the symbol map $T(f)+c\mapsto f$ is a $*$-homomorphism with kernel
${\cal E}$~\cite{KellendonkRichterSchulzBaldes2002, 2016Prodan}.
\textit{Flattening.} Along the path, $q_t={\rm sign}(h_t)$ is a path of self-adjoint unitary symbols
of the class from $q_1={\rm sign}(h\oplus e)$ to $q_0={\rm sign}(h_0)$, and $p_t=(1-q_t)/2$ is a
path of projections.
\textit{Unitaries.} Subdivide the path so finely that consecutive projections $p,p'$ are close
in norm. Then $z=p'p+(1-p')(1-p)$ is invertible and close to the identity, $u=z|z|^{-1}$ is unitary,
$p'=upu^*$, and $u=e^{\alpha}$ with $\alpha$ skew-adjoint~\cite{Rordam_Larsen_Laustsen_2000}. The symbol $z$
inherits the structure of the class: it is real when $p,p'$ are real (real symmetric blocks), it
commutes with $\tau_1$ when $\tau_1p\tau_1=1-p$ and $\tau_1p'\tau_1=1-p'$ (the squeezing class, whose Hermitian symbol is $G\tau_3$),
and it is real when complex conjugation maps $p$ to $1-p$ and $p'$ to $1-p'$ (the class
$\{{\cal N},{\cal S}\}$); hence so do $u$ and $\alpha$.
\textit{Lifting.} With $\alpha_1,\dots,\alpha_k$ the generators along the subdivision,
$\widehat U=e^{T(\alpha_k)}\cdots e^{T(\alpha_1)}$ is unitary with symbol $u_k\cdots u_1$. Since $q_0$
does not depend on $k_a$, $T(q_0)$ is itself a self-adjoint unitary. Therefore
$\widehat q=\widehat U\,T(q_0)\,\widehat U^*$ is a self-adjoint unitary on the half-space, with the
structure of the class and with symbol $q_1$.
\textit{Unflattening.} $X=T(|h\oplus e|^{1/2})$ is the compression of a positive operator bounded
below by $g^{1/2}$, so $X\geq g^{1/2}$. Then $X\widehat qX$ is self-adjoint and invertible, with
$\|(X\widehat qX)^{-1}\|\leq\|X^{-1}\|^2\leq1/g$, it has the structure of the class, and its symbol is
$|h\oplus e|^{1/2}\,q_1\,|h\oplus e|^{1/2}=h\oplus e$. Hence
$\widehat c=X\widehat qX-T(h\oplus e)\in{\cal E}$.
\textit{Finite boundaries.} All operators above are continuous functions of
$\mathbf{k}_\parallel$; restrict them to the allowed momenta. \hfill$\Box$
\smallskip

Three comments. First, $\widehat c$ can be approximated in norm by boundary terms of finite range
that act on finitely many layers, without closing the gap, and the additional modes then matter
only in those layers: the proposition is about decorating the boundary with finitely many modes
per boundary unit cell and coupling them to the system. Second, $\widehat c$ is not small in
general. Third, ``gapped'' has a strong meaning here that does not refer to stability: since
$\sigma_{\min}(\widetilde G-z)\geq g-|z|$, the half-space dynamical matrix has no spectrum, real
or complex, in the disc $|z|<g$.

The index theorems give obstructions to removing boundary modes. Proposition~\ref{fu:prop:gappable}
shows that there are no others, in any dimension.
\smallskip

\textit{The complete groups of bulk invariants.} Besides the strong invariants of
\cref{fu:tab:strong}, a lattice system has weak invariants, which are lower-dimensional invariants
evaluated on sub-tori of the Brillouin zone. For a real class with Bott index $s$ the complete group of stable
invariants on $T^d$ is~\cite{Kitaev_2009, Atiyah1966}
\begin{equation}
\label{fu:eq:KR}
\bigoplus_{j=0}^{d}\binom{d}{j}\,\pi_0(R_{s-j}),\qquad
\pi_0(R_q)=\mathds{Z},\ \mathds{Z}_2,\ \mathds{Z}_2,\ 0,\ \mathds{Z},\ 0,\ 0,\ 0\quad (q=0,\dots,7 \bmod 8),
\end{equation}
with $s=0,1,2$ for AI, BDI, D. The term $j=d$ is the strong invariant and the term $j=0$
is the zero-dimensional invariant in the column $d=0$ of \cref{fu:tab:strong}. For the
complex class A the summands are $\mathds{Z}$ for even $j$ and $0$ for odd $j$. The result for
$d\leq 3$ is shown in \cref{fu:tab:full}. The weak integers of the squeezing class are the winding
numbers $w_a$ of Proposition~\ref{apx:Sflat}.

\begin{table}[t]
\centering
\renewcommand{\arraystretch}{1.2}
\begin{tabular}{|c||c|c|c|}
\hline
Class & $d=1$ & $d=2$ & $d=3$\\
\hline\hline
$\{I_B\}$, $\{{\cal T},{\cal N}\}$, $\{{\cal T},{\cal S}_2\}$ & $\mathds{Z}$ & $\mathds{Z}$ & $\mathds{Z}$\\
\hline
$\{{\cal T}\}$ & $\mathds{Z}^2$ & $\mathds{Z}^2$ & $\mathds{Z}^2$\\
\hline
$\{{\cal N}\}$ & $\mathds{Z}$ & $\mathds{Z}\oplus\underline{\mathds{Z}}$ & $\mathds{Z}\oplus\mathds{Z}^3$\\
\hline
$\{{\cal S}\}$ & $\mathds{Z}_2\oplus\underline{\mathds{Z}}$ & $\mathds{Z}_2\oplus\mathds{Z}^2$ & $\mathds{Z}_2\oplus\mathds{Z}^3$\\
\hline
$\{{\cal N},{\cal S}\}$ & $\mathds{Z}_2\oplus\underline{\mathds{Z}_2}$ & $\mathds{Z}_2\oplus\mathds{Z}_2^2\oplus\underline{\mathds{Z}}$
& $\mathds{Z}_2\oplus\mathds{Z}_2^3\oplus\mathds{Z}^3$\\
\hline
\end{tabular}
\caption{Complete groups of stable bulk invariants for $d\leq 3$, from \cref{fu:eq:KR}. Strong
invariants are underlined; the first summand is always the zero-dimensional invariant;
everything else is weak.}
\label{fu:tab:full}
\end{table}
\smallskip

\result{Theorem}{\leanpart{} (completeness)}\label{fu:thm:complete}
\textit{Let ${\cal H}$ be a translation-invariant QBH of finite range in one of the seven classes,
in any dimension $d$, satisfying the gap condition, and fix the boundary normal to the direction
$a$. The following are equivalent:
\begin{enumerate}[label=(\roman*)]
    \item after the addition of finitely many trivial bands of the class, there is a
    symmetry-preserving boundary term, translation invariant along the boundary, for which the
    half-space dynamical matrix has no spectrum in a disc around zero whose radius is the bulk
    protecting gap;
    \item all the invariants of the class that involve the direction $a$ vanish. These are the
    components of the class of its Hermitian symbol in those summands of \eqref{fu:eq:KR}, one
    summand for each set of $j$ of the $d$ directions, whose set contains $a$.
\end{enumerate}
For $d\leq3$ the invariants in (ii) are those of \cref{fu:tab:full}: none for the classes
$\{I_B\}$, $\{{\cal T}\}$, $\{{\cal T},{\cal N}\}$ and
$\{{\cal T},{\cal S}_2\}$; the winding number $w_a$ for $\{{\cal S}\}$; for $\{{\cal N}\}$, the Chern number in
$d=2$ and the two Chern numbers of the planes that contain $a$ in $d=3$; for $\{{\cal N},{\cal S}\}$, the
index $\nu$ in $d=1$, the Chern number and $\nu_0$ in $d=2$, and in $d=3$ the mod-two index along
$a$ and the two Chern numbers of the planes that contain $a$. Each of them is the output of one
of Theorems~I--III. For $d\geq4$ the strong invariant of \cref{fu:tab:strong} is among them.}
\smallskip

\noindent\textbf{Proof}: (i) $\Rightarrow$ (ii): let $h$ be the Hermitian symbol of the class, as in
the proof of Proposition~\ref{fu:prop:alld}, with the trivial bands added. Under (i) the
half-space dynamical matrix is invertible, and so is the half-space operator of $h$ with the
boundary term. By step (b) of the proof of Theorem~IV (\cref{app:beyond}) the class of $h$ is then annihilated by the
connecting map for the direction $a$. By the exact sequence quoted below, the classes that
this map annihilates are those of the symbols that do not depend on $k_a$, so that the
components in the summands whose set contains $a$ vanish; trivial bands do not contribute to
them. For $d\leq3$ the same conclusion is reached invariant by invariant, without $K$-theory:
each of the listed invariants forces boundary zero
modes at some boundary momentum for every symmetry-preserving boundary condition, and is unchanged
by the addition of trivial bands: Proposition~\ref{apx:Sflat} for $w_a$,
Proposition~\ref{fu:prop:NS1d} and Proposition~\ref{fu:prop:NS2d} for the mod-two indices, applied at the
invariant boundary momenta, and Theorem~III for the Chern numbers, applied at fixed values of the
remaining momentum in $d=3$. 
(ii) $\Rightarrow$ (i): the group \eqref{fu:eq:KR} is the $K$-theory, real or complex according
to the type, of the algebra of continuous symbols on the torus. Its summands are labeled by
the subsets of the $d$ directions, $\binom{d}{j}$ of them with $j$ elements. The symbols that
do not depend on $k_a$ form the algebra of symbols on the remaining torus, and the map that
its inclusion induces in $K$-theory is injective, with image the summands whose subset does not
contain $a$. This is the exact sequence of Pimsner and Voiculescu for the translation along
$a$, which acts trivially on the symbols of a translation-invariant system
(Ref.~\cite{Alldridge2020}, Proposition~12 and Remark~18, which rest on Theorems~1.5.4 and
1.5.5 of Ref.~\cite{Schroeder1993} for the real case; see also
Refs.~\cite{Kitaev_2009, FreedMoore2013, Thiang2016}). The invariants listed in (ii) are the
components of the class of the block symbol in the summands whose subset contains $a$. If they
vanish, that class is the class of a symbol independent of $k_a$, which by the definition of
the $K$-groups means that the two symbols are stably homotopic within the type, and
Proposition~\ref{fu:prop:gappable} applies. \hfill$\Box$
\smallskip

The theorem turns the classification from an input into a statement of completeness: a boundary
of a QBH in one of the seven classes carries protected zero modes if and only if an invariant
that involves the direction normal to it does not vanish. In the physical dimensions this is
the case if and only if one of the three index theorems says so. Beyond them the invariants are
the strong ones of Theorem~IV and those of the sections of the Brillouin zone that contain the
normal direction (\cref{fu:subsec:alld}).
\end{passage}

\begin{passage}
\section{Beyond three dimensions}
\label{app:beyond}\label{fu:subsec:alld}

The correspondences of this paper are stated, proved and illustrated for the physical dimensions,
$d\leq3$. This appendix records in one place what we have established beyond them. There are two
reasons to do so. The first is that the picture changes. The four classes without a protected
boundary zero mode for $d\leq3$, the symplectic class among them, acquire a strong invariant in
$d=4$, so that the rule that nothing is protected at zero frequency without a symmetry turns out
to be a rule of the physical dimensions. The second is that a fourth dimension is not out of
reach: it can be synthetic, and it can reappear in disguise in periodically driven systems.
Everything below rests on one theorem of the tenfold way, which we quote. The statements are
statements of existence, and the last paragraph of the appendix lists what is left open.
\smallskip

Theorems~I--III reach the strong invariants of \cref{fu:tab:strong} for $d=1$ and $d=2$, and no
class has one for $d=3$. The first ones beyond are in $d=4$: the second Chern number of the bands
of $K$ below zero in the class $\{{\cal N}\}$, and an even integer, the second Chern number of the
negative bundle of the real symmetric block, in the classes $\{{\cal T},{\cal N}\}$,
$\{{\cal T},{\cal S}_2\}$, $\{{\cal T}\}$ and $\{I_B\}$. Then come the even integer of the
squeezing class in $d=5$; the even integer of $\{{\cal N},{\cal S}\}$ and the third Chern number
of $\{{\cal N}\}$ in $d=6$; the invariants with values in $\mathds{Z}_2$ of the classes with real
symmetric blocks in $d=6$ and $d=7$, and of the squeezing class in $d=7$; and so on, with period
eight. The consequence of each of them at a boundary is inherited from the tenfold way.
\smallskip

Theorems~I--III of \cref{app:index} give numbers: how many zero modes, or how many crossings. For the classes and
dimensions that they do not reach, the literature on the tenfold way supplies a statement of
existence, which we quote in the form in which it is used here.
\smallskip

\noindent\textbf{Theorem IV} (a non-trivial strong invariant forces a gapless
boundary~\cite{Alldridge2020}; see
also~\cite{KellendonkRichterSchulzBaldes2002, 2016Prodan, BourneKellendonkRennie2017}).
\textit{Let $h(\mathbf{k})$ be a Hermitian matrix symbol of finite range on the $d$-dimensional
torus, $d\geq1$, with $0\notin{\rm spec}\,h(\mathbf{k})$ for all $\mathbf{k}$, of one of the
Altland-Zirnbauer types, and suppose that its strong invariant, the entry of
\cref{fu:tab:strong} for its type and dimension, does not vanish. Fix a boundary normal to a
lattice direction, and let $\widetilde c$ be a boundary term of the same type: a self-adjoint
operator on the half-space that obeys the constraints of the type, is translation invariant
along the boundary and, as a function of the boundary momentum, is norm-continuous with values
in the compact operators on the half-line. Then $\widetilde h+\widetilde c$ is not invertible:
there is a boundary momentum $\mathbf{k}_\parallel$ at which
$\widetilde h(\mathbf{k}_\parallel)+\widetilde c(\mathbf{k}_\parallel)$ has a non-trivial kernel.}
\smallskip

\noindent\textbf{Proof and comments}: \textit{(a) What is quoted.} Ref.~\cite{Alldridge2020}
treats the ten types in any dimension, with or without disorder; a translation-invariant system
is the case in which the space of disorder configurations is a point. To a gapped symbol it
attaches a class in the real or complex $K$-theory of the algebra of bulk observables, and to a
half-space operator with that symbol a class in the $K$-theory of the algebra of the boundary,
which does not depend on the boundary term. Its main theorem states that the second class is the
image of the first under the connecting map of the exact sequence that relates the half-space
algebra to the bulk algebra.
\textit{(b) From classes to invertibility.} If $\widetilde h+\widetilde c$ were invertible, its
sign would be a self-adjoint unitary of the half-space algebra with the constraints of the type
and with symbol ${\rm sign}\,h$. The bulk class would then be the image of a class of the
half-space algebra, and such classes are annihilated by the connecting map, by exactness.
\textit{(c) The strong invariant.} Without disorder the $K$-theory of the bulk algebra is that of
the torus, a direct sum of $\binom{d}{j}$ copies of the groups of a point for $j=0,\dots,d$, as in
\cref{fu:eq:KR}. The summand $j=d$ is the strong invariant, and the connecting map does not
annihilate it, for any direction of the boundary (Proposition~12 and Section~6.4 of
Ref.~\cite{Alldridge2020}, with Ref.~\cite{BourneKellendonkRennie2017}). Hence (b) cannot occur.
\textit{(d) From invertibility to a kernel.} By Lemma~\ref{apx:fredholm} the operator at fixed
$\mathbf{k}_\parallel$ is self-adjoint and Fredholm, so it is invertible if and only if its
kernel is trivial. The family is norm-continuous on a compact set: if every member were
invertible, the inverses would be uniformly bounded and $\widetilde h+\widetilde c$ would be
invertible.
\textit{(e) Relation to Theorems~I--III.} For $d=1$ the conclusion is that the half-line operator
has a kernel, which Theorems~I and II sharpen to a count. For $d=2$ it is that some boundary band
reaches zero, which Theorem~III sharpens to a spectral flow. Theorem~IV gives no count.
\textit{(f) The types.} Ref.~\cite{Alldridge2020} relates its labels to the usual ones, by two
antiunitary operations $\Theta$, $\Xi$ and a unitary one $\Pi$, in its Section~3.2. In those terms
the Hermitian symbols of this paper are of type A when they obey no constraint (the block $K$);
of type AI when they commute with an antiunitary $\Theta$ with $\Theta^2=1$, which is complex
conjugation for the real symmetric blocks and $\tau_1$ times complex conjugation for $H=G\tau_3$;
of type D when they anticommute with complex conjugation (the block $iA$); and of type BDI when
they do both, which is the case of $H=G\tau_3$ in the squeezing class, where $H$ commutes with
$\tau_1$ times complex conjugation and anticommutes with $\tau_1$.
\end{passage}
\begin{passage}

\result{Proposition}{\leanpart{} (strong invariants and boundary zero modes, any dimension)}\label{fu:prop:alld}
\textit{Let ${\cal H}$ be a translation-invariant QBH of finite range in $d$ dimensions, in one of
the seven classes and satisfying the gap condition, and suppose that the strong invariant of its
class in dimension $d$ (\cref{fu:tab:strong}) does not vanish. Then, for every boundary normal to
a lattice direction and every boundary term that preserves the symmetries of the class and
translation invariance along the boundary, the half-space dynamical matrix has a zero mode at
some boundary momentum:
\begin{equation}
\label{fu:eq:alld}
\ker\widetilde G(\mathbf{k}_\parallel)\neq\{0\}\qquad\mbox{for some }\mathbf{k}_\parallel .
\end{equation}
No such boundary term gaps the boundary.}
\smallskip

\noindent\textbf{Proof}: The symmetries of the class single out a Hermitian symbol $h$ of the type
listed in \cref{fu:tab:strong}, which is gapped when the QBH is
(Proposition~\ref{apx:reduction}): the block $K$ for $\{{\cal N}\}$, the block $iA$ for
$\{{\cal N},{\cal S}\}$, the real symmetric blocks for the classes with time reversal, and the
Hermitian matrix $H=G\tau_3$ itself for $\{{\cal S}\}$ and $\{I_B\}$, as in the proof of
Proposition~\ref{fu:prop:gappable}. A boundary term preserves the symmetries of the class exactly
when the term that it adds to $h$ obeys the constraints of the type, and at each boundary
momentum the kernel of $\widetilde G$ is trivial if and only if that of $\widetilde h$ is, since
$\ker\widetilde G=\tau_3\ker\widetilde H$ (Table~\ref{apx:tab}). Apply Theorem~IV to $h$; in the
class $\{{\cal T}\}$, to a block whose invariant does not vanish. \hfill$\Box$
\smallskip

\textit{Where the dynamical matrix is normal} more is inherited than the kernel. In the classes
$\{{\cal N}\}$ and $\{{\cal T},{\cal N}\}$ the proposition applies to ${\cal H}-\mu{\cal N}$ for
every $\mu$ in a gap of $K$: if the invariant of the bands below that gap does not vanish, the
boundary spectrum fills the gap, at real frequencies, for every boundary term of the class. In
$\{{\cal T},{\cal S}_2\}$ the same holds on the imaginary axis, with ${\cal H}+E{\cal S}_2$ and the
gaps of $S_2$.

\textit{The symplectic class} is among the classes with a strong invariant in $d=4$. The rule
that, at zero frequency, nothing is protected without a symmetry
(\cref{fu:subsec:symplectic}) is therefore a rule of the physical dimensions. In $d=4$ a QBH
without any symmetry can have boundary zero modes that no quadratic perturbation removes, short
of closing the protecting gap. The invariant is the second Chern number of the negative
bundle of $H$, which is empty if $H$ is positive: such a QBH is not thermodynamically stable.

\textit{Real frequencies.} Proposition~\ref{fu:prop:omega} has a counterpart in every even
dimension. For real $\omega\neq0$ outside the bulk spectrum of $G$ the Hermitian symbol
$h_\omega=H-\omega\tau_3$ is gapped and obeys no constraint, and Theorem~IV applies to it: if the
Chern number of top degree of its negative bundle does not vanish, then for every boundary term,
with no symmetry required, $\widetilde G(\mathbf{k}_\parallel)$ has a boundary-localized
eigenvector with eigenvalue exactly $\omega$ at some boundary momentum. In $d=2$
Proposition~\ref{fu:prop:omega} says more, namely how many.

\textit{Weak invariants.} Theorems~I--III apply at fixed values of the remaining boundary momenta,
in any dimension, as they are used for $d=3$ in Theorem~\ref{fu:thm:complete}. An invariant of
a one- or two-dimensional section of the Brillouin zone that contains the direction normal to
the boundary therefore forces boundary zero modes in every dimension: the flat bands of the
squeezing class, with their canonical type (Proposition~\ref{apx:Sflat}, which holds for all
$d\geq2$); a Boson zero mode of the class $\{{\cal N},{\cal S}\}$ at each boundary momentum with
all components equal to $0$ or $\pi$ whose mod-two index does not vanish
(Proposition~\ref{fu:prop:NS1d}); and chiral boundary bands, in the classes $\{{\cal N}\}$ and
$\{{\cal N},{\cal S}\}$, for each plane that contains the normal direction and has a
non-vanishing Chern number (Theorem~III).

\textit{An example in four dimensions.} Take the lattice Dirac model with four bands on the
four-dimensional cubic lattice~\cite{QiHughesZhang2008},
\begin{equation}
\label{fu:eq:dirac4}
K(\mathbf{k})=\sum_{i=1}^{4}\sin k_i\,\Gamma_i+\Big(m+\sum_{i=1}^{4}\cos k_i\Big)\Gamma_5+\mu ,
\end{equation}
with five anticommuting Hermitian $4\times4$ matrices $\Gamma_i$ that square to one. For $2<|m|<4$
and small $|\mu|$ its two lower bands lie below zero and have second Chern number $\pm1$. As a
number-conserving QBH it is in the class $\{{\cal N}\}$, a Bosonic version of the
four-dimensional quantum Hall effect~\cite{ZhangHu2001}; number-conserving Bosonic systems with a
second Chern number have been realized with ultracold atoms and with photons, through
topological pumps~\cite{PriceZilberbergOzawaCarusottoGoldman2015, Lohse2018, Zilberberg2018}. At a
boundary, which is three-dimensional, the model has two bands of boundary modes that touch at a
point of the boundary Brillouin zone and disperse linearly away from it, a cone of definite
handedness~\cite{TerrierKunst2020}. Now let pairing terms break particle number, in the bulk and
at the boundary. The Hermitian matrix $H$, which is ${\rm diag}(K,K^*)$ plus the pairing, has the
cone of $K$ and that of $K^*$ at the same boundary, and the two have the same handedness. This
is the form that the addition of the second Chern numbers of the two blocks takes at the boundary:
the negative bundle of ${\rm diag}(K,K^*)$ has second Chern number $\pm2$. Two cones of the same
handedness admit no mass term, that is, no Hermitian matrix anticommutes with the three matrices
that move the modes along the boundary. Two copies of the model with second Chern numbers $+1$
and $-1$, by contrast, have cones of opposite handedness, and two independent mass terms.

Numerically, on a slab of eight layers at $m=-3$ and $\mu=0.3$, with random hopping and pairing
terms of size $0.08$ in the bulk that leave no symmetry and a protecting gap of $0.40$, the
slab has exact zero modes for every boundary term that we tried: ten random ones with hopping and
pairing of sizes $0.5$ to $4$, and the outcome of a numerical optimization of the boundary term
that was meant to remove them. In the trivial phase, $m=-5$, the same construction has a gapped
boundary, with smallest singular value $0.62$, and the boundary of the two opposite copies is
gapped, at $0.50$, by a coupling of mass type between them. In $d=2$ the corresponding experiment
has the opposite outcome (\cref{fu:subsec:guide-chern}): there the boundary modes of $K$ and of
$K^*$ propagate in opposite directions, the two Chern numbers cancel, and a pairing term at the
boundary gaps them. One caution on what the trials show. On a three-dimensional boundary a point
at which two bands touch is stable by itself, and boundary terms chosen at random do not gap even
the boundary of the two opposite copies. What distinguishes the two cases is the count of mass
terms, none against two, and not the random trials.

\textit{What is open for $d\geq4$.} The proposition states existence and no more, and its
converse holds in every dimension (Theorem~\ref{fu:thm:complete}). We leave open:
(i) the number and the arrangement of the boundary zero modes where the dynamical matrix is not
normal, in particular whether the net handedness of the boundary cones in $d=4$ equals the
invariant in general, as it does in the example and as the corresponding statement holds for
Hermitian matrices of the complex types~\cite{2016Prodan}; (ii) the canonical type of the
boundary zero modes that the strong invariants of the squeezing class force in $d=5$ and $d=7$,
where the winding numbers $w_a$, which fix the type of the flat bands, may all vanish; (iii) the
form of the boundary modes behind the invariants with values in $\mathds{Z}_2$ in $d=6$ and
$d=7$; and (iv) boundaries of finite size and disorder for $d\geq4$ in the classes whose
dynamical matrix is not normal.
\end{passage}

\bibliographystyle{unsrt}   %
\bibliography{references,additions}%

\end{document}